\documentclass[sigconf,screen]{acmart}
\usepackage{longtable}
\usepackage{pdflscape}
\usepackage{tabularx}
\usepackage{colortbl}

\definecolor{VisualNavy}{HTML}{17324D}
\definecolor{VisualTealDark}{HTML}{187B73}
\definecolor{VisualCoral}{HTML}{AE4841}
\definecolor{VisualRule}{HTML}{CBD8E3}
\definecolor{VisualPaleTeal}{HTML}{E7F4F1}
\definecolor{VisualPaleSky}{HTML}{EAF3F7}
\definecolor{VisualPaleOrange}{HTML}{FCEDE5}
\colorlet{EligibilityHeader}{VisualNavy}
\colorlet{EligibilityRule}{VisualRule}
\colorlet{IncludeBand}{VisualPaleTeal}
\colorlet{IncludeCode}{VisualPaleTeal}
\colorlet{ExcludeBand}{VisualPaleOrange}
\colorlet{ExcludeCode}{VisualPaleOrange}

\setcopyright{none}
\copyrightyear{2027}
\acmYear{2027}
\acmConference[CHI '27]{CHI Conference on Human Factors in Computing Systems}{May 10--14, 2027}{Pittsburgh, PA, USA}
\acmDOI{}
\acmISBN{}
\begin{document}

\title[When Cognitive Behavioural Therapy Becomes Interaction\ldots]{When Cognitive Behavioural Therapy Becomes Interaction: \mbox{A Scoping} Review of CBT-based interactive systems}
\author{Dongyijie Primo Pan}
\email{dpan750@connect.hkust-gz.edu.cn}
\affiliation{%
  \institution{The Hong Kong University of Science and Technology (Guangzhou)}
  \city{Guangzhou}
  \country{China}}

\author{Mandi Yang}
\authornote{Mandi Yang and Rui Yu contributed equally as joint second authors.}
\email{myang674@connect.hkust-gz.edu.cn}
\affiliation{%
  \institution{The Hong Kong University of Science and Technology (Guangzhou)}
  \city{Guangzhou}
  \country{China}}

\author{Rui Yu}
\authornotemark[1]
\email{ryu989@connect.hkust-gz.edu.cn}
\affiliation{%
  \institution{The Hong Kong University of Science and Technology (Guangzhou)}
  \city{Guangzhou}
  \country{China}}

\author{Hongni Chen}
\email{hchen491@connect.hkust-gz.edu.cn}
\affiliation{%
  \institution{The Hong Kong University of Science and Technology (Guangzhou)}
  \city{Guangzhou}
  \country{China}}

\author{Lan Luo}
\email{lluo476@connect.hkust-gz.edu.cn}
\affiliation{%
  \institution{The Hong Kong University of Science and Technology (Guangzhou)}
  \city{Guangzhou}
  \country{China}}
\affiliation{%
  \department{Department of Computer Science and Technology}
  \institution{Tsinghua University}
  \city{Beijing}
  \country{China}}

\author{Pan Hui}
\email{panhui@ust.hk}
\affiliation{%
  \institution{The Hong Kong University of Science and Technology (Guangzhou)}
  \city{Guangzhou}
  \country{China}}

\author{Mirjana Prpa}
\authornote{Corresponding author.}
\email{mirjanaprpa@hkust-gz.edu.cn}
\affiliation{%
  \institution{The Hong Kong University of Science and Technology (Guangzhou)}
  \city{Guangzhou}
  \country{China}}

\renewcommand{\shortauthors}{D. P. Pan, M. Yang, R. Yu, H. Chen, L. Luo, P. Hui, and M. Prpa}

\begin{abstract}
Cognitive behavioural therapy (CBT) helps patients adjust potentially distorted thinking and learn coping skills to reduce symptoms and support physical and mental recovery. We conducted a scoping review of 234 reports across human--computer interaction, psychology, and clinical research, identified through six databases searched in July 2026. We identified most commonly used CBT practices and contribute five interaction configurations to describe how systems support CBT practices through: guided progression, dialogic reflection, embodied rehearsal, human-mediated bridges, and situated practice. We translate CBT practices into a language of user actions, system responses, and human responsibilities and provide examples to show how evaluations of a whole programme can leave the contribution of individual interactions unresolved. Finally we provide discussion to guide HCI researchers in future design and evaluation of CBT interactive systems.

\end{abstract}




\maketitle
\hypersetup{
  pdftitle={When Cognitive Behavioural Therapy Becomes Interaction: A Scoping Review of CBT-based interactive systems},
  pdfsubject={Scoping review of interactive cognitive behavioural therapy systems}
}
\setlength{\emergencystretch}{2em}

\section{Introduction}
Modern cognitive behavioural therapy (CBT) is a structured, collaborative form of psychotherapy that helps people identify and modify unhelpful patterns of thinking and behaviour~\cite{beck2021basics}. It encompasses a broad family of cognitive-behavioural treatments that have expanded across countries, health systems, problem areas, and modes of delivery~\cite{blackwell2021crossroads,beck2019evolution}. CBT is recommended as a first-line psychological treatment for depression and panic disorder, with substantial evidence across anxiety-related conditions~\cite{nice2022depression,nice2020panic,hofmann2012efficacy}. It also supports symptom management and everyday self-management in chronic physical conditions~\cite{williams2020pain,uchendu2017diabetes,reavell2018cardiovascular,tao2023chronic}. As designers implement CBT practices in interactive systems, they translate them into user and system actions. These design choices then determine who performs therapeutic work, who makes decisions, and what support becomes available.

Digital technologies have widened where and when CBT-practices can be delivered. Mobile and web platforms extend CBT-exercises beyond appointments~\cite{kambeitz2022digital}, while self-tracking makes behavioural patterns visible~\cite{yfantidou2023selftracking}. Immersive virtual reality (VR) systems support situated practice~\cite{baghaei2021vr}; conversational agents offer responsive guidance~\cite{lim2022chatbot}; and generative systems can produce tailored prompts or responses~\cite{sharma2023reframing}. Once CBT is translated into interactive systems, the same therapeutic exercise can take different forms. %
For example, cognitive restructuring involves examining an unhelpful thought and considering a more balanced interpretation. A system may ask users to write down and examine a thought on their own~\cite{stawarz2020integrating}, suggest an alternative for them to consider~\cite{sharma2023reframing}, or guide the whole practice through a step-by-step exchange~\cite{burger2022thoughtrecord}. Exposure involves practising approaching feared situations. Systems supporting this practice make similar choices about control: users may decide when to continue, an automated coach may advance the practice, or a therapist may adjust the scene~\cite{lindner2019vret,freeman2018automated,brinkman2010therapist}. Each version may carry the same practice label, yet distribute reflection, judgement, and decision-making differently.

Prior reviews and design frameworks have analysed digital mental-health technologies and CBT-focused work based on conditions, delivery formats, technology families, measured outcomes, or a specific therapeutic focus such as emotion regulation or cognitive reappraisal~\cite{kambeitz2022digital,lim2022chatbot,baghaei2021vr,yfantidou2023selftracking,slovak2023emotion,kitson2024reappraisal}. Related syntheses from human--computer interaction (HCI) focus on therapeutic interventions and implementation of related features, and report on the user experience, evaluation measures, and findings situating them within narrower bodies of literature~\cite{im2025cbtchatbots,gong2026cbtchatbots,striegl2026ca,anvari2026therapist,slovak2024framework}. Together, these reviews leave a gap in explaining how practices, user and system actions, and reported outcomes are connected. A cross-practice and cross-system overview must show three things: the CBT practice and intended change; how users, systems, and other people involved in delivery or support carry out the practice; and what outcomes and evidence are reported.

We address this gap through a scoping review of complete, peer-reviewed primary studies published between 2010 and 2026, reported following the Preferred Reporting Items for Systematic Reviews and Meta-Analyses extension for Scoping Reviews (PRISMA-ScR)~\cite{tricco2018prismascr}. Our guiding inquiry asks: \emph{When CBT practices are implemented in interactive systems, how do interaction and overall system design shape the support provided, and how have therapeutic, experiential, and delivery outcomes been evaluated?} Three research questions (RQs) organise the review around the CBT practice a system implements, how people carry it out, and the evidence used to evaluate it:

\begin{description}
  \item[RQ1: Practices and intended change.] Which CBT practices do the included systems claim to implement, and what change is each intended to support?
  \item[RQ2: Delivery through interaction.] How are these practices carried out through interactions among users, interactive systems, and, where present, other people involved in delivery or support?
  \item[RQ3: Outcomes and evidence.] What therapeutic, experiential, and delivery outcomes are reported for these systems, and which study designs and measures are used to evaluate them?
\end{description}

Across the 234 reports, cognitive restructuring or reappraisal and exposure or behavioural experiments were the most frequent practices. Systems sharing a practice label assigned different actions and responsibilities to users. We identified five \emph{interaction configurations} describing how systems organise CBT tasks through user actions, system responses, and human support. \emph{Guided progression} sequences exercises through predefined steps or levels; \emph{dialogic reflection} uses questions and replies to help users examine a thought or situation; \emph{embodied rehearsal} supports practice through action in virtual or physical situations; \emph{human-mediated bridges} connect users with another person who interprets their input and provides support; and \emph{situated practice} draws on sensed context, accumulated records, or user-chosen moments for practice. Individual systems could combine these features. HCI studies often examined what users did and experienced within a task or encounter, while clinical studies commonly evaluated therapeutic outcomes over a programme of use. The examples illustrate how evaluations of a whole programme could leave the contribution of individual interactions unresolved.

We make the following contributions. First, a cross-practice comparison and five configurations help researchers compare CBT designs across technologies. %
Second, we provide a complete list and the analysis of 234 systems, with a focus on thirty-one worked cases that connect five configurations, interaction steps, human role, with study evaluation, intended change and intervention outcomes across all CBT practice labels. %
Third, we offer insights for researchers in developing CBT interactive systems by discussing how different approaches to supporting same practice, and involvement of other people and LLMs can impact intended outcomes. Finally we discuss challenges we faced in our attempts to compare the effectiveness of analyzed systems and provide suggestions of how we can move this research forward.

\section{Related Work}

\subsection{CBT as an Evolving Family of Approaches}
\label{sec:cbt-family}

CBT comprises a family of psychological approaches shaped by behavioural and cognitive traditions. Across this family, treatment is typically structured, collaborative, and goal-oriented, with cognitive and behavioural change strategies selected according to a formulation of the difficulties being addressed~\cite{beck2021basics,blackwell2021crossroads,beck2019evolution}.

 One group retains an explicit CBT treatment model and adapts its formulation and practices to a particular problem. Cognitive behavioural therapy for insomnia (CBT-I) targets the cognitive and behavioural processes related to insomnia~\cite{edinger2021insomnia}. Cognitive behavioural therapy for psychosis (CBTp) applies cognitive-behavioural formulation and change strategies to psychotic experiences~\cite{nice2015cbtp}. Trauma-focused cognitive behavioural therapy (TF-CBT) combines cognitive and behavioural strategies with gradual trauma processing and caregiver involvement~\cite{cohen2017tfcbt}. Enhanced cognitive behaviour therapy (CBT-E) provides a transdiagnostic treatment model for eating disorders~\cite{fairburn2008cbte}. These direct adaptations of CBT differ in the practices they use and how they sequence them.

A second group comprises named approaches with distinct theoretical histories and therapeutic emphases within the broader cognitive-behavioural tradition. Recovery-oriented cognitive therapy (CT-R) foregrounds aspirations, strengths, and recovery in work with serious mental-health conditions~\cite{beck2020ctr}. Dialectical behaviour therapy (DBT) combines behavioural change strategies with acceptance, mindfulness, and skills training~\cite{linehan2015dbt}. Mindfulness-based cognitive therapy (MBCT) integrates cognitive therapy with mindfulness practice, initially to reduce depressive relapse~\cite{segal2013mbct}. Rational emotive behaviour therapy (REBT) focuses on identifying and disputing rigid or irrational beliefs~\cite{ellis2007rebt}.

 An approach label names the treatment model. Systems carrying the same label may implement different practices, while different approaches may share practices such as self-monitoring, behavioural activation, cognitive restructuring, exposure, mindfulness, or skills rehearsal. We therefore use \emph{approach} for a broader therapeutic framework and \emph{practice} for a concrete therapeutic activity implemented through interaction. The complete approach--rationale--source decision table for the prespecified therapeutic scope is provided in Section 2 of the Supplementary Materials (``Therapeutic-scope decision table'').%

\subsection{Translating CBT Practices into Interactive Systems}

Research on digital CBT has established that structured psychological support can be delivered beyond face-to-face sessions. Evidence spans comparisons of digital and face-to-face CBT and syntheses of chatbot-delivered psychotherapy~\cite{kambeitz2022digital,lim2022chatbot}. Implementing a therapeutic practice in an interactive system requires design decisions about system functionality and interaction~\cite{doherty2010guidelines,slovak2024framework}. Slovak et al. relate these decisions to the intended change, the role of technology, and the components that are later evaluated~\cite{slovak2023emotion}. Our analysis follows the same links from intended change to system functionality and interaction.

Related reviews examine chatbot-delivered psychotherapy~\cite{lim2022chatbot}, virtual reality for depression and anxiety~\cite{baghaei2021vr}, and self-tracking for health behaviour change~\cite{yfantidou2023selftracking}. Research comparing advertised app roles (such as coach, tracker, companion, or therapist) with users' experiences likewise shows that a claimed role may not match how support is received~\cite{anvari2026therapist}. The same medium can provide psychoeducation, guide a thought record, rehearse coping skills, conduct exposure, or simply monitor symptoms.

\begin{table*}[t]
\centering
\small
\setlength{\tabcolsep}{3pt}
\renewcommand{\arraystretch}{1.16}
\caption{Positioning this review against selected prior reviews. The table records each review's recurring analysis categories; ``Not explicit'' identifies a dimension not used as a recurring comparison unit.}
\label{tab:prior-synthesis-comparison}
\begin{tabularx}{\textwidth}{@{}>{\raggedright\arraybackslash}p{0.13\textwidth}>{\raggedright\arraybackslash}p{0.16\textwidth}>{\raggedright\arraybackslash}p{0.14\textwidth}>{\raggedright\arraybackslash}p{0.18\textwidth}>{\raggedright\arraybackslash}p{0.18\textwidth}>{\raggedright\arraybackslash}X@{}}
\arrayrulecolor{VisualRule}
\rowcolor{VisualNavy}
\color{white}\textbf{Prior Review} & \color{white}\textbf{Scope} & \color{white}\textbf{Unit} & \color{white}\textbf{Interaction sequence} & \color{white}\textbf{Human involvement} & \color{white}\textbf{Links to evidence} \\
\midrule
Kambeitz-Ilankovic et al.~\cite{kambeitz2022digital} & Depression; digital versus face-to-face CBT & Study/sample and treatment arm & Not systematically compared & Human guidance as a treatment moderator  & Clinical symptoms and adherence across treatment modes \\
\midrule
Baghaei et al.~\cite{baghaei2021vr} & VR for depression and anxiety & VR study/scenario & VR scenarios and sessions  & Not explicit & Study design, duration, and reported treatment findings \\
\midrule
Kitson et al.~\cite{kitson2024reappraisal} & One practice: cognitive reappraisal & Reappraisal challenges, interventions, and design opportunities & Clinical process and forms of digital support for one practice &  Division of responsibility not compared across studies & Design opportunities and evaluation gaps for reappraisal support \\
\midrule
Gong et al.~\cite{gong2025evaluation} & Text-based mental-health conversational agents & Evaluation metric, method, and use context &  Not a CBT practice sequence & Not explicit  & Metrics, methods, timing, and user- versus agent-centred outcomes \\
\midrule
This review & Interactive CBT across practices and technologies & Linked report, practice, interaction, and outcome entries & Page-grounded trigger--action--response--return sequence where reported & Actor, stage, judgement, and repair/fallback role where reported & Reported outcomes and the type and extent of evaluation in each report \\
\bottomrule
\end{tabularx}
\arrayrulecolor{black}
\Description{Five rows compare four earlier reviews with this one. Columns identify each review's scope, unit of analysis, treatment of interaction sequences and human involvement, and what it links to evaluation evidence. The four reviews cover treatment modes for depression, virtual reality for depression and anxiety, cognitive reappraisal, and conversational agents. This review links individual practice and interaction entries to the roles people took and to the evidence reported in each study.}
\end{table*}

Across practice- and feature-oriented HCI work, timing, guidance, feedback, control, and opportunities for rehearsal emerge as consequential dimensions of digital support. Immersive-interaction research relates input--output arrangements to the experiences and changes a system seeks to support~\cite{kitson2018positive}. Emotion-regulation research treats learning and practising a skill as an interaction-design problem~\cite{sadka2022emotionregulation}, while analyses of behavioural-health applications characterise the forms of human--computer interactivity embedded in software features~\cite{collier2023interactivity}. These dimensions shape who initiates an exercise, who adapts it, who responds when difficulty arises, and where agency, judgement, and responsibility sit. Table~\ref{tab:prior-synthesis-comparison} shows where each review places its emphasis. Motivated by Kitson et al.'s study on reappraisal \cite{kitson2024reappraisal}, we expand the scope to include comparison of different CBT practices sequence of actions, human responsibilities and reported evidence across studies..

Digital CBT may involve clinicians or therapists alongside the user and system. Liu et al. argue that technology-mediated emotion interventions in care contexts should centre the people and relationships through which support is organised~\cite{liu2025regulation}. In CBT systems, clinicians or therapists may select material, monitor progress, adjust difficulty, or respond when automated support is insufficient. We include reported clinician or therapist involvement as part of the interactional configuration. RQ2 accordingly asks who does what to carry out a CBT practice.

\subsection{Evaluating Outcomes and Evidence}

A meta-analysis of mental-health applications kept the analysis of persuasive design, engagement, and efficacy separate~\cite{valentine2025persuasive}. Similarly, the reviews of conversational agents distinguish system measures, user experience, and health outcomes~\cite{gong2025evaluation}. Kraiss et al. relate cognitive-behavioural elements in apps to depression and anxiety outcomes~\cite{kraiss2026elements}. Huang et al. relate chatbot interaction features to adherence and depression outcomes~\cite{huang2026interaction}. We complement these comparisons by tracing how a CBT task unfolds across user actions, system responses, and human support, then examining what the evaluation establishes about that task. This requires matching evidence to the claim: satisfaction can support a claim about experience, task performance a claim about completing an exercise, and validated clinical measures a claim about therapeutic outcomes.

Theory-informed HCI frameworks therefore call for clearer links among intended change, implemented practice, system design, and evidence~\cite{slovak2023emotion,slovak2024framework}. %
To that end, this review groups reported outcomes as \emph{therapeutic}, \emph{experiential}, and \emph{delivery}. Therapeutic outcomes concern symptoms, and change over time; experiential outcomes concern usability, acceptability, user experience, and interaction quality; and delivery outcomes concern engagement, adherence, feasibility, and whether support can be provided as intended. Safety and unintended effects cut across these groups.

\section{Method}
\label{sec:method}

\subsection{Review Design and Scope}

We conducted a JBI-informed scoping review with PCC-based eligibility~\cite{peters2020jbi} and PRISMA-ScR reporting~\cite{tricco2018prismascr}. We examined implemented interactive CBT used by support recipients and/or clinicians or therapists across health and behaviour-change contexts, without diagnosis or population restrictions (Appendix~\ref{app:pcc-framework}). An internal, unregistered a priori protocol fixed the research questions and eligibility criteria. The Supplementary Materials document the search and coding procedures and protocol amendment (Sections~1.3, 3, and~5).

Direct adaptations required explicit CBT treatment identity. Other prespecified approaches required two independent authoritative source types establishing a relationship to CBT or Beckian cognitive therapy~\cite{beck2019evolution}, or classification as an established cognitive-behavioural treatment. Shared techniques alone did not qualify (supplement: approach--rationale--source table). We analysed CBT practices, interactions, and reported outcomes. %
Each report could contribute multiple practice, interaction, or outcome entries.%

\subsection{Databases and Search Strategy}

We searched \textbf{ACM Digital Library}, \textbf{IEEE Xplore}, \textbf{PubMed/\allowbreak{}MEDLINE}, \textbf{APA PsycINFO}, \textbf{Scopus}, and \textbf{Web of Science Core Collection} for publications from January 2010 through July 2026.%

Across databases, we combined two concepts:

\begin{quote}
\centering
(explicit CBT labels OR prespecified named approaches OR practice-safety terms)\\
AND interactive-technology carriers.
\end{quote}

The therapy block had three search branches. The first combined explicit CBT labels with digital-CBT compounds such as iCBT, cCBT, dCBT, and eCBT. The second covered prespecified adaptations and named approaches. Examples included CBT for insomnia (CBT-I)~\cite{edinger2021insomnia}, CBT for psychosis (CBTp)~\cite{nice2015cbtp}, trauma-focused CBT (TF-CBT)~\cite{cohen2017tfcbt}, enhanced CBT for eating disorders (CBT-E)~\cite{fairburn2008cbte}, and recovery-oriented cognitive therapy (CT-R)~\cite{beck2020ctr}. It also included dialectical behaviour therapy (DBT)~\cite{linehan2015dbt}, mindfulness-based cognitive therapy (MBCT)~\cite{segal2013mbct}, and rational emotive behaviour therapy (REBT)~\cite{ellis2007rebt}. The supplement gives the complete approach list and supporting sources. The third search branch used \emph{cognitive restructuring}, \emph{cognitive reframing}, and \emph{cognitive reappraisal}. Appendix~\ref{app:search-expressions} lists technology search terms and execution details; the supplement reproduces all submitted expressions.

\subsection{Inclusion and Exclusion Criteria \& Record Management and Paper Selection}

At title/abstract screening, we retained records unless an inclusion criterion clearly failed; full-text screening required all six criteria (Figure~\ref{tab:eligibility-codes}). Evaluation was optional: unevaluated implemented systems informed RQ1--RQ2, with absent evaluation charted under RQ3.
Exports were deduplicated in Rayyan~\cite{ouzzani2016rayyan}. Retrieval of 528 reports removed one duplicate and left seven unavailable (E12), yielding 520 for full-text assessment (Figure~\ref{fig:prisma-identification-draft}).
Four reviewers participated (R1--R4). After a blinded 50-record pilot (R1--R3; Fleiss' $\kappa=.920$), R1 screened all 1,845 titles/abstracts; R2 and R3 independently split the 1,795 remaining records. The third reviewer adjudicated disagreements; all three confirmed decisions. Before adjudication, Cohen's $\kappa$ was .885 for R1--R2 (897 records) and .907 for R1--R3 (898 records). At full text, R1--R3 and R1--R4 independently assessed 260 retrieved reports each, with R4 and R3 respectively adjudicating. Pre-adjudication Cohen's $\kappa$ was .821 and .869, respectively. Excluding seven unretrieved reports from these denominators, 286 reports were excluded and 234 included.
\begin{figure*}[!tp]
  \centering
  \begingroup
  \footnotesize
  \setlength{\tabcolsep}{5pt}
  \renewcommand{\arraystretch}{1.10}
  \arrayrulecolor{EligibilityRule}
  \begin{tabularx}{\textwidth}{@{}>{\centering\arraybackslash\bfseries\color{VisualNavy}}p{1.15cm}>{\raggedright\arraybackslash}X@{}}
    \rowcolor{EligibilityHeader}
    \color{white}\textbf{Code} & \color{white}\textbf{Operational criterion} \\
    \rowcolor{IncludeBand}
    \multicolumn{2}{@{}l}{\hspace{5pt}\color{VisualTealDark}\textbf{INCLUSION: all six criteria must be confirmed at full text}} \\
    \cellcolor{IncludeCode}I1 & \textbf{Publication, language, date.} English-language primary research, 1 January 2010 to the database's final search date. \\
    \cellcolor{IncludeCode}I2 & \textbf{Peer-reviewed full report.} Journal article or full paper in main conference proceedings. \\
    \cellcolor{IncludeCode}I3 & \textbf{Implemented system.} Runnable system used directly by support recipients and/or clinicians or therapists. \\
    \cellcolor{IncludeCode}I4 & \textbf{Therapeutic basis.} Eligible CBT umbrella/named approach; practice-safety records require an explicit full-text link to CBT, an eligible approach, or a cited CBT-oriented manual, protocol, or guideline. \\
    \cellcolor{IncludeCode}I5 & \textbf{Substantive interaction.} Identifiable human action and substantive system action, response, feedback, adaptation, or treatment-relevant state change. \\
    \cellcolor{IncludeCode}I6 & \textbf{Chartable practice--design link.} Identifiable CBT practice, intended change when stated, and relationship to interaction design. \\
    \rowcolor{ExcludeBand}
    \multicolumn{2}{@{}l}{\hspace{5pt}\color{VisualCoral}\textbf{EXCLUSION: assign the first applicable primary code}} \\
    \cellcolor{ExcludeCode}E1 & \textbf{Publication form.} Protocol, poster, extended/workshop abstract, editorial, thesis, chapter, dataset-only report, non-peer-reviewed preprint, or other non-full publication. \\
    \cellcolor{ExcludeCode}E2 & \textbf{Language.} Non-English full text. \\
    \cellcolor{ExcludeCode}E3 & \textbf{Date.} Published before 1 January 2010. \\
    \cellcolor{ExcludeCode}E4 & \textbf{No implementation.} Framework, architecture, design fiction, mock-up, or planned intervention without a runnable interactive system. \\
    \cellcolor{ExcludeCode}E5 & \textbf{Therapeutic positioning.} CBT/approach appears only as background, comparator, citation, or future work; practice-safety record lacks the required full-text source. \\
    \cellcolor{ExcludeCode}E6 & \textbf{Transmission only.} Relays human therapy without substantive therapeutic interaction. \\
    \cellcolor{ExcludeCode}E7 & \textbf{Backend/assessment only.} Prediction, classification, sensing, assessment, monitoring, or analytics without substantive user-facing therapeutic response. \\
    \cellcolor{ExcludeCode}E8 & \textbf{Context.} Outside health, wellbeing, prevention, rehabilitation, self-management, or adaptive behaviour change. \\
    \cellcolor{ExcludeCode}E9 & \textbf{Not primary research.} Review, meta-analysis, commentary, or no new implemented-system study. \\
    \cellcolor{ExcludeCode}E10-a & \textbf{No therapeutic interaction.} Fixed, passive, generic, or open-loop implementation without substantive therapeutic response to user action. \\
    \cellcolor{ExcludeCode}E10-b & \textbf{No practice link.} Report does not link interaction to qualifying CBT practice. \\
    \cellcolor{ExcludeCode}E10-c & \textbf{Insufficient detail.} Report cannot support reconstruction of a CBT-practice--user-action--system-response chain. \\
    \cellcolor{ExcludeCode}E11 & \textbf{Approach outside scope.} Therapy/generic practice does not independently qualify through a prespecified scope route. \\
    \cellcolor{ExcludeCode}E12 & \textbf{Full text unavailable.} Institutional/open-access retrieval was documented and exhausted; first/corresponding-author contact yielded no shareable full text (full-text stage only). \\
    \bottomrule
  \end{tabularx}
  \par
  \parbox{\textwidth}{\footnotesize\textit{Note.} At full text, all inclusion criteria must be confirmed; an excluded report receives the first applicable primary exclusion code.}
  \arrayrulecolor{black}
\endgroup

  \caption{Eligibility codes used at title/abstract and full-text screening.}
  \label{tab:eligibility-codes}
  \Description{Eligibility criteria arranged in two groups. Inclusion codes I1--I6 cover publication details, peer review, an implemented system, therapeutic basis, substantive interaction, and a chartable practice--design link. All six must be confirmed at full text. Exclusion codes E1--E12 cover publication, language, date, implementation, therapeutic positioning, interaction, context, study type, scope, and retrieval; E10 distinguishes absent therapeutic interaction, absent practice links, and insufficient detail. Each excluded report receives the first applicable primary code.}

\end{figure*}

\begin{figure*}[!tp]
  \centering
  \includegraphics[width=0.69\textwidth]{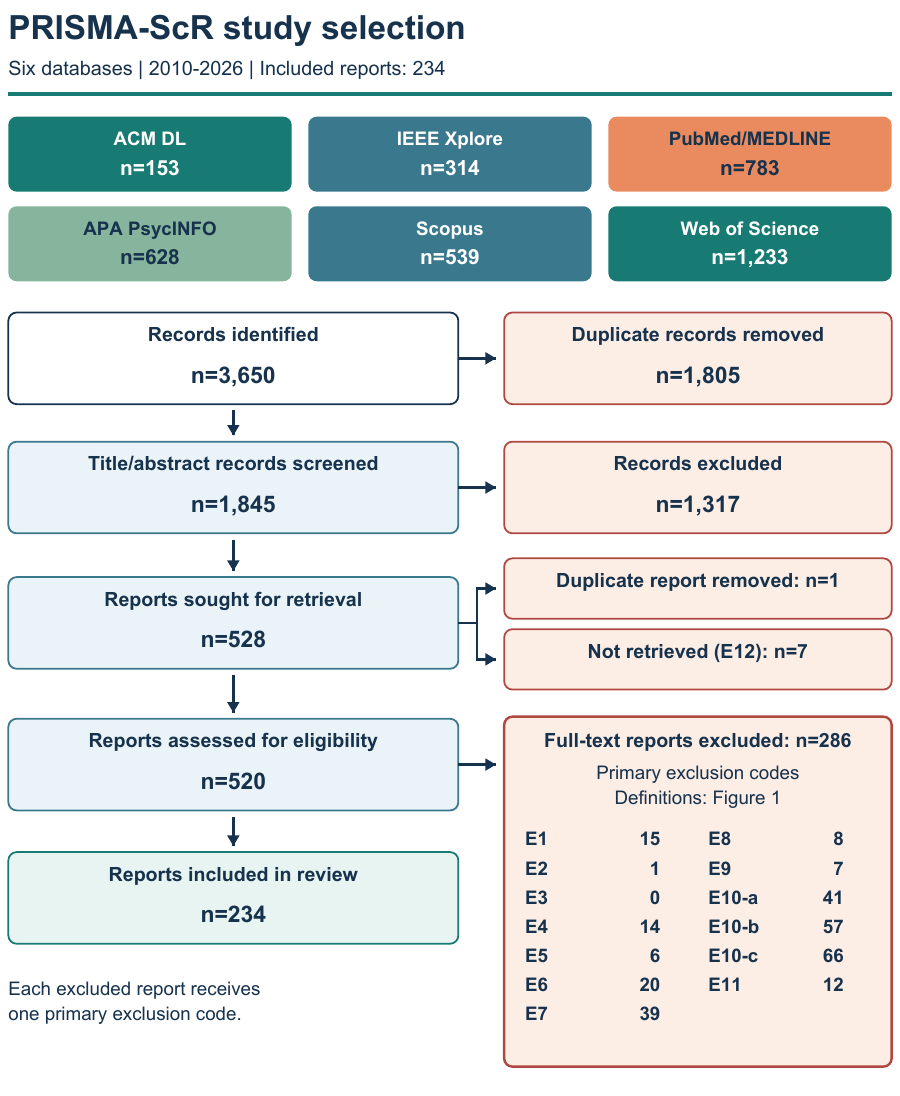}
  \caption{PRISMA-ScR paper-selection flow from six databases to the 234 included reports. Full-text reconciliation removed one duplicate report; seven reports could not be retrieved (E12). The 286 full-text exclusions each received one primary reason, defined in Figure~\ref{tab:eligibility-codes}.}
  \Description{PRISMA-ScR flow diagram showing six database sources, 3,650 identified records, 1,805 duplicates removed, 1,845 title-and-abstract records screened, 1,317 records excluded, 528 reports sought for retrieval, one duplicate report removed during full-text reconciliation, seven reports not retrieved under E12, 520 reports assessed for eligibility, 286 full-text reports excluded by primary reason (E1: 15; E2: 1; E3: 0; E4: 14; E5: 6; E6: 20; E7: 39; E8: 8; E9: 7; E10-a: 41; E10-b: 57; E10-c: 66; E11: 12), and 234 reports included in the review. Primary exclusion-code definitions appear in Figure 1.}
  \label{fig:prisma-identification-draft}
\end{figure*}

\subsection{Data Analysis and Verification}

During full-text screening and coding, all four reviewers used GPT-5.6 summaries to guide their reading and made eligibility and coding decisions from the full reports.

We extracted information on CBT practices, interactions, and reported outcomes, retaining page references to the source reports. To develop shared coding rules, we randomly selected 70 reports and then a random subset of 24 from these 70. Both samples approximately matched the proportions of HCI, psychology, and clinical/medical reports in the full review. R1, R3, and R4 first compared coding of the 24 reports; R1, R2, and R4 then extended the comparison to all 70. After each round, the team discussed differences and clarified both the categories and when to record separate practices, interactions, and outcomes. Following the second round, we agreed on a shared codebook.

Using this codebook, R1 coded all 234 reports, while R3 and R4 each coded 117, so every report had two coders. The team discussed disagreements, with a third reviewer deciding disputed cases. Table~\ref{tab:review-agreement} reports mean agreement before each round's discussion.

We checked user actions, system responses, human roles and evaluation measures against the full texts. Distinct systems or configurations within a report were recorded separately, while shared evidence was counted once. The resulting dataset contained 252 system/configuration entries within 234 reports. The Supplementary Materials provide the sampling details, codebook, and final dataset.

\begin{table*}[!tp]
\centering
\small
\setlength{\tabcolsep}{7pt}
\renewcommand{\arraystretch}{1.22}
\caption{Mean agreement before discussion in each coding round.}
\label{tab:review-agreement}
\begin{tabularx}{\textwidth}{@{}>{\raggedright\arraybackslash}X >{\raggedright\arraybackslash}p{0.21\textwidth} >{\raggedleft\arraybackslash}p{0.13\textwidth} >{\raggedleft\arraybackslash}p{0.15\textwidth}@{}}
\toprule
\textbf{Coding round} & \textbf{Reviewers} & \textbf{Reports} & \textbf{Mean $\kappa$} \\
\midrule
First coding comparison & R1, R3, R4 & 24 & .442 \\
Second coding comparison & R1, R2, R4 & 70 & .440 \\
\addlinespace[3pt]
Coding all reports & R1--R3 & 117 & .712 \\
Coding all reports & R1--R4 & 117 & .793 \\
\bottomrule
\end{tabularx}
\par
\parbox{\textwidth}{\footnotesize In every round, $\kappa$ was calculated separately for the same four fields: practice label, interaction type (nine categories), human involvement during use, and duration. The table reports the arithmetic mean of these four values. Three-reviewer comparisons use Fleiss' $\kappa$; comparisons between two reviewers use Cohen's $\kappa$.}
\Description{Rows give the reviewers, number of reports and mean kappa for each round. The first three-reviewer comparison covered 24 reports (0.442), and the second covered 70, including the first 24 (0.440). For the full corpus, reviewer pairs R1 and R3, and R1 and R4, each coded 117 reports. Mean kappa was 0.712 and 0.793 respectively. Each value averages agreement on practice label, interaction type, human involvement during use and duration.}
\end{table*}

\subsection{Data Synthesis and Coding Categories}
\label{ref:dataSynthesis}

\begin{figure*}[!tp]
  \centering
  \includegraphics[width=0.94\textwidth]{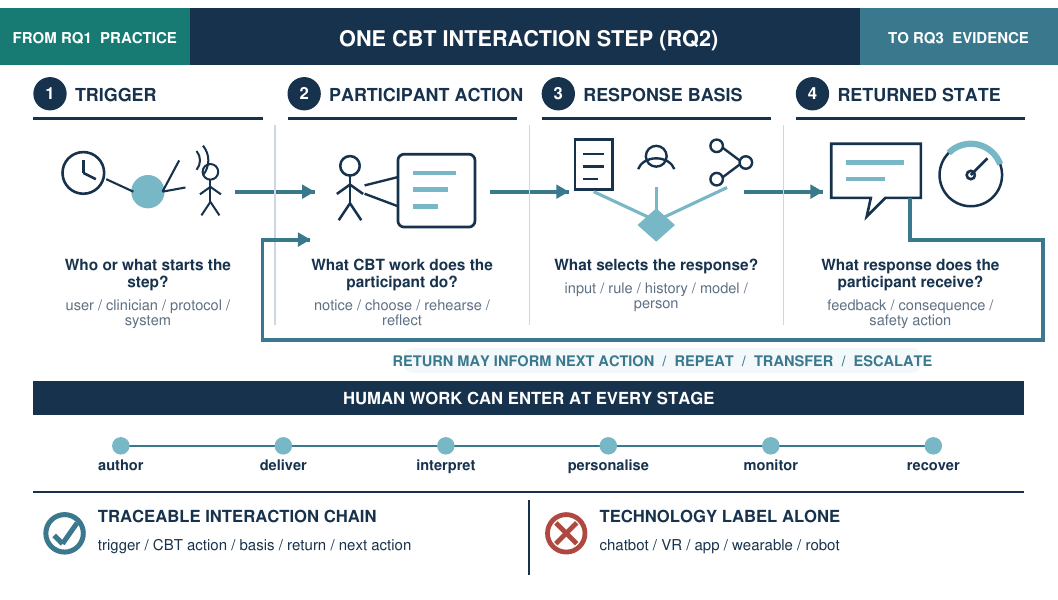}
  \caption{A CBT interaction step, charted across 429 instances: what starts it, the participant's task, what determines the response, and what is returned. Human work can enter at any stage. The five configurations in Figure~\ref{fig:configurations-runtime-human} describe how these steps are organised.}
  \Description{A left-to-right diagram headed One CBT interaction step (RQ2), with four numbered stages connected by arrows: 1 trigger (who or what initiates the practice: user, clinician, protocol, or system), 2 participant action (what CBT work the participant does: notice, choose, rehearse, reflect), 3 response basis (what selects the response: input, rule, history, model, or person), and 4 returned state (what response the participant receives: feedback, consequence, or safety action). A return arrow beneath the stages reads return may inform next action, repeat, transfer, or escalate. A navy band below reads human work can enter at every stage and marks six roles along a line: author, deliver, interpret, personalise, monitor, recover. A footer contrasts a traceable interaction chain (trigger, CBT action, basis, return, next action) with a crossed-out technology label alone (chatbot, VR, app, wearable, robot). Corner tags read from RQ1 practice and to RQ3 evidence.}
  \label{fig:practice-interaction-evidence}
\end{figure*}

Our RQs guided the coding. We recorded what the authors called each exercise, what participants did and what the exercise was meant to change. We refined the categories by comparing reports in two coding rounds. For each interaction step, we recorded who initiated it, what the participant did and how the system or another person responded (Figure~\ref{fig:practice-interaction-evidence}). We grouped the nine interaction types by who or what guided the next step (Table~\ref{tab:coding-dimensions}). In \emph{guided progression}, participants followed a fixed sequence or advanced through tasks based on progress, correctness or rewards. Acting out a situation counted as \emph{embodied rehearsal} whether participants led the exercise or shared control with a therapist. In \emph{situated practice}, the next step depended on earlier records, when participants chose to practise, or cues from sensors or the immediate context. Personalised dialogue mapped to \emph{dialogic reflection}, and review and response by a therapist or supporter mapped to \emph{human-mediated bridge}. Each report counted once under the configuration of its primary interaction type.

We compared technologies, human involvement and outcomes across practices, configurations and three research domains. Appendix~\ref{app:common-report-matrix} lists the codes assigned to each report. The supplementary file \texttt{codebook\_summary.pdf} (pp.~2--5) lists the figure codes, including screening criteria, clinical targets, study populations and interaction steps.

\begin{table*}[!tp]
\caption[Coding categories and counting rules]{Coding categories and counting rules. We grouped the nine interaction types into five configurations by what participants did and what guided their next step.}
\label{tab:coding-dimensions}
\centering
\small
\setlength{\tabcolsep}{3pt}
\begin{tabularx}{\linewidth}{@{}>{\raggedright\arraybackslash}p{.27\linewidth}>{\raggedright\arraybackslash}X@{}}
\toprule
\textbf{RQ1. Practice and aim} & \textbf{Codes}\\
\midrule
Primary CBT practice (in priority order) &
Exposure/behavioural experiments, cognitive restructuring/reappraisal, behavioural activation/goal work, monitoring/formulation, regulation/coping, social/interpersonal/problem solving, psychoeducation/recognition, relapse prevention/maintenance, other CBT practice.\\[2pt]
Intended change (nearest to furthest from the task) &
Engagement/delivery, awareness/knowledge, skill/task performance, cognitive/emotional change, daily-life behaviour, symptoms/functioning.\\
\addlinespace[3pt]
\multicolumn{2}{@{}>{\raggedright\arraybackslash}p{\linewidth}@{}}{We kept all entries. Each report counted under its first applicable practice and furthest stated aim. These could come from different exercises. In reports 033, 037 and 059, the practice organising the task took priority.}\\
\midrule
\textbf{RQ2. Configuration} & \textbf{Primary interaction types}\\
\midrule
Guided progression & Progress/correctness/reward driven\newline Fixed curriculum/stepwise interaction\\[1pt]
Dialogic reflection & Dialogic explanation/personalised response\\[1pt]
Embodied rehearsal & User-driven XR/embodied practice\newline Therapist-shared-control XR practice\\[1pt]
Human-mediated bridge & Therapist/supporter review and response\\[1pt]
Situated practice & Record-review-reflect\newline On-demand/everyday-context practice\newline Sensor-loop/context-adaptive\\
\midrule
\textbf{RQ3. Evidence} & \textbf{How we counted}\\
\midrule
Outcome topics (per entry) & Therapeutic/functional, practice-proximal/transfer, experiential/relational, engagement/maintenance, delivery/implementation/access, safety/unintended effects/equity, other reported consequences. We recorded topics for measured results, authors' claims and outcomes explicitly reported as unassessed. An entry could have several topics.\\[2pt]
Outcomes assessed (per report) & Therapeutic, experiential, delivery. We counted a report once in each domain for which the authors gave a measure or observation.\\[2pt]
Evidentiary reach & Highest tier supported by the evaluation (EV0--EV3), one per report.\\
\midrule
\textbf{Report characteristics} & \textbf{One per report}\\
\midrule
Research Domain & HCI, clinical/medical, psychology (by primary contribution).\\[1pt]
Core technology & VR/AR, robot, conversational agent, game, wearable/sensor, mobile/web, desktop/other.\\[1pt]
Human involvement during use & Did someone besides the participant shape or operate the interaction? Yes, no or unclear.\\
\bottomrule
\end{tabularx}
\Description{Practice labels and intended aims are assigned separately. The nine interaction types form five configurations according to how the exercise unfolds. Outcome topics can include authors' claims and explicit statements that an outcome went unassessed. Assessed domains require a measure or observation. Each report has one evidence tier.}
\end{table*}

\section{Findings}
\label{sec:findings}

\begin{figure*}[!t]
  \centering
  \includegraphics[width=\textwidth]{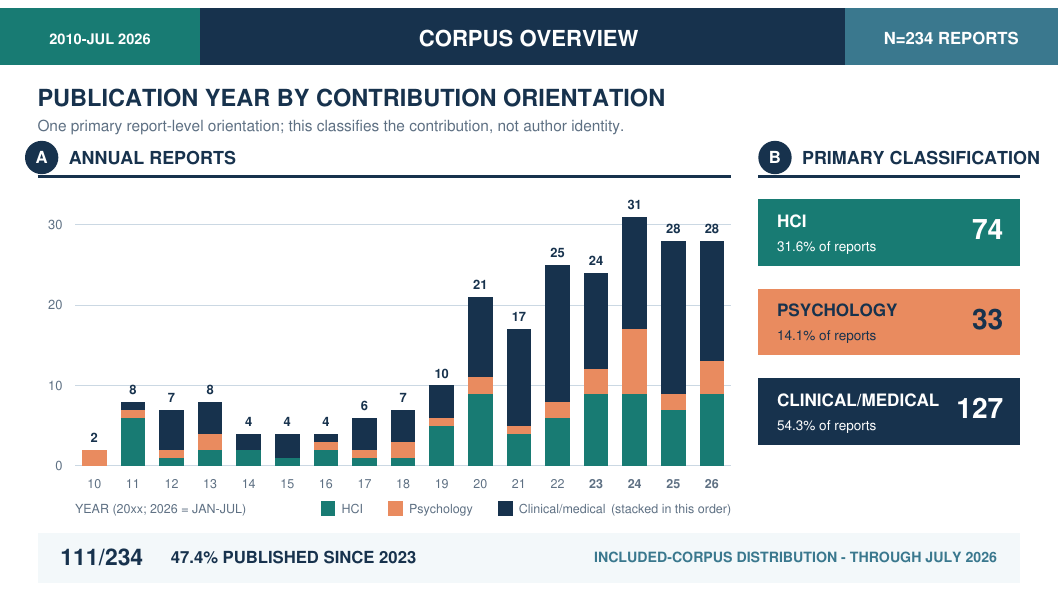}
  \caption{Publication years and mutually exclusive primary contribution  across different fields that include  234 reports; 2026 includes publications captured through July.}
  \Description{Panel A is a stacked annual bar chart from 2010 to 2026, with 2026 covering January to July. Every year is labelled and each bar shows its total; segments are stacked bottom to top as HCI (teal), psychology (orange), and clinical or medical (navy), with a legend beneath the axis. Annual totals rise from 2 in 2010 to 31 in 2024 and 28 in each of 2025 and 2026. Panel B gives the three orientation totals: HCI 74 (31.6 percent), psychology 33 (14.1 percent), clinical or medical 127 (54.3 percent). A footer notes that 111 of 234 reports (47.4 percent) were published from 2023 onwards.}
  \label{fig:corpus-year-community}
\end{figure*}

\textbf{Overview.} Among the 234 reports in our corpus, nearly half of the reports (111/234) were published from 2023 onwards. We identified three primary research domains to which these reports made their primary contributions. The highest number of reports (127) contributed to Clinical/medical domain (54.3\%), 74 to HCI (31.6\%), and 33 reports to Psychology (14.1\%) (Figure~\ref{fig:corpus-year-community}). Across 234 reports (Appendix~\ref{app:common-report-matrix} Table~\ref{tab:landmark}), we coded 487 practice instances, 429 interaction instances, and 775 outcome entries, including measured results, authors' claims, and explicit statements of missing evidence. In Table~\ref{tab:interaction-mechanism-exemplars} we present thirty-one worked cases covering all five interaction configurations across all practice labels, and all four evidence tiers.
In the following, we  report on four primary themes of our analysis, structured around our RQs.

\newcommand{\WorkedCaseTableHeader}{%
  \rowcolor{VisualNavy}
  \color{white}\textbf{System / EV} &
  \color{white}\textbf{Configu\-ration} &
  \color{white}\textbf{Interaction step} &
  \color{white}\textbf{Human role} &
  \color{white}\textbf{What the study evaluated} &
  \color{white}\textbf{Intended change} &
  \color{white}\textbf{Outcome of intervention}%
}

\begin{table*}[!tp]
\centering
\footnotesize
\setlength{\tabcolsep}{2pt}
\renewcommand{\arraystretch}{1.12}
\arrayrulecolor{VisualRule}
\caption{CBT practice and reported outcomes in 31 reports, grouped by primary practice. In the last column, the domain label applies to the first finding. EV denotes each report's highest evidence tier.}\label{tab:interaction-mechanism-exemplars}
\Description{Rows are grouped by primary CBT practice. Read each row from the system and its evidence tier through the interaction configuration, participant's action and human role to what the study evaluated, its intended change and its reported outcome. For example, in the PE Coach study, a therapist reviewed between-session practice. Veterans met their real-life exposure target 88\% of the time with the app and 65\% without it. The outcome label in the final column describes the first finding listed.}
\begin{tabular}{@{}>{\raggedright\arraybackslash}p{\dimexpr.143\linewidth-4pt\relax}>{\raggedright\arraybackslash}p{\dimexpr.109\linewidth-4pt\relax}>{\raggedright\arraybackslash}p{\dimexpr.171\linewidth-4pt\relax}>{\raggedright\arraybackslash}p{\dimexpr.112\linewidth-4pt\relax}>{\raggedright\arraybackslash}p{\dimexpr.130\linewidth-4pt\relax}>{\raggedright\arraybackslash}p{\dimexpr.142\linewidth-4pt\relax}>{\raggedright\arraybackslash}p{\dimexpr.193\linewidth-4pt\relax}@{}}
\WorkedCaseTableHeader \\
\midrule
\rowcolor{VisualPaleSky}
\multicolumn{7}{@{}l}{\textbf{Cognitive restructuring or reappraisal}} \\
Gamified smartphone game based on the ABCDE model~\cite{inc392}\newline EV0 & Guided progression & A story event presents a trigger; the player identifies the belief and its consequence, disputes it and completes a mini-game. & None during play; the team authored the content and rewards. & Development with four CBT experts and repeated student playtests (number not reported). & Recognise the belief behind a reaction to conflict and practise disputing it. & \textit{Prototype only.} A playable prototype; no learning or symptom outcomes. \\
\midrule
Conversational social robot CBT~\cite{inc088}\newline EV2 & Dialogic reflection & In scheduled sessions, the robot invites the user to name a distortion, discuss it and reappraise the situation. & A researcher operated part of the exchange. & Uncontrolled pilot of the robot-delivered curriculum. & Recognise and challenge interpretations that lower mood. & \textit{Therapeutic.} After seven sessions, PHQ-9 scores fell for three participants and rose for one. \\
\midrule
VR-STINAT~\cite{inc192}\newline EV1 & Embodied rehearsal & Users identified emotions and automatic thoughts in six virtual scenarios, then recorded examples from their own lives. & Researchers monitored sessions. & Single-group feasibility study with 20 healthy adults. & Recognise negative automatic thoughts in daily life. & \textit{Delivery.} All 20 completed training and answered a mean of 76.7\% of knowledge-test items correctly. \\
\midrule
\textit{Flip*Doubt} crowd-powered reappraisal~\cite{inc060}\newline EV1 & Human-\allowbreak{}mediated bridge & A user submits a negative thought, crowd workers write reframes using different tactics, and the user rates them. & Crowd workers supply the reframes; researchers safeguarded the queue. & Field deployment comparing user ratings across reframing tactics. & Reinterpret a negative thought and learn to reappraise. & \textit{Experiential.} Users rated 1,068 reframes and described brief mood improvements. Later unaided reframing was not tested. \\
\midrule
\textit{OlfaCare}~\cite{inc001}\newline EV1 & Situated practice & A user entry or sensed state opens emotion marking, paced breathing or event--thought recording with reframing feedback. & Researchers released the scent cue manually; the source of reframing text is unclear. & Usability and experience study with eight students. & Notice arousal and slow breathing before reflecting on an event. & \textit{Experiential.} Mean usability was 79.75/100; breathing slowed and deepened when the scent began. \\

\rowcolor{VisualPaleSky}
\multicolumn{7}{@{}l}{\textbf{Exposure and behavioural experiments}} \\
Irritable bowel syndrome exposure prototype~\cite{inc126}\newline EV1 & Guided progression & Scheduled forms or low post-exposure distress ratings prompt logging, hierarchy work and real-world approach. & A clinician reviews records and coaches between visits. & Feasibility and usability study without a comparator. & Approach situations avoided because of bowel symptoms. & \textit{Delivery.} Patients logged a mean of 17.2 exposures over three months. Two of three interviewees felt less anxious with practice. \\
\midrule
Angela~\cite{inc052}\newline EV1 & Dialogic reflection & Students rehearsed an alternative to a feared prediction with the agent before a speech. & A psychologist supplied example thoughts. & Randomised comparison of CBT dialogue and social chat; 24 of 28 students returned. & Question anxious predictions and feel less nervous when speaking. & \textit{Therapeutic.} Median nervousness at the second speech was 3/7 after CBT dialogue and 5/7 after social chat. \\
\midrule
VR phobia intervention for young people with autism~\cite{inc345}\newline EV2 & Embodied rehearsal & The child rates fear, rehearses coping statements, then approaches the feared stimulus in a graded scene. & The therapist sets pace, dose and stopping, and plans real-life exposure. & Uncontrolled case series. & Approach a feared situation in everyday life. & \textit{Therapeutic.} Eight of nine children met the improvement criterion at six weeks and still met it at 12--16 months. \\
\midrule
Prolonged exposure with and without \textit{PE Coach}~\cite{inc380}\newline EV3 & Human-\allowbreak{}mediated bridge & Between sessions, the patient replays the imaginal-exposure recording, completes real-world tasks and logs distress. & The therapist reviews the app's homework records at the next session. & Randomised crossover trial of the same therapy with and without the app. & Practise exposure regularly between sessions. & \textit{Delivery.} Veterans met the real-life exposure target 88\% of the time with the app and 65\% without; imaginal exposure did not differ significantly. \\
\midrule
Motion-camera versus hand-controller VR exposure for acrophobia~\cite{inc317}\newline EV1 & Situated practice & The participant walks to a virtual railing and reaches beyond it, using one of two input devices. & None during use; researchers ran the comparison. & Counterbalanced comparison of presence with each device. & Approach a virtual height and stay engaged. & \textit{Experiential.} All five presence ratings favoured the motion camera. Fear of heights was not assessed. \\
\bottomrule
\end{tabular}
\arrayrulecolor{black}
\end{table*}

\begin{table*}[!tp]
\ContinuedFloat
\centering
\footnotesize
\setlength{\tabcolsep}{2pt}
\renewcommand{\arraystretch}{1.12}
\arrayrulecolor{VisualRule}
\caption[]{CBT practice and reported outcomes (continued).}
\Description{The next ten rows cover behavioural activation and goal work, followed by monitoring and formulation.}
\begin{tabular}{@{}>{\raggedright\arraybackslash}p{\dimexpr.143\linewidth-4pt\relax}>{\raggedright\arraybackslash}p{\dimexpr.109\linewidth-4pt\relax}>{\raggedright\arraybackslash}p{\dimexpr.171\linewidth-4pt\relax}>{\raggedright\arraybackslash}p{\dimexpr.112\linewidth-4pt\relax}>{\raggedright\arraybackslash}p{\dimexpr.130\linewidth-4pt\relax}>{\raggedright\arraybackslash}p{\dimexpr.142\linewidth-4pt\relax}>{\raggedright\arraybackslash}p{\dimexpr.193\linewidth-4pt\relax}@{}}
\WorkedCaseTableHeader \\
\midrule
\rowcolor{VisualPaleSky}
\multicolumn{7}{@{}l}{\textbf{Behavioural activation and goal work}} \\
Integrated high-intensity CBT platform~\cite{stawarz2020integrating}\newline EV2 & Guided progression & Patients record activities, thoughts and progress on shared worksheets between sessions. & Therapists interpret records and adjust the plan. & Field study in routine care. & Practise agreed activities and use records to plan sessions. & \textit{Delivery.} Patients completed a mean of 25.4 worksheet entries and shared 9.9 with their therapist. \\
\midrule
Moa~\cite{inc177}\newline EV1 & Dialogic reflection & Moa asked why unfinished tasks were put off and suggested a strategy. & Psychologists helped write the advice. & One month with the to-do app, with or without Moa. & Identify causes of delay and complete planned tasks. & \textit{Therapeutic.} One procrastination score improved more with Moa (4.61 vs 2.24 points); a second scale showed no difference. \\
\midrule
Phoenix~\cite{inc211}\newline EV1 & Embodied rehearsal & Users completed virtual tasks, then planned an activity to try in daily life. & A clinician helped plan and review everyday practice. & Uncontrolled cohort; usability was primary. & Build confidence and repeat activities outside VR. & \textit{Therapeutic.} Positive self-beliefs and well-being improved; 8 of 12 patients used Phoenix independently. \\
\midrule
Win-Win ASleep~\cite{inc054}\newline EV2 & Human-\allowbreak{}mediated bridge & Patients recorded sleep and activities and received routine reminders. & A therapist reviewed progress and adjusted the routine. & Five patients used paper, then the app with and without support. & Follow the prescribed sleep routine. & \textit{Delivery.} Adherence was 38\% with paper and support, 48\% with the app and support, and 38\% with the app alone. \\
\midrule
StudiCare~\cite{inc385}\newline EV3 & Situated practice & Students set study goals, kept a procrastination diary and scheduled practice. & An avatar or a psychologist gave feedback. & Randomised comparison of digital and psychologist guidance. & Reduce procrastination. & \textit{Therapeutic.} Procrastination fell in both groups by 12 weeks; digital guidance was non-inferior. \\

\rowcolor{VisualPaleSky}
\multicolumn{7}{@{}l}{\textbf{Monitoring and formulation}} \\
Monsenso~\cite{inc310}\newline EV2 & Guided progression & Patients logged mood, triggers and skills, plotted over time. & Therapists reviewed selected episodes with patients. & Interviews and usefulness ratings during DBT. & Recognise patterns and recall difficult situations in therapy. & \textit{Experiential.} Six of eight interviewees said the records helped them discuss difficult situations with their therapist. \\
\midrule
Mental Health America reframing tool~\cite{inc059}\newline EV3 & Dialogic reflection & Users enter a thought, label thinking traps, then select, edit or replace a model-generated reframe. & The user judges each reframe; flag review happens later. & Randomised feature comparisons in a public deployment ($n=2{,}165$ for editing). & Find a believable alternative and ease immediate distress. & \textit{Therapeutic.} Negative emotion fell 2.19 points with the option to revise a reframe and 1.77 without. \\
\midrule
YourSkills VR~\cite{inc481}\newline EV3 & Embodied rehearsal & During a virtual provocation, children recognised signs of anger and rehearsed a response. & The therapist chose the scene and voiced the character. & Randomised trial against roleplay and usual care. & Recognise anger early and avoid aggression. & \textit{Therapeutic.} Change favoured VR on six of seven aggression measures versus usual care and four of seven versus roleplay. \\
\midrule
ABC comic journal~\cite{inc102}\newline EV2 & Human-\allowbreak{}mediated bridge & Students entered an event, thought or feeling, and response; the system illustrated them. & Teachers could comment on journals. & Pre--post survey in 36 students. & Relate events, interpretations and feelings. & \textit{Experiential.} Mean satisfaction was 8/10. Emotion awareness rose for 15 students, was unchanged for 20 and fell for one. \\
\midrule
Sleep Catcher~\cite{inc229}\newline EV0 & Situated practice & A morning diary showed sensor estimates that users could correct. & Therapists could review entries. & Technical tests of storage and syncing. & Record sleep with less recall effort. & \textit{Delivery.} Beta testers struggled to set up the app and devices alone. No patient outcomes were reported. \\
\bottomrule
\end{tabular}
\arrayrulecolor{black}
\end{table*}

\begin{table*}[!tp]
\ContinuedFloat
\centering
\footnotesize
\setlength{\tabcolsep}{2pt}
\renewcommand{\arraystretch}{1.12}
\arrayrulecolor{VisualRule}
\caption[]{CBT practice and reported outcomes (continued).}
\Description{The final eleven rows cover regulation and coping, social and interpersonal skills and problem solving, psychoeducation and recognition, and other CBT practice.}
\begin{tabular}{@{}>{\raggedright\arraybackslash}p{\dimexpr.143\linewidth-4pt\relax}>{\raggedright\arraybackslash}p{\dimexpr.109\linewidth-4pt\relax}>{\raggedright\arraybackslash}p{\dimexpr.171\linewidth-4pt\relax}>{\raggedright\arraybackslash}p{\dimexpr.112\linewidth-4pt\relax}>{\raggedright\arraybackslash}p{\dimexpr.130\linewidth-4pt\relax}>{\raggedright\arraybackslash}p{\dimexpr.142\linewidth-4pt\relax}>{\raggedright\arraybackslash}p{\dimexpr.193\linewidth-4pt\relax}@{}}
\WorkedCaseTableHeader \\
\midrule
\rowcolor{VisualPaleSky}
\multicolumn{7}{@{}l}{\textbf{Regulation and coping}} \\
See~\cite{inc303}\newline EV3 & Guided progression & Children chose responses to school problems, then saw a character model a helpful one. & Independent clinicians assessed the children. & Controlled study with post-test and follow-up. & Use helpful thoughts to cope at school. & \textit{Therapeutic.} Groups differed over time in academic self-concept and social inclusion, but not in coping. \\
\midrule
Pocket Skills~\cite{inc043}\newline EV2 & Dialogic reflection & Users chose a skill, followed prompts and rated emotion or distress. & The study team released modules. & Before-and-after ratings for 258 uses by 69 users. & Regulate emotions and tolerate distress. & \textit{Therapeutic.} Ratings fell 0.98 points after emotion regulation and 0.45 after distress tolerance (five-point scales). \\
\midrule
RelieVRx~\cite{inc208}\newline EV3 & Embodied rehearsal & At home, users' breathing controlled sights and sounds in VR. & None; independent home use. & Randomised trial against sham VR, 12-month follow-up. & Regulate pain and reduce its interference. & \textit{Therapeutic.} At 12 months, pain intensity fell 1.7 vs 1.2 points and interference 1.9 vs 1.3 (skills vs sham). \\
\midrule
SilverCloud~\cite{inc034}\newline EV3 & Human-\allowbreak{}mediated bridge & Clients used a worry exercise and chose entries to share. & A practitioner reviewed progress weekly. & Qualitative analysis of 100 clients within an RCT. & Use coping strategies when anxious or low. & \textit{Experiential.} 75 of 100 hoped to gain self-management skills; 36 said they did. \\
\midrule
Mirror self-instruction interface~\cite{inc083}\newline EV1 & Situated practice & Users read a coping statement beside a live image of their face. & The team supplied the statements. & Same words in a plain frame or a speech bubble pointing to the face. & Experience a supplied statement as one's own. & \textit{Experiential.} Words in the speech bubble felt more like participants' own thoughts. \\

\rowcolor{VisualPaleSky}
\multicolumn{7}{@{}l}{\textbf{Social and interpersonal skills and problem solving}} \\
Join-In Suite~\cite{inc030}\newline EV1 & Guided progression & Two children had to agree on a move before the tabletop game advanced. & The therapist held a third vote and could pause play. & Observation of eight children and two therapists. & Take turns and agree on a solution. & \textit{Experiential.} When one child told a partner what to choose, the therapist withheld her vote so the partner could propose a solution. \\
\midrule
Gambling CBT homework app~\cite{inc492}\newline EV2 & Human-\allowbreak{}mediated bridge & Clients identified a trigger and planned an alternative activity. & Therapists reviewed completion. & 15 app users vs 15 matched historical paper users. & Plan and carry out alternatives to gambling. & \textit{Delivery.} App users completed 2.33 assignments on average, versus 1.13 on paper. \\

\rowcolor{VisualPaleSky}
\multicolumn{7}{@{}l}{\textbf{Psychoeducation and recognition}} \\
Gisselle's Adventure~\cite{inc070}\newline EV1 & Guided progression & Players watched a peer help Gisselle name her feelings, then started conversations as Gisselle. & None; scripted characters. & Randomised comparison with one PEERS session. & Understand social avoidance and practise starting conversations. & \textit{Therapeutic.} Social anxiety fell in both groups, without a significant difference. \\
\midrule
Vil Du?!~\cite{inc418}\newline EV2 & Human-\allowbreak{}mediated bridge & Children and therapists used on-screen characters to talk about touch. & The therapist could ask the child to show what they meant. & Interviews with ten therapists. & Communicate about touch and recognise boundaries. & \textit{Delivery.} Six therapists used the game to teach which kinds of touch are appropriate. \\

\rowcolor{VisualPaleSky}
\multicolumn{7}{@{}l}{\textbf{Other CBT practice}} \\
Chronicles~\cite{inc033}\newline EV1 & Guided progression & Students chose responses to events in a story about university life. & None; scripted options. & Two-week trial against a thought diary and a waiting list. & Recognise unhelpful interpretations and respond differently. & \textit{Therapeutic.} PHQ-9 fell from 13.45 to 8.25 with the game, which also improved identification of distorted thoughts more than the diary. \\
\midrule
VR Photoscan~\cite{inc365}\newline EV2 & Embodied rehearsal & Clients revisited a personal trauma setting in VR and separated past danger from present safety. & Therapists selected scenes and guided the exercise. & Pre--post case series, four completers. & Reduce the distress of a traumatic memory. & \textit{Therapeutic.} Three of four improved reliably; one reported more distress. \\
\bottomrule
\end{tabular}
\arrayrulecolor{black}
\end{table*}

\subsection{RQ1: The same practice label covered different therapeutic work}
\label{subsec:rq1}

\begin{figure*}[!tp]
  \centering
  \includegraphics[width=0.94\textwidth]{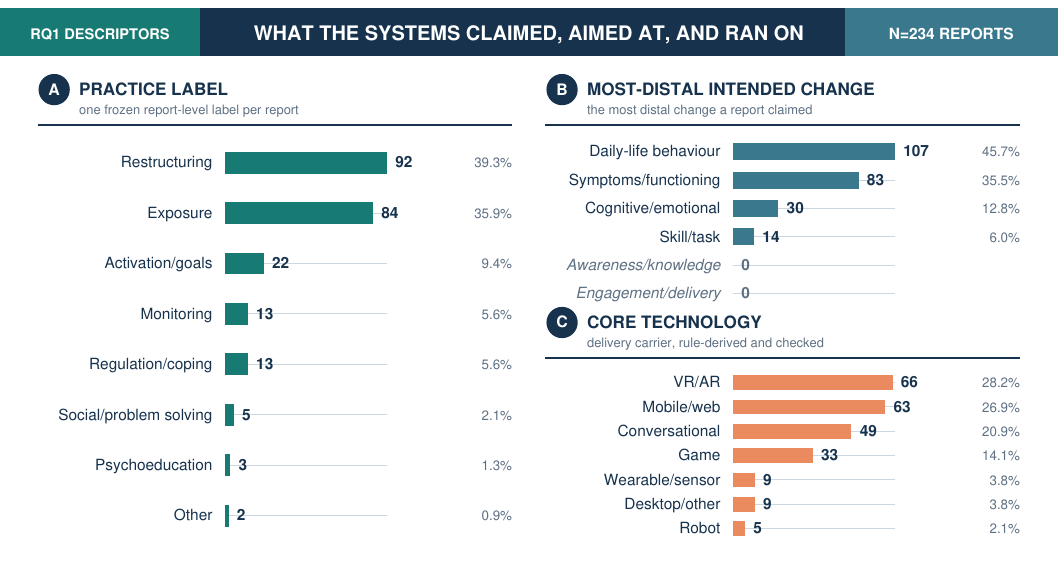}
  \caption{Three report-level descriptors across the 234 included reports, one value per report. (A) Report-level practice label. (B) Most-distal intended change, the furthest change a report intended to support. (C) Core technology. Per-report values are listed in Appendix~\ref{app:common-report-matrix}.}
  \Description{Three horizontal bar-chart panels with one value per report. Panel A, practice label: restructuring 92, exposure 84, activation or goals 22, monitoring 13, regulation or coping 13, social or problem solving 5, psychoeducation 3, other 2. Panel B, most-distal intended change: daily-life behaviour 107, symptoms or functioning 83, cognitive or emotional 30, skill or task 14, awareness or knowledge 0, engagement or delivery 0. Panel C, core technology: VR or AR 66, mobile or web 63, conversational 49, game 33, wearable or sensor 9, desktop or other 9, robot 5. Each bar carries its count and percentage of 234.}
  \label{fig:rq1-distributions}
\end{figure*}

\textbf{CBT practices.} \textit{Cognitive restructuring or reappraisal} was the most common primary practice (92 of 234 reports, Figure~\ref{fig:rq1-distributions}A). In \textit{Merlynne}, players wrote replies to help a character reinterpret a troubling situation~\cite{inc007}. In \textit{Flip*Doubt}, participants rated three crowd-written alternatives to a troubling thought they had posted~\cite{inc060}. \textit{Exposure or behavioural experiments} (84 reports) involved facing fears or testing predictions. On a virtual balcony, participants reached for an object beyond the railing~\cite{inc317}. Twenty-two reports described \textit{behavioural activation or goal work}. In \textit{Phoenix}, participants could plant and water seeds on a virtual farm. A clinician helped them plan activities to try between sessions~\cite{inc211}. For \textit{monitoring or formulation} (13 reports), \textit{Monsenso} users could record their mood and what happened before an emotional reaction~\cite{inc310}. Another 13 covered \textit{regulation or coping}, including silently reading a coping statement. Five reports covered \textit{social skills or problem solving}. In \textit{Join-In Suite}, children had to agree on a move. Three reports covered \textit{psychoeducation or recognition}, including identifying emotions (Table~\ref{tab:interaction-mechanism-exemplars}). Other CBT practices (two reports) included distinguishing trauma reminders from present safety cues~\cite{inc365}. No report primarily addressed relapse prevention or maintenance.

\textbf{Intended change.} Reports could name several aims. Skill or task performance was the most common (185 reports). Children in \textit{Triangle of Life} practised classifying a character's statement as a thought, feeling or behaviour~\cite{inc021}. Cognitive or emotional change (168) included reinterpreting one's own thought in \textit{Flip*Doubt}~\cite{inc060}. Awareness or knowledge was an aim in 125 reports. In \textit{VR-STINAT}, participants identified automatic thoughts in six virtual scenes, then kept a week-long thought record to recognise them in daily life~\cite{inc192}. \textit{Pocket Skills} used reminders to encourage between-session practice (engagement or delivery, 44 reports)~\cite{inc042}.

Of 175 reports targeting daily-life behaviour, 107 named it as their furthest aim (Figure~\ref{fig:rq1-distributions}B), including 43 restructuring and 40 exposure reports. Veterans used \textit{PE Coach} to plan between-session exposures so they could approach situations they usually avoided~\cite{inc380}. Symptoms, functioning or wellbeing was the furthest aim in 83 reports, including 26 restructuring and 37 exposure reports. Shin et al.'s programme aimed to reduce panic severity through exposure to situations such as a crowded virtual lift~\cite{inc508}.

\begin{figure*}[!tp]
  \centering
  \includegraphics[width=0.94\linewidth]{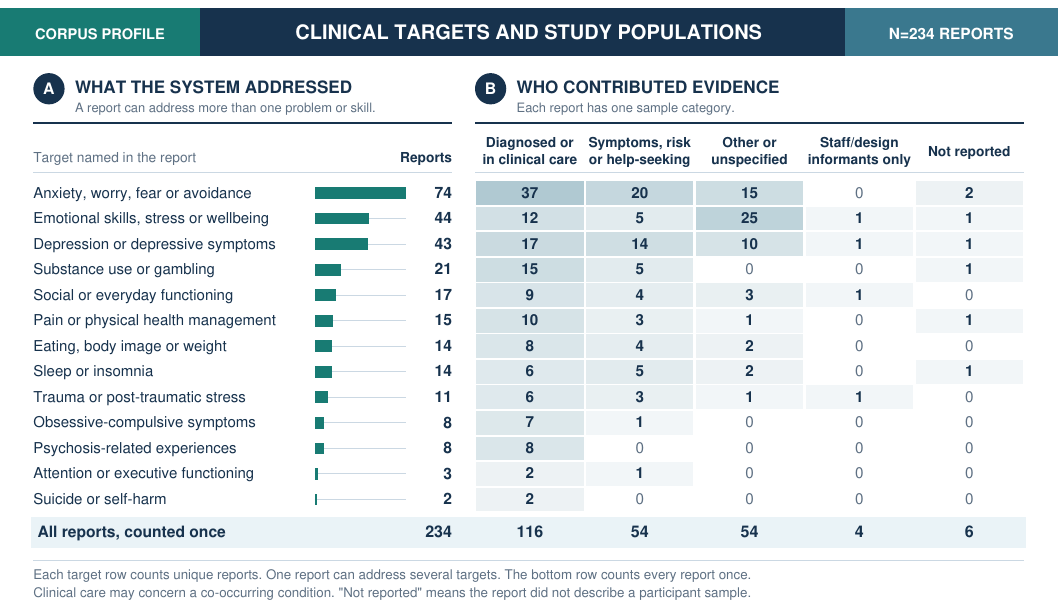}

  \caption{Clinical targets and study populations across 234 reports. Panel A counts reports targeting a problem or skill. Panel B groups those reports by who contributed evidence. A report can appear in several target rows. The bottom row counts each report once. \emph{Not reported} indicates that the report did not describe a participant sample.}
  \Description{The matrix shows 13 clinical targets and five sample categories. Anxiety, worry, fear or avoidance appears in 74 reports, emotional skills, stress or wellbeing in 44, and depression or depressive symptoms in 43. Counting each of the 234 reports once, 116 described participants who were diagnosed or in clinical care, 54 recruited on the basis of symptoms, risk or help-seeking, 54 described other or unspecified samples, and four included only staff or design informants. Six did not report a participant sample.}
  \label{fig:clinical-targets-samples}
\end{figure*}

Figure~\ref{fig:clinical-targets-samples} shows who took part. Of 74 reports on anxiety, worry, fear or avoidance, 37 included people with a diagnosis or in clinical care, as did 17 of 43 reports on depression or depressive symptoms. A further 20 anxiety reports and 14 depression reports used symptoms, risk or help-seeking as entry criteria. Among 44 reports on emotional skills, stress or wellbeing, 25 described other or unspecified samples.

\subsection{RQ2: Interaction configurations organised the therapeutic work}
\label{subsec:rq2}

We coded 429 interaction instances (1.83 per report), recording what initiated each CBT task, what determined the response and what followed. Another person initiated 152 instances (35.4\%), the system 95 (22.1\%), the user 71 (16.6\%) and a fixed protocol 51 (11.9\%). Initiative was joint in 48 (11.2\%) and unclear in 12. Responses drew on current user input (200, 46.6\%), scripts or fixed content (192, 44.8\%) and human judgement or authorship (175, 40.8\%). Common responses included prompts or explanations (211), human or social responses (151) and simulated or represented consequences (141). We assigned each report one configuration from its primary interaction type (Appendix~\ref{app:common-report-matrix}). Individual steps could combine features of several configurations. Table~\ref{tab:practice-configuration-evidence} shows the practices and evidence tiers for each configuration.

\subsubsection{CBT practice configurations}

\noindent\textbf{Guided progression} (65 reports): In this configuration, steps, levels, tasks, or rewards define the CBT practice, and the system or a fixed curriculum decides on the next action to be taken by the participant. Cognitive restructuring (31 reports) and exposure (17) are its main practices, and its evidence is split between formative studies (24 at EV1) and controlled outcomes (23 at EV3). In a gamified cognitive-restructuring game, a narrative event presents a trigger, the player observes a belief and its consequence, disputes the pattern, and completes a mini-game; scripted content and task state decide what consequence is shown and what reward follows, and no one has a live role during play~\cite{inc392}.

\textbf{Dialogic reflection} (51 reports): A person describes a thought, concern, or situation and receives a question, explanation, or tailored response. Within this configuration, the most used practice is cognitive restructuring (28 reports), and formative evaluations were the most common (22 reports at EV1). For example, in a social-robot session, a scheduled turn invites the user to identify an unhelpful thinking pattern, discuss it, and consider another interpretation of the situation; the curriculum and the user's words shape automated replies, while a researcher can intervene by speaking through the robot using a Wizard-of-Oz interface~\cite{inc088}. In Sharma et al.'s tool the same move is made without a curriculum: the person names a thinking trap, a language model proposes reframes, and the person chooses, edits, or rejects one~\cite{inc059}. These systems differ in how responses are produced and who judges whether a response is relevant to the user's situation.

\textbf{Embodied rehearsal} (58 reports): Virtual or physical action makes a situation available for practice. Exposure accounts for 39 of the 58 reports, all reports included a user evaluation (EV1--EV3), and controlled outcome evaluations were the most common (24 reports at EV3). In a virtual-reality phobia intervention for autistic young people, a therapist or the child opens a graded scene, the child rates a feeling thermometer and rehearses coping statements before approaching the feared stimulus, and the therapist's judgement sets the pace, dose, and defines the rules for ending~\cite{inc345}.

\textbf{Human-mediated bridge} (30 reports): Records or reports of difficulty move between the participant and a therapist or supporter, who can use them to plan the next exercise. Cognitive restructuring (10) and exposure (8) lead, and field studies or uncontrolled evaluations were the most common (14 reports at EV2). With \textit{PE Coach}, patients could replay the previous session's imaginal-exposure recording at home, practise real-world exposure and log distress for review at their next visit. The 14 veterans reporting on homework met the frequency criterion for real-world exposure 88\% of the time with the app and 65\% without it~\cite{inc380}. Stawarz et al.'s platform, counted under guided progression, also contains this exchange. Patients chose which completed worksheets to share with their therapist~\cite{stawarz2020integrating}.

\textbf{Situated practice} (30 reports): This configuration groups sensor- or context-adaptive practice (15 reports), record--review--reflect arrangements (10), and on-demand practice (5). The next step depends on sensed conditions, accumulated records, or when the user chooses to practise. Cognitive restructuring (12) and exposure (9) lead, and the evidence is spread across tiers (10 at EV1, 9 at EV2, 8 at EV3, and 3 at EV0). %In \textit{OlfaCare}, users could trigger a scent cue when they wanted help regulating their emotions~\cite{inc001}.

The same technology supported different CBT practices, and different technologies organised similar therapeutic work: cognitive restructuring spread across all five configurations, whereas reports sharing a configuration resembled one another in who initiated a step, what shaped the return, and who could stop it.

\subsubsection{Technology} The most common primary technologies were VR or AR environments (66 reports), mobile or web applications (63), and conversational agents (49), followed by serious games (33), wearable or sensor systems (9), other software (9), and social robots (5).  We found source evidence of a generative language model  producing material during use in 12 of 234 reports (5.1\%). All 12 were published from 2023 onwards. One further report used model-generated text prepared before the study~\cite{inc083}. Two reports described automated responses in too little detail to determine how those responses were generated~\cite{inc151,inc155}.%

\subsubsection{Who was behind the interface} \label{behindtheinterface}

\begin{figure*}[!tp]
  \centering
  \includegraphics[width=\textwidth]{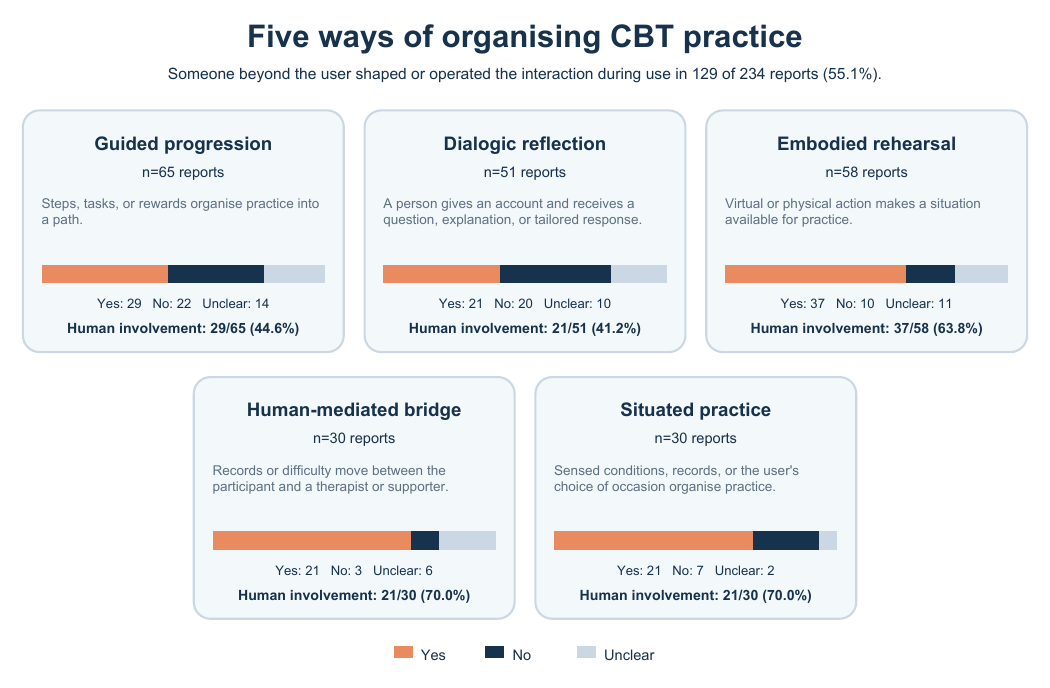}
  \caption{Five ways of organising the CBT interaction steps in Figure~\ref{fig:practice-interaction-evidence}, with one primary configuration per report. The bars show whether another person shaped or operated the interaction during use: yes (129 reports), no (62), or unclear (43).}
  \Description{Five panels compare interaction configurations and whether another person shaped or operated the interaction during use. Each stacked bar is ordered yes, no, then unclear. Guided progression: 29 yes (44.6 percent), 22 no, and 14 unclear, out of 65 reports. Dialogic reflection: 21 yes (41.2 percent), 20 no, and 10 unclear, out of 51 reports. Embodied rehearsal: 37 yes (63.8 percent), 10 no, and 11 unclear, out of 58 reports. Human-mediated bridge: 21 yes (70.0 percent), 3 no, and 6 unclear, out of 30 reports. Situated practice: 21 yes (70.0 percent), 7 no, and 2 unclear, out of 30 reports. Overall, 129 of 234 reports (55.1 percent) described human involvement during use.}
  \label{fig:configurations-runtime-human}
\end{figure*}

In more than half the reports (129/234; 55.1\%), someone other than the user shaped delivery or use (Figure~\ref{fig:configurations-runtime-human}). Only 21 of these reports had a human-mediated bridge as their primary configuration. The other 108 included, for example, therapists adjusting scenes during exposure and helpers calling between chatbot lessons~\cite{inc449,inc186}. Of the 62 reports coded as having no human involvement during use, 35 recorded work on design or content. In a virtual coach for public-speaking anxiety, a clinical psychologist wrote 49 alternative thoughts. The team analysed these examples to build the rules the coach used to generate a response~\cite{inc052}.

Research domains dictated what part of the work is brought into view. Clinical or medical reports most often described delivery and monitoring, with people deciding whether an exercise was suitable, setting its pace, and responding to difficulty. HCI reports most often described design and content authoring. In 22 of the 74 HCI reports we also coded a role specific to the study. In one prototype, researchers manually released a scent cue after a participant set a goal~\cite{inc001}. In another, an operator chose when a conversational agent should ask a follow-up question~\cite{inc028}.

Producing a response and checking it could fall to different people on different schedules. These roles are enacted by researchers (study authors) \cite{inc088,inc192}, therapists and clinicians \cite{inc126,inc345}, design teams \cite{inc392}, or even crowd workers \cite{inc060}. In Sharma et al.'s language-model tool, users could flag suggestions they found unsuitable~\cite{inc059}. Other studies described support at the point of difficulty. During an immersive intervention for people with intellectual disabilities and substance-use disorders, therapists stayed nearby and one participant stopped because of fear~\cite{inc505}.
 
\textbf{Therapist involvement}: In \textit{gNats}, a therapist helped adolescents interpret negative automatic thoughts expressed through characters and metaphors~\cite{inc011}. Users made that judgement themselves in two self-guided tools. They assessed a model-generated reframe in Sharma et al.'s tool~\cite{inc059} and answered Socratic questions before accepting, deferring or overriding a sleep recommendation in \textit{SleepPathfinder}~\cite{inc510}. In Pot-Kolder et al.'s intervention for paranoia, therapists set virtual characters' number, gaze, hostility and speech while patients tested feared predictions~\cite{inc449}. In Shin et al.'s panic intervention, users selected scenes and difficulty, watched a virtual therapist model coping and chose when to repeat or intensify exposure~\cite{inc508}.% In Rezaee et al.'s contamination prototype, users ranked feared situations by difficulty, timed exercises, recorded responses and reviewed weekly progress~\cite{inc240}.

Two or more distinct interaction chains were described in 132/234 reports. We recorded who acted in each chain so that a therapist's involvement in one exercise could be distinguished from the user's work in another. The 12 reports with runtime generation used it for different parts of a system. One generated scripts for imaginal exposure from details the user supplied~\cite{inc014}. Another helped people work through materials assigned by a therapist between group CBT sessions~\cite{inc368}. In \textit{Emohaa}, the CBT exercises used templates and the optional emotional-support conversation used a generative model~\cite{inc251}.

\subsection{RQ3: Outcome focus and evidentiary reach}
\label{subsec:rq3}
\textbf{Evidentiary reach (EV)} described the scope of the reported evaluation: EV0, an implemented system without participant evaluation of use or response, although technical, expert, synthetic, or offline checks might be reported; EV1, usability, task, or single-session evaluation of use or immediate response; EV2, intended-user evaluation in context, a case study, or an uncontrolled pilot; and EV3, controlled or randomised evaluation of therapeutic or behavioural outcomes in a relevant population. Each report received its highest matching tier. We did not conduct formal risk-of-bias appraisal or pool effect sizes.

Outcome topics and evidentiary reach describe different aspects of the reports. The 775 outcome entries received 1,131 non-exclusive category assignments. Therapeutic and functional topics formed the largest category (281 entries across 174 reports); experiential and relational topics such as usability, acceptability, presence, or perceived helpfulness followed (204 entries, 144 reports), then engagement or maintenance (194; 137) and delivery, implementation, or access (146; 71). The broad safety audit flag covered 125 entries in 97 reports. The practice-proximal and transfer category, concerning the reappraisal, exposure, monitoring, or coping work a system asked people to undertake, covered 110 entries across 63 reports; other reported consequences accounted for 71 entries across 60 reports. For Table~\ref{tab:practice-configuration-evidence}, we also checked the source reports for assessments missing from the outcome entries. Delivery includes engagement and adherence as well as implementation and access.

Where outcomes were measured, they concerned people's experience and use of a system, the CBT work they undertook, or changes in symptoms or functioning. Experiential and engagement measures address whether people find a system usable or credible and whether they'd continue using it. Practice-proximal measures focus on the work itself: whether participants produce a believable alternative thought or complete a step in an exposure hierarchy. In one study, 20 healthy adults were asked to keep a daily thought record for seven days after virtual-reality training. Researchers scored how accurately participants identified negative automatic thoughts in those assigned records~\cite{inc192}. Therapeutic measures assess changes in symptoms or functioning over the programme.

We used a broader safety flag to capture material about risks and safeguards. It covered adverse-event and tolerability measures, observed problems such as simulator sickness or withdrawal, and implemented safeguards such as stopping rules or crisis routing. It also included privacy and data concerns, analyses of who could use a system, and the review team's concerns about missing safeguards.

Nine reports were EV0, 74 EV1, 71 EV2, and 80 EV3. EV1 was the largest group among HCI-oriented reports (39/74), whereas EV3 was the largest among psychology-oriented (17/33) and clinical or medical reports (50/127); EV2 accounted for 42/127 clinical or medical reports. The active period of use followed the same divide. A single session was the most common duration among HCI reports (27/74) and among EV1 reports (31/74), whereas five to twelve weeks was the most common among clinical or medical reports (41/127) and among EV3 reports (36/80), and a further 21/127 clinical or medical and 13/80 EV3 reports ran longer than twelve weeks. Only 2/80 EV3 reports were single sessions.

The studies also differed in what they evaluated. HCI design studies examined what happened during a prompt, task, or encounter: Kitson et al.'s co-design sessions with nine young people surfaced vividness, embodiment, social perspective, and the difficulty of constructing emotionally hard scenes~\cite{inc523}, and Sharma et al.'s language-model study tested the immediate effects of interface features in a single session~\cite{inc059}. Controlled clinical reports evaluated packages: Merry et al.'s \textit{SPARX} compared a seven-level computerised CBT programme with usual care and supported non-inferiority for the programme~\cite{inc466}, and Espie et al.'s automated online CBT-I evaluated sleep diaries, tailored sleep windows, scenario-based restructuring, reminders, and a moderated community as one intervention~\cite{inc522}.% Sharma et al. and the programme trials all met the EV3 criteria. Sharma et al. randomised a feature and measured the immediate emotional response. The programme trials compared everything a patient received over a course of treatment.

 Pot-Kolder et al.'s therapist-guided VR-CBT reduced paranoid ideation and anxiety while time spent with other people did not significantly increase at the end of treatment~\cite{inc449}. Jeppesen et al. compared ten sessions of VR-CBT for paranoia with ten sessions of standard CBT, both added to usual care. In post hoc analyses, the VR group spent longer in exposure and rated its quality more highly. The groups did not differ significantly on the primary outcome of persecutory ideation~\cite{inc160}. Rea et al.'s biofeedback-enhanced virtual CBT for adolescents with inflammatory bowel disease reported psychological and symptom gains alongside a null result for heart-rate variability and limited data on home practice~\cite{inc170}. Shin et al.'s self-guided VR-CBT for panic reported symptom improvement among completers alongside uneven attrition and simulator-sickness monitoring that did not feed back into delivery~\cite{inc508}.

These counts describe category coverage within reports, including measured results, claims, and explicit statements that a topic was not measured. At least one practice-proximal or transfer entry was coded in 63/234 reports (26.9\%): 25/74 EV1 reports (33.8\%), 18/71 EV2 reports (25.4\%), and 20/80 EV3 reports (25.0\%), and in none of the nine EV0 reports. The share with a practice-proximal entry was lower at EV3 than EV1. A further 87/234 reports (37.2\%) combined two or more described chains with no entry in that category, including 22/80 EV3 reports (27.5\%).

Practice-proximal or transfer entries were coded in 21/65 guided-progression reports (32.3\%), 18/58 embodied-rehearsal reports (31.0\%), 15/51 dialogic-reflection reports (29.4\%), and 8/30 situated-practice reports (26.7\%), but in 1/30 human-mediated-bridge reports (3.3\%). This was the lowest share with a practice-proximal entry among the five configurations.

These descriptive patterns were also present in reports naming CBT or cognitive therapy in the title or front matter. Among the 104 reports that name CBT or cognitive therapy in their title, restructuring (44) and exposure (40) remain the largest labels, runtime human involvement appears in 61, 54 describe more than one chain, and the share with a practice-proximal entry falls from 37.0\% at EV1 to 22.5\% at EV3; the 218 reports naming CBT in the title or front matter give the same ordering (supplement).

\subsection{Cross-RQ synthesis: The explanatory-resolution gap}
\label{subsec:cross-rq}

For each of the 31 worked cases in Table~\ref{tab:interaction-mechanism-exemplars}, we asked what the evaluation could tell us about the interaction described. Table~\ref{tab:evaluation-resolution} groups reports by what the study compared: versions of a step, a component within a shared procedure, or a whole programme. Where the study made no such comparison, we identified what its observations or participants' accounts covered. We use \textit{explanatory-resolution gap} when a report describes how a particular step should help, but its evaluation leaves that step's contribution open.

\begin{table*}[!tp]
\centering
\caption{What the 31 worked cases in Table~\ref{tab:interaction-mechanism-exemplars} evaluated. Each report appears once. EV denotes its highest evidence tier.}\label{tab:evaluation-resolution}
\begingroup
\renewcommand{\baselinestretch}{1}
\small
\setlength{\tabcolsep}{2pt}
\renewcommand{\arraystretch}{1.10}
\arrayrulecolor{VisualRule}
\begin{tabular}{@{}>{\raggedright\arraybackslash}p{\dimexpr.16\linewidth-4pt\relax}>{\raggedright\arraybackslash}p{\dimexpr.22\linewidth-4pt\relax}>{\raggedright\arraybackslash}p{\dimexpr.38\linewidth-4pt\relax}>{\raggedright\arraybackslash}p{\dimexpr.24\linewidth-4pt\relax}@{}}
\rowcolor{VisualNavy}
\color{white}\textbf{Unit examined} & \color{white}\textbf{What the study compared or examined} & \color{white}\textbf{Worked cases (EV)} & \color{white}\textbf{What the evidence leaves open} \\
\midrule
%\rowcolor{VisualPaleSky}
Interaction step (3) & Two versions of a specific interaction within the same task & Mental Health America reframing tool~\cite{inc059} (EV3). Acrophobia input modalities~\cite{inc317}, mirror self-instruction~\cite{inc083} (EV1). & Whether the response at this step carries over to later practice \\
\midrule
Component (7) & One part of a shared procedure or programme varied & \textit{PE Coach}~\cite{inc380}, StudiCare~\cite{inc385}, YourSkills VR~\cite{inc481} (EV3). Win-Win ASleep~\cite{inc054}, gambling CBT homework app~\cite{inc492} (EV2). Angela~\cite{inc052}, Moa~\cite{inc177} (EV1). & Which action within the component accounts for an observed difference \\
\midrule
%\rowcolor{VisualPaleSky}
Whole programme (10) & A complete intervention evaluated against an alternative, over time or through participants' accounts & \textit{See}~\cite{inc303}, SilverCloud~\cite{inc034}, RelieVRx~\cite{inc208} (EV3). Social robot CBT~\cite{inc088}, VR for phobias in autistic young people~\cite{inc345}, ABC comic journal~\cite{inc102}, VR Photoscan~\cite{inc365} (EV2). Phoenix~\cite{inc211}, Gisselle's Adventure~\cite{inc070}, Chronicles~\cite{inc033} (EV1). & Which steps or forms of support contributed to the outcome \\
\midrule
Step examined without a step comparison (9) & Logs, ratings, observations or accounts of a step during use & Integrated CBT platform~\cite{stawarz2020integrating}, Pocket Skills~\cite{inc043}, Monsenso~\cite{inc310}, Vil Du?!~\cite{inc418} (EV2). \textit{Flip*Doubt}~\cite{inc060}, VR-STINAT~\cite{inc192}, \textit{OlfaCare}~\cite{inc001}, Irritable bowel syndrome exposure prototype~\cite{inc126}, Join-In Suite~\cite{inc030} (EV1). & How a different version of the step would have affected the response \\
\midrule
%\rowcolor{VisualPaleSky}
No target-user practice outcome (2) & Development, playtesting or technical testing & BlueLine ABCDE game~\cite{inc392}, Sleep Catcher~\cite{inc229} (EV0). & What happens when intended users practise CBT with the system \\
\bottomrule
\end{tabular}
\arrayrulecolor{black}
\endgroup
\Description{The 31 reports are divided into five groups. Three compared versions of a single interaction step, seven varied one component, and ten evaluated a whole programme. Nine examined a step through logs, ratings, observations or participants' accounts without comparing versions. Two reported development or testing without a practice outcome for intended users. The final column explains what each comparison leaves open, such as which step contributed to a whole-programme outcome.}
\end{table*}

\textit{Step-level contrasts.} Three studies varied a specific interaction. Sharma et al. randomised access to a feature for requesting revisions to a suggested reframe. People offered the feature reported a larger immediate reduction in the intensity of their negative emotion. The study did not test whether they could later reframe a thought independently~\cite{inc059}. On the same virtual balcony, Kritikos et al. compared hand controllers with a motion camera and measured presence~\cite{inc317}. Hyodo et al. displayed the same self-instruction in a plain frame or a speech bubble pointing to the user's face and asked whether the words felt like the user's own~\cite{inc083}.

\textit{Component contrasts.} Seven reports varied part of a shared procedure. Before giving a speech, participants in Angela held either a CBT conversation or a social conversation with the same agent. The comparison covered the whole conversation, and participants rated their nervousness at the speech~\cite{inc052}. Moa added a chatbot to a to-do app and measured procrastination~\cite{inc177}. YourSkills retained the CBT exercises and varied whether children rehearsed in VR or through roleplay~\cite{inc481}. StudiCare compared a psychologist's guidance with automated guidance that also differed in timing and personalisation~\cite{inc385}. With \textit{PE Coach}, the crossover comparison addressed exposure homework with and without the app. Symptom scores covered the course of treatment~\cite{inc380}. Win-Win ASleep tracked adherence across a fixed sequence of paper and app phases with different therapist support~\cite{inc054}. The gambling homework study compared completed assignments with those of historical clients who used paper~\cite{inc492}. Changes over time and differences between clients limit those last two comparisons.

\textit{Whole-programme evaluations.} Ten reports evaluated a complete intervention. Chronicles compared a story game with a separate thought-diary app and a waiting list~\cite{inc033}. RelieVRx used the same headset in both groups, but replaced the entire skills course with two-dimensional nature content. The twelve-month pain outcomes cover the course as a whole. The trial leaves the contribution of breath-driven feedback open~\cite{inc208}. In the social robot study, a researcher could speak through the robot, and depression scores were measured before and after the seven-session course~\cite{inc088}. SilverCloud drew on feedback from 100 clients in a larger trial. Their accounts describe their experience of guided treatment~\cite{inc034}. The \textit{See} trial found group-by-time differences in academic self-concept and social inclusion. Neither the approach nor the avoidance coping scale showed a group-by-time difference~\cite{inc303}.

\begin{table*}[!tp]
\centering
\small
\setlength{\tabcolsep}{3pt}
\renewcommand{\arraystretch}{1.16}
\caption{CBT practices, interaction configurations and outcomes assessed across 234 reports. Each report has one primary practice, one primary configuration and one highest evidence tier (EV0--EV3).}
\label{tab:practice-configuration-evidence}
\begin{tabularx}{\textwidth}{@{}>{\raggedright\arraybackslash}X *{5}{>{\centering\arraybackslash}p{0.070\textwidth}} *{4}{>{\centering\arraybackslash}p{0.035\textwidth}} >{\centering\arraybackslash}p{0.035\textwidth}@{}}
\arrayrulecolor{VisualRule}
\rowcolor{VisualNavy}
\color{white}\textbf{Report-level practice label} & \color{white}\textbf{Guided\newline prog.} & \color{white}\textbf{Dialogic\newline refl.} & \color{white}\textbf{Embod.\newline reh.} & \color{white}\textbf{Human\newline bridge} & \color{white}\textbf{Situated\newline practice} & \color{white}\textbf{EV0} & \color{white}\textbf{EV1} & \color{white}\textbf{EV2} & \color{white}\textbf{EV3} & \color{white}\textbf{All} \\
\midrule
Cognitive restructuring/reappraisal & 31 & 28 & 11 & 10 & 12 & 2 & 40 & 18 & 32 & 92 \\
Exposure/behavioural experiments & 17 & 11 & 39 & 8 & 9 & 1 & 20 & 30 & 33 & 84 \\
Behavioural activation/goal work & 6 & 7 & 3 & 3 & 3 & 4 & 5 & 8 & 5 & 22 \\
Monitoring/formulation & 3 & 3 & 1 & 3 & 3 & 1 & 1 & 7 & 4 & 13 \\
Regulation/coping & 2 & 2 & 3 & 3 & 3 & 1 & 2 & 5 & 5 & 13 \\
Social/interpersonal/problem solving & 3 & 0 & 0 & 2 & 0 & 0 & 3 & 1 & 1 & 5 \\
Psychoeducation/recognition & 2 & 0 & 0 & 1 & 0 & 0 & 2 & 1 & 0 & 3 \\
Other CBT practice & 1 & 0 & 1 & 0 & 0 & 0 & 1 & 1 & 0 & 2 \\
\midrule
All reports & 65 & 51 & 58 & 30 & 30 & 9 & 74 & 71 & 80 & 234 \\
\bottomrule
\end{tabularx}\par
\begingroup
\begin{tabular*}{\textwidth}{@{\extracolsep{\fill}}l *{8}{c}@{}}
& \multicolumn{4}{c}{\textit{Highest evidence tier}} & \multicolumn{3}{c}{\textit{Reports assessing each outcome}} & \\
\cmidrule(lr){2-5}\cmidrule(lr){6-8}
\textbf{Primary configuration} & \textbf{EV0} & \textbf{EV1} & \textbf{EV2} & \textbf{EV3} & \textbf{Therapeutic} & \textbf{Experiential} & \textbf{Delivery} & \textbf{$N$} \\
\midrule
Guided progression & 3 & 24 & 15 & 23 & 43 & 50 & 55 & 65 \\
Dialogic reflection & 2 & 22 & 12 & 15 & 38 & 41 & 42 & 51 \\
Embodied rehearsal & 0 & 13 & 21 & 24 & 50 & 44 & 49 & 58 \\
Human-mediated bridge & 1 & 5 & 14 & 10 & 22 & 26 & 27 & 30 \\
Situated practice & 3 & 10 & 9 & 8 & 20 & 25 & 23 & 30 \\
\midrule
All reports & 9 & 74 & 71 & 80 & 173 & 186 & 196 & 234 \\
\bottomrule
\end{tabular*}\endgroup\par
{\footnotesize\raggedright Each row uses all reports in that configuration as its denominator. A report counts once in each outcome column for which the study documented a measure or observation. The three columns can overlap.\par}
\arrayrulecolor{black}
\Description{The upper panel groups all 234 reports by primary practice and gives their counts by configuration and by highest evidence tier. Cognitive restructuring or reappraisal accounts for 92 reports, and exposure or behavioural experiments for 84. The lower panel groups reports by configuration. Across all reports, 9 reached EV0, 74 EV1, 71 EV2 and 80 EV3. Therapeutic outcomes were assessed in 173 reports, experiential outcomes in 186 and delivery outcomes in 196. A report can contribute to several outcome domains.}
\end{table*}

\textit{Steps examined during use.} Nine reports traced a step without assigning users to different versions of it. In \textit{Flip*Doubt}, users rated crowd-written reframes. The researchers then coded the tactics and examined their association with the ratings~\cite{inc060}. VR-STINAT assessed how accurately participants identified automatic thoughts in homework records~\cite{inc192}. Pocket Skills had paired emotion or distress ratings for 258 uses of a skill~\cite{inc043}. Stawarz et al. counted worksheet entries and how many of those entries patients shared with a therapist~\cite{stawarz2020integrating}. Interviews also provided evidence about particular steps, such as therapists using Vil Du?! to discuss touch with children~\cite{inc418}. Two further reports described prototype playtesting or technical testing without reporting how intended users fared when practising CBT~\cite{inc392,inc229}.

Evidentiary reach and the unit examined answered different questions. The EV3 reframing study linked access to one feature to an immediate change in emotion~\cite{inc059}. The EV3 RelieVRx trial measured pain after a complete course of treatment~\cite{inc208}. Other clinical trials in the wider review likewise assessed depression after \textit{SPARX}, sleep after online CBT for insomnia, or paranoia after a course of VR-CBT~\cite{inc466,inc522,inc449}. For designers choosing how to present a prompt, a comparison that varies the prompt can show what it changes during use. To learn whether people can then use the skill unaided, the evaluation also needs to follow them beyond that interaction.

\section{Discussion}\label{sec:discussion}

In this scoping review, we sought to understand how CBT practices are delivered through interactive systems, and what changes these interventions are intended to produce (RQ1); how these practices are carried out through interactions among users, interactive systems, and, where present, other people involved in delivery or support (RQ2); and what therapeutic, experiential, and delivery outcomes are reported for these systems, and which study designs and measures are used to evaluate them (RQ3). Our corpus included 234 reports on interactive systems that deliver 8 CBT practices though 5 interaction configurations. %We identified eight CBT practices and derived five interaction configurations employed by interactive systems to deliver CBT practices: Guided Progression, Dialogic Reflection, Embodied Rehearsal, Human-mediated Bridge, and Situated Practice. 
We also identified four categories of evidentiary reach that showed discrepancies in what is evaluated and how systems are evaluated. Building on this, we next discuss how design decisions can impact CBT practice and intended outcomes. %In parallel, we extend the discussion to provide design implications and future directions for research on CBT interactive systems.

\subsection{Same practice label but different approaches to delivery lead to tensions} 
By answering RQ1, our intent was to map out the CBT practices that interactive systems deploy and the changes that they are intended to elicit. Our analysis showed that, while the practices shared the same label, nuances in content delivery presented tensions that could impact the effectiveness of the intervention and the intended outcomes of the practice (expected changes).

Cognitive restructuring or reappraisal (92/234 reports) is the most frequently deployed CBT practice among the interactive systems in our corpus. Cognitive restructuring as a practice requires reflection on, recognition of, and reframing of automatic thought patterns with the goal of reaching more balanced emotional and affective states. The effectiveness of the practice depends on the user's ability to engage with their thought patterns and reframe them into more constructive statements. However, our findings showed two approaches to delivering the cognitive reappraisal practice. One approach prompts and guides users to reframe their thoughts. The other approach, found in 12 of the analyzed systems, supports the cognitive reappraisal practice by offering users ``more suitable thoughts'' to choose from.

Such an approach creates a tension with the mechanism on which the practice relies. In their seminal work, Slamecka and Graf introduced \textit{the generation effect}: across a series of experiments, participants remembered words they generated themselves better than the same words when they had only read them \cite{slamecka1978generation}.
One explanation is that generating requires more elaborative processing than reading \cite{bertsch2007generation}.
If reappraisal works partly because people learn to produce balanced alternatives to their automatic thoughts, then systems that present ready-made reframes for users to select may relieve distress in the moment while doing less to build the skill itself. In Sharma et al.'s study, participants in both groups received three suggested reframes generated by AI. Those offered the option to ask the model to revise a suggestion reported a mean drop of 2.19 points in negative emotion intensity after the exercise, compared with 1.77 points in the group without that option~\cite{inc059}. In a separate study of AI-assisted decision-making, Buçinca et al. found that participants rated designs that required more deliberation less favourably~\cite{bucinca2021trust}. Sharma et al. measured how participants felt immediately after the exercise. Whether choosing or revising a suggested reframe helps people generate a balanced alternative on their own later remains an open question.

We also recommend that researchers identify the core causal mechanism of each CBT practice they intend to implement, and choose an interaction configuration that enacts that mechanism rather than bypassing it. A \textit{Theory of Change} offers a structured way to do this \cite{de2014theory}. It maps the causal pathway from an intervention's activities to its intended long-term outcome, makes explicit the assumptions linking each step, and provides indicators for evaluating every stage of that pathway rather than only its endpoint \cite{de2014theory}. For reappraisal, such a chain might run from the interaction (a prompt to reframe vs.\ a list of suggested reframes), through the mechanism (the user generating an alternative thought), to a proximal outcome (the ability to reframe without system support), an intermediate outcome (reframing in everyday situations), and finally to symptom change. Making this chain explicit has two implications for design. First, it turns configuration choice into a question of compatibility: a practice whose mechanism is self-generation fits configurations that scaffold the user's own reframing, such as dialogic prompting with suggestions that fade over time, better than ones that hand over the final suggestion. Second, it shows which outcomes a study must measure to test its own design rationale. Of the 30 reports on human-mediated bridges, only one included an outcome entry about practice performance or transfer to another context (Section~\ref{subsec:rq3}). Requiring a \textit{Theory of Change} at the design stage would make these missing links visible, and would let the field accumulate evidence on which configurations are better suited to supporting which practices.

\subsection{Who creates the practice content can alter the outcomes}

Another tension that surfaced in our findings regarding the cognitive reappraisal practice concerns the question: who creates the content---the ``reframed thoughts''? Our analysis identified three sources of reframed thoughts beyond the users themselves, each introducing different types of challenges to be addressed: human input from therapists~\cite{inc346,inc328,inc320} and crowd workers~\cite{inc060}, and LLMs~\cite{inc059}.

Our findings showed that therapists took an active role not only in the delivery of the practice but also in shaping the content that represented reframed thoughts. Therapists \cite{inc328,inc346,inc320,inc021} wrote and evaluated statements prior to the session, which were then offered to participants to choose from during the practice. The engagement of therapists in content creation can be seen as a safety measure, as they were also engaged in reviewing content created by others (e.g., game designers) \cite{inc021,inc455}.
Our analysis also identified crowd workers as a source of reframed thoughts. Flip*Doubt \cite{inc060} utilized crowd workers to write reframed thoughts in response to users' initial troublesome thoughts. The authors mentioned that, unlike some other systems such as Panoply \cite{morris_efficacy_2015}
that employed crowd workers trained in reappraisal, their crowd workers were untrained. Such a context raises concerns about bias in the reframed thoughts. A survey of tasks on Amazon's Mechanical Turk by
\cite{gadiraju_taxonomy_2014} showed that interpretation and analysis tasks were among the most frequent.

\cite{hube_understanding_2019} argued that such tasks are prone to worker bias and showed that less experienced workers are more susceptible to introducing bias. In light of their findings, it can be inferred that a lack of training could amplify worker bias, as crowd workers' personal opinions may be introduced into the reframed thoughts they create. A crowd worker writing or judging a reframe may treat an interpretation that fits their own beliefs as the balanced one, especially when the user's thoughts involve value-laden topics such as gender roles, family, or relationships.

The same issue could potentially be observed in reframed thoughts generated by Large Language Models. \cite{sharma2024sycophancy} discussed how human feedback used in training LLMs can perpetuate biases and contribute to \textit{sycophancy} \cite{perez-etal-2023-discovering,wei2024simplesyntheticdatareduces}, the tendency of LLMs to produce responses that align with users' preferences, even when those responses may be inaccurate. This is critical when LLMs are used for thought reframing without human supervision or verification \cite{inc059}. For the reasons mentioned above, we suggest involving experts in validating and reviewing the content before it reaches users, which was not the case in many of the analyzed systems. This can be facilitated by establishing a range of Human-mediated Bridge configurations as a basis for practices that involve creating content that can alter users' thought processes or instil beliefs that may be biased.

\subsection{Human-mediated practice as a deliberate design choice}

In RQ2, we sought to understand how these practices were carried out and how other people besides the users were involved. In Section~\ref{behindtheinterface}, we presented findings showing that in more than half of the reports (129/234; 55.1\%), someone other than the user shaped delivery or use.

Our analysis also showed that 30 of the 234 reports described a Human-mediated Bridge for delivering CBT practice. Previous work on internet CBT (iCBT) showed that the effects of iCBT are comparable to those of CBT administered by a therapist in person \cite{andersson_guided_2014,carlbring_internet-based_2017}. Similarly, VR-CBT has been shown to be as effective as in-person CBT \cite{van_loenen_effectiveness_2022}. Involving a therapist is then a deliberate design choice to support repair, accountability, interpretation and judgement, and safety oversight, which are functions that are harder to automate in interactive systems. Once a design assigns a task, it also leaves someone responsible for judging whether to continue, change course, or seek help. That person may change during use. A system can propose a response, a user can assess it, and a therapist or moderator may become involved only when a problem is reported. This makes responsibility part of the interaction that users must navigate.

Although human involvement has previously been shown to improve adherence to digital interventions through \textit{supportive accountability} \cite{mohr2011supportive}, the limited scalability and high cost of human-mediated approaches can reduce the accessibility of the intervention. Therefore, we recommend that researchers assess when and where human mediation provides value that cannot be achieved by interactive systems alone. Moreover, in our analysis we observed that human involvement in interpretive and repair roles in digital CBT is an under-explored topic and presents an opportunity for future research in HCI.

\subsection{Challenges in systematically mapping practice mechanisms, interaction configurations, and intended outcomes}
\label{subsec:discussion-resolution}
Skill or task performance was an intended change in 185 reports and daily-life behaviour in 175 (Section~\ref{subsec:rq1}). A study can assess a skill during a session. To establish whether people use it in daily life, researchers need to follow them beyond that session.

A single session was the most common duration in HCI reports (27/74). In clinical or medical reports, five to twelve weeks was the most common (41/127; Section~\ref{subsec:rq3}). Programme length alone tells us little about whether researchers assessed practice between sessions. %The difficulty our corpus reveals lies between the two cultures: HCI formative studies establish that an interaction is usable and acceptable in the moment, clinical controlled trials establish that a package changes symptoms over weeks, and few studies connect the two. This is the explanatory-resolution gap we described in Section~\ref{subsec:cross-rq}: the interaction a report describes is often finer-grained than what its evaluation can attribute an outcome to.

Across the 31 worked cases, we compared the interaction step each report described with what its evaluation could establish about that step (Section~\ref{subsec:cross-rq}). Some studies compared versions of a step, others varied a component, and others evaluated the whole programme. When a study described a particular step but evaluated the whole programme, we could not tell how much that step contributed to the outcome. We called this mismatch the explanatory-resolution gap. Even studies of the same practice used different measures and varied in how closely they described the interaction. This made it difficult to compare configurations, a problem Klasnja et al.~\cite{klasnja_toward_2017,klasnja2011evaluate} also identified in evaluations of health behaviour technologies.
We suggest that researchers across these domains adopt unified measures and approaches for evaluation in order to accumulate evidence that can inform future designs and studies. To that end, \cite{klasnja2011evaluate} argued that, instead of focusing evaluation on the overall effectiveness of the intervention (distal outcomes), which requires longitudinal, long-term assessment, HCI researchers can focus on narrower efficacy (proximal outcomes)---that is, how well intervention strategies or technology components perform in a given context of use.

What does this mean for researchers and designers of CBT technologies? This problem is not unique to HCI. In psychotherapy research, Kazdin observed that, despite strong evidence that several treatments work, the field cannot provide an evidence-based explanation for how or why even its best-studied interventions produce change \cite{kazdin2007mediators}.
One approach that HCI researchers can employ to understand the change an intervention produces is \textit{``usable evidence''}, introduced by \cite{klasnja_toward_2017}. It is a framework for discovering and mapping causal pathways between individual technology components and intended outcomes across different contexts, durations, and user groups.
Interactive CBT systems that log the practice as it happens---for example, the reframe a user writes, the step of the exposure hierarchy they reach, or the homework they complete---are well placed to provide ``usable evidence'' that can then be used to inform future CBT technologies and interventions. Yet our corpus suggests these traces are rarely treated as outcomes.

\subsection{Making CBT Interactions Testable}
\label{subsec:discussion-agenda}
The explanatory-resolution gap forms before evaluation, when a CBT exercise is translated into interaction. Each design decision makes an implicit claim about which step does the therapeutic work, who sustains it and where change should appear. Klasnja et al.\ argue that HCI research on health behaviour change produces \emph{usable evidence} only when studies identify which technology component acts on which outcome, through which pathway, and for whom and in what context~\cite{klasnja_toward_2017}. Evidence of this kind can accumulate across studies and inform later designs. We propose three decisions that can help HCI researchers make the claims behind interactive CBT explicit enough to yield usable evidence.

\begin{enumerate}
  \item \textbf{Specify the step the user must perform and the underlying mechanism.} A practice label does not directly  determine user’s tasks. The tasks are directly related to the underlying mechanisms of a practice. For example, self-generated material is processed more elaborately than material that is only read~\cite{slamecka1978generation, bertsch2007generation}, so a system that supplies an alternative thought assumes that choosing or editing still builds the skill of producing one. The same applies to exposure: if the aim is independent approach, deciding when to increase difficulty is part of the skill. The claim can be tested once designers determine what the user should be able to do without support (write an unaided reframe, choose the next exposure step) and measure it after that support is withdrawn.

  \item \textbf{Treat human involvement as a mechanism to be specified} \textit{Supportive accountability} explains adherence to digital interventions through a person's legitimacy, expertise and expected monitoring~\cite{mohr2011supportive}. On this account, what a therapist can see, how quickly they respond and what users choose to share are active components that impact the outcomes. When a system replaces person with automated feedback, it must either reproduce these conditions or show that person’s involvement doesn’t impact intended change. In package evaluations, human support is held constant or left unreported, so its contribution cannot be separated from the system's. Only 2 of our 31 worked cases varied it. Future studies can make the human role an experimental factor, testing for  interpretative and repair roles, and  determining what automation can take over and where human involvement adds value that can not be automated.

  \item \textbf{Measure the practice, not only its endpoints.} Psychotherapy research can show that treatments work but rarely how they produce change~\cite{kazdin2007mediators}. Interactive systems can be built so that they trace components such as  logs and interaction records without additional overhead for human facilitators. The impact of components  can be treated as proximal outcomes, showing whether a component did what it was designed to do in its context of use~\cite{klasnja2011evaluate}, the first link in a usable-evidence pathway. Only 63 of 234 reports had an outcome entry about practice performance or transfer. Some of those entries explicitly recorded that the study had not assessed it. The comparison should match the claim: varying a step within users tests a prompt~\cite{klasnja2015mrt}, and varying components across conditions tests what a programme's parts contribute~\cite{collins2007most, watkins2023ingredients}.
\end{enumerate}

Together, these decisions change the question from whether a CBT system works to which step does what, and with whose help. They also give HCI and clinical research a shared unit of analysis. A formative study that specifies a step, its mechanism and its human support produces a pathway that a later trial can test, and each test adds to evidence that designers of the next system can use.

\subsection{Scope and Limitations}
\label{subsec:discussion-limitations}

 We did not pool effects or appraise risk of bias. EV0--EV3 indicate the furthest stage of evaluation each report reached. A controlled study could test a single prompt or an entire course of treatment. Missing detail may conceal human work, dose, adaptation, or adverse events. We counted each report once, including separate reports on the same intervention or sample. For multicomponent systems, the figures show one primary practice and configuration per report. We grouped reports by their primary contribution to HCI, psychology or clinical and medical research. Study aims and samples differed across these groups. The cross-RQ counts show which practices, configurations and outcomes appeared together in a report. The internal protocol was neither registered nor publicly available.

The three indicators summarise what was documented about a practice, its evaluation and possible risks. A practice-proximal measure could record how accurately someone did a task, and a safety flag could reflect a concern raised by the review team. We selected cases with different sample sizes and study designs to compare the steps the authors described with the parts of the intervention they tested.

The search covered English-language, peer-reviewed research from 2010 through July 2026. We excluded 66 full texts that gave too little detail to reconstruct how users carried out the CBT practice. The criteria excluded grey literature, non-English work and backend-only clinical infrastructure. We may also have missed systems whose CBT connection or relevant technology appeared only outside the searched fields. Practice frequencies reflect a recall-oriented branch covering restructuring, reframing, and reappraisal, without equivalent branches for exposure, behavioural activation, or problem solving.

The corpus also brings together different relationships to CBT: a manualised exposure protocol and an exercise borrowing from reappraisal each count once. Restructuring and exposure remained the two most common primary practices among reports whose authors named CBT in the title or front matter. Assessing fidelity to a treatment protocol would require evidence of how each procedure was delivered.

\section{Conclusion}
In this scoping review, we analysed 234 reports of interactive CBT systems. Cognitive restructuring or reappraisal and exposure or behavioural experiments were the most common primary CBT practices. We also identified five interaction configurations and mapped them across CBT practices and evaluation outcomes. We discuss how even systems that support the same practice took different approaches, creating tensions between the practice and its intended outcome. We also discuss the roles of therapists and other supporters in delivering CBT practices. Finally, we reflect on the challenges of systematically connecting interaction design decisions with intended outcomes, with the aim of guiding HCI researchers in the future design and evaluation of interactive CBT systems.

 %When adapting a therapist-guided exercise for independent use, designers can specify which decisions the patient will now make and check whether they can still practise the intended skill. At follow-up, researchers can ask which entries patients chose to discuss with a therapist and when they last used the exercise away from the system.

\section{Disclosure of Large Language Model Use}

All four authors-coders used GPT-5.6 summaries to guide their reading during full-text screening and coding (Section~\ref{sec:method}). We based eligibility decisions and final codes on our reading of the full source reports. GPT-5.6 also assisted with Python code for quantitative checks and figures. During manuscript preparation, GPT-5.6 and GPT-6 assisted with translation, grammatical editing, structural revision, and synthesis wording. Claude Opus 5.5 was used to revise the length of Table \ref{tab:interaction-mechanism-exemplars}. The authors take responsibility for the manuscript.

\nocite{inc001,inc002,inc003,inc005,inc006,inc007,inc008,inc011}
\nocite{inc014,inc017,inc018,inc019,inc021,inc022,inc023,inc025}
\nocite{inc028,inc030,inc032,inc033,inc034,inc035,stawarz2020integrating,inc039}
\nocite{inc042,inc043,inc048,inc050,inc052,inc054,inc058,inc059}
\nocite{inc060,inc065,inc068,inc070,inc073,inc076,inc077,inc083}
\nocite{inc085,inc088,inc092,inc093,inc099,inc100,inc101,inc102}
\nocite{inc106,inc111,inc112,inc113,inc114,inc120,inc124,inc126}
\nocite{inc131,inc134,inc137,inc141,inc143,inc144,inc151,inc154}
\nocite{inc155,inc157,inc160,inc164,inc168,inc170,inc171,inc175}
\nocite{inc177,inc182,inc186,inc188,inc192,inc193,inc195,inc198}
\nocite{inc203,inc204,inc208,inc211,inc219,inc220,inc221,inc222}
\nocite{inc223,inc224,inc226,inc227,inc229,inc230,inc233,inc238}
\nocite{inc239,inc240,inc244,inc248,inc251,inc252,inc256,inc257}
\nocite{inc259,inc260,inc261,inc262,inc267,inc270,inc271,inc274}
\nocite{inc277,inc279,inc280,inc281,inc285,inc286,inc290,inc293}
\nocite{inc297,inc298,inc302,inc303,inc305,inc306,inc310,inc311}
\nocite{inc312,inc315,inc317,inc318,inc319,inc320,inc321,inc325}
\nocite{inc328,inc334,inc335,inc337,inc340,inc342,inc343,inc344}
\nocite{inc345,inc346,inc347,inc348,inc349,inc354,inc355,inc356}
\nocite{inc359,inc360,inc362,inc363,inc364,inc365,inc367,inc368}
\nocite{inc376,inc378,inc380,inc381,inc382,inc385,inc386,inc387}
\nocite{inc388,inc392,inc402,inc403,inc406,inc410,inc411,inc413}
\nocite{inc418,inc421,inc422,inc426,inc431,inc432,inc434,inc436}
\nocite{inc438,inc439,inc440,inc445,inc447,inc448,inc449,inc453}
\nocite{inc455,inc458,inc460,inc462,inc463,inc465,inc466,inc467}
\nocite{inc468,inc470,inc472,inc475,inc476,inc478,inc479,inc480}
\nocite{inc481,inc484,inc485,inc486,inc487,inc488,inc490,inc492}
\nocite{inc494,inc496,inc497,inc498,inc499,inc501,inc503,inc504}
\nocite{inc505,inc508,inc510,inc513,inc514,inc519,inc522,inc523}
\nocite{inc524,inc527}

\bibliographystyle{ACM-Reference-Format}
\bibliography{camera/publication,included_studies_n234}

\onecolumn
\appendix
\section*{Appendix}
\section{Search Strategy and Execution Summary}
\label{app:search-expressions}

All six databases implemented the same conceptual relationship. The following database-neutral expression summarises the search logic and the platform-specific execution choices.
\begin{quote}
\small
\noindent\textbf{Treatment block} = (``cognitive behavioral/behavioural therap*''; CBT-based, CBT-informed, or CBT-guided; iCBT, cCBT, dCBT, or eCBT; eligible named CBT-derived approaches and protocols, e.g., CBT-I, TF-CBT, DBT, MBCT, REBT, CPT, Unified Protocol, ERP, and Prolonged Exposure; or ``cognitive restructuring'', ``cognitive reframing'', and ``cognitive reappraisal'')

\noindent\textbf{Technology block} = (interactive, digital, online, computer, web, mobile, app, system, platform, prototype, device, or interface; digital therapeutic, mHealth, or eHealth; chatbot, conversational or embodied agent, voice assistant, artificial intelligence (AI), large language model (LLM), or recommender; VR, AR, XR, game, gamification, or avatar; or wearable, sensor, biofeedback, robot, self-tracking, digital coach, ecological momentary intervention (EMI), just-in-time adaptive intervention (JITAI), or persuasive technology)

\centering\textbf{Treatment block AND Technology block}
\end{quote}

 We used the three practice phrases to retrieve reports. To include a report retrieved through a practice term alone, we required its full text to link the implemented practice to CBT, an eligible named approach, or a cited CBT-oriented manual, protocol, or guideline. Generic \emph{emotion regulation}, standalone \emph{behavioural activation}, and generic \emph{exposure therapy} were not independent entries. Executed searches expanded spelling, singular/plural, and hyphen/space variants and translated the same conceptual blocks into each platform's field syntax.

Final searches were executed on 26--27 July 2026. Searches were limited by publication year only. No language, diagnosis, population, study-design, document-type, or publication-type restriction was applied at retrieval; English language and publication format were assessed during screening. Searches used bibliographic fields rather than full text. Some platform-specific translations placed one or both conceptual blocks in title fields. Table~\ref{tab:search-execution-record} summarises each platform, field translation, execution date, date limit, segmentation, and historical result count.

\begin{table}[h]
\centering
\small
\setlength{\tabcolsep}{3.5pt}
\caption{Final search execution summary. Counts are raw exported records before cross-database duplicate resolution. TI=title; AB=abstract; AK=author keywords; SU=subject indexing.}
\label{tab:search-execution-record}
\begin{tabularx}{\textwidth}{@{}>{\raggedright\arraybackslash}p{0.16\textwidth}>{\raggedright\arraybackslash}X>{\raggedright\arraybackslash}p{0.20\textwidth}r@{}}
\toprule
Database/\allowbreak platform & Field translation and execution structure & Search date; year limit & Records \\
\midrule
ACM Digital Library & Treatment and technology in TI, AB, and AK; split into interface-length batches & 27 Jul 2026; 2010--2026 & 153 \\
IEEE Xplore & Treatment in Document TI, AB, and AK; technology in All Metadata, excluding full text; split into interface-length batches & 27 Jul 2026; 2010--2026 & 314 \\
PubMed/\allowbreak MEDLINE & TI-centred main branch plus treatment in TI/AB with technology retained in TI & 26 Jul 2026; 2010--2026 & 783 \\
APA PsycINFO & ProQuest: treatment in TI and SU; technology in TI & 27 Jul 2026; 2010--2026 & 628 \\
Scopus & Treatment and technology both in TI & 27 Jul 2026; 2010--2026 & 539 \\
Web of Science Core Collection & Two complementary branches: both blocks in TI; or high-specificity technology in TI and treatment in AB or AK; no Topic/Keywords Plus & 27 Jul 2026; 2010--2026 & 1,233 \\
\midrule
\textbf{Total} & & & \textbf{3,650} \\
\bottomrule
\end{tabularx}
\Description{Six rows give the search fields, limits, date and number of records exported from each database. ACM Digital Library returned 153, IEEE Xplore 314, PubMed/MEDLINE 783, APA PsycINFO 628, Scopus 539 and Web of Science Core Collection 1,233. The total of 3,650 is before deduplication. The searches covered 2010 to July 2026.}
\end{table}

\subsection{ACM Digital Library Search Expression}
\label{app:acm-search-expression}

The ACM Digital Library search was executed on 27 July 2026 in the Title, Abstract, and Author Keyword fields, with publication years limited to 2010--2026. The exact logical strategy is given below in compact form. Let \texttt{FIELD(S)} denote \texttt{Title:(S) OR Abstract:(S) OR Keyword:(S)}. The logically equivalent union of the submitted segments was \texttt{FIELD(TREATMENT) AND FIELD(TECHNOLOGY)}. To accommodate platform query-length limits, the treatment block was executed as six segments (P01--P06), each combined with the same technology block; their raw counts were 111, 4, 5, 2, 0, and 31, respectively (total 153).

\noindent\textbf{Exact, logically equivalent specification of the ACM Digital Library search.}\par \phantomsection\label{lst:acm-search}\begingroup\footnotesize\begin{verbatim}
FIELD(S) = Title:(S) OR Abstract:(S) OR Keyword:(S)

ACM_DL = FIELD(TREATMENT) AND FIELD(TECHNOLOGY)
LIMIT = Publication year 2010-2026

TREATMENT =
("cognitive behavioral therapy" OR "cognitive behavioural therapy" OR "cognitive behavior therapy" OR
 "cognitive behaviour therapy" OR "cognitive-behavioral therapy" OR "cognitive-behavioural therapy" OR
 "cognitive behavioral therapies" OR "cognitive behavioural therapies" OR "cognitive behavioral intervention" OR
 "cognitive behavioural intervention" OR "cognitive behavioral interventions" OR "cognitive behavioural interventions" OR
 "CBT-based" OR "CBT-informed" OR "CBT-guided" OR iCBT OR cCBT OR CCBT OR dCBT OR eCBT OR "CBT-I" OR
 "cognitive behavioral therapy for insomnia" OR "cognitive behavioural therapy for insomnia" OR
 "cognitive behavioral therapy for psychosis" OR "cognitive behavioural therapy for psychosis" OR
 "recovery-oriented cognitive therapy" OR "recovery oriented cognitive therapy" OR "cognitive therapy for recovery" OR
 "TF-CBT" OR "trauma-focused cognitive behavioral therapy" OR "trauma-focused cognitive behavioural therapy" OR
 "CBT-E" OR "enhanced cognitive behavior therapy" OR "enhanced cognitive behaviour therapy" OR "CBT-CP" OR
 "cognitive behavioral therapy for chronic pain" OR "cognitive behavioural therapy for chronic pain" OR "CBT-ADHD" OR
 "cognitive behavioral therapy for ADHD" OR "cognitive behavioural therapy for ADHD" OR "CBT-SUD" OR
 "cognitive behavioral therapy for substance use disorder" OR
 "cognitive behavioural therapy for substance use disorder" OR CBT4CBT OR "CBT-SP" OR "BCBT-SP" OR
 "cognitive therapy for PTSD" OR "CT-PTSD" OR "cognitive behavioral conjoint therapy for PTSD" OR
 "cognitive behavioural conjoint therapy for PTSD" OR "CBCT-PTSD" OR "cognitive therapy for social anxiety disorder" OR
 "CT-SAD" OR "CT-SAD-A" OR "Clark and Wells cognitive therapy" OR "Clark-Wells cognitive therapy" OR
 "cognitive behavioral social skills training" OR "cognitive behavioural social skills training" OR CBSST OR
 "rumination-focused cognitive behavioral therapy" OR "rumination-focused cognitive behavioural therapy" OR RFCBT OR
 "dialectical behavior therapy" OR "dialectical behavioral therapy" OR "dialectical behaviour therapy" OR
 "dialectical behavioural therapy" OR "mindfulness-based cognitive therapy" OR "mindfulness based cognitive therapy" OR
 "rational emotive behavior therapy" OR "rational emotive behavioral therapy" OR "rational emotive behaviour therapy" OR
 "rational emotive behavioural therapy" OR "cognitive processing therapy" OR
 "Unified Protocol for Transdiagnostic Treatment of Emotional Disorders" OR
 "Unified Protocol for Transdiagnostic Treatment" OR "inference-based cognitive behavioral therapy" OR
 "inference-based cognitive behavioural therapy" OR "I-CBT" OR "cognitive therapy for OCD" OR
 "exposure and response prevention" OR "prolonged exposure therapy" OR "panic control treatment" OR
 "manual-assisted cognitive therapy" OR "radically open dialectical behavior therapy" OR
 "radically open dialectical behaviour therapy" OR "RO-DBT" OR "DBT-PTSD" OR "DBT-PE" OR
 "brief behavioral treatment for insomnia" OR "brief behavioural treatment for insomnia" OR
 "cognitive behavioral stress management" OR "cognitive behavioural stress management" OR "Coping Cat" OR "Cool Kids" OR
 "FRIENDS for Life" OR "Behavioral Interventions for Anxiety in Children with Autism" OR "Facing Your Fears" OR
 "Multimodal Anxiety and Social Skills Intervention" OR "Secret Agent Society" OR "cognitive restructuring" OR
 "cognitive reframing" OR "cognitive reappraisal")

TECHNOLOGY =
(HCI OR "human-computer interaction" OR interact* OR digital OR online OR internet OR computer* OR software OR
 technolog* OR platform* OR system* OR application* OR device* OR tool* OR interface* OR web OR virtual OR electronic OR
 app OR apps OR mobile OR smartphone OR "web-based" OR mHealth OR eHealth OR chatbot* OR "conversational agent" OR
 "virtual agent" OR "artificial intelligence" OR "generative AI" OR LLM OR "large language model" OR recommender OR VR OR
 "virtual reality" OR AR OR "augmented reality" OR XR OR "mixed reality" OR immersive OR game* OR gamif* OR wearab* OR
 sensor* OR biofeedback OR robot* OR "self-tracking" OR "digital coach" OR "just-in-time adaptive intervention" OR
 JITAI OR "digital intervention" OR "digital therapeutic" OR DTx OR "embodied conversational agent" OR
 "voice assistant" OR avatar* OR "ecological momentary intervention" OR "persuasive technology" OR prototype*)
\end{verbatim}\endgroup

\subsection{Complete Platform-Specific Search Expressions}

 The Supplementary Materials reproduce the complete submitted expressions for all six databases, including all eight IEEE Xplore segments and both executed Web of Science branches (Section ``Complete reproducible database searches'').

Each export retained its source and batch provenance. All physical exports, including zero-result segments, were combined without local deduplication and imported into Rayyan; duplicate resolution occurred there. Thus, database totals are raw sums and may contain within-source overlap, including overlap between the two Web of Science branches. The counts in this appendix refer to the July 2026 searches.

\section{Operational PCC Framework}
\label{app:pcc-framework}
The review used PCC as an eligibility framework. The \textbf{Population} was unrestricted recipients of support or clinicians/therapists using an implemented system. The \textbf{Concept} was a chartable CBT practice--interaction relationship and its reported outcomes or evidence. The \textbf{Context} was interactive support in health, wellbeing, prevention, rehabilitation, self-management, or adaptive behaviour change, directly used by support recipients, clinicians or therapists, or both.

\begin{table}[!htbp]
\centering
\small
\caption{Operational PCC framework.}
\begin{tabularx}{\linewidth}{@{}p{0.16\linewidth}>{\raggedright\arraybackslash}X>{\raggedright\arraybackslash}X@{}}
\toprule
PCC element & Included scope & Boundary \\
\midrule
Population & Any diagnosis, population, age group, support recipient, or clinician/therapist directly using the implemented system. & No diagnosis or population restriction; a backend-only dataset or model did not qualify as a user population. \\
Concept & A qualifying CBT umbrella or named approach, at least one concrete CBT practice, substantive user and system actions, and a chartable practice--design relationship. & A shared technique, CBT background citation, transmission-only tool, or assessment-only system was insufficient. \\
Context & Health, wellbeing, prevention, rehabilitation, self-management, or adaptive behaviour-change settings, including self-guided and care-embedded use. & The report had to describe an actually runnable interactive system directly used by a support recipient, clinician, therapist, or both. \\
\bottomrule
\end{tabularx}
\Description{Three rows pair each eligibility criterion with its boundary. Population includes support recipients and clinicians who use the system directly, with no age or diagnosis restriction. Concept requires a concrete CBT practice linked to substantive user and system actions. Context covers runnable systems used for health, wellbeing, prevention, rehabilitation, self-management or adaptive behaviour change.}
\end{table}

\onecolumn
\begin{landscape}
\section{Report-Level Landmark Table}
\label{app:common-report-matrix}

Table~\ref{tab:landmark} places every included report on the same columns so that any report named in the Findings can be located. The complete two-panel matrix, with the full charted wording, evaluation design, duration, outcomes, evidence boundary, and source pages, is in the Supplementary Materials with the machine-readable crosswalks.

\begingroup
\small\setlength{\tabcolsep}{3pt}\renewcommand{\arraystretch}{1.16}
\setlength\LTcapwidth{\linewidth}\setlength\LTleft{0pt}\setlength\LTright{\fill}
\begin{longtable}{@{}>{\raggedright\arraybackslash}p{\dimexpr.125\linewidth-6pt\relax}>{\raggedright\arraybackslash}p{\dimexpr.090\linewidth-6pt\relax}>{\raggedright\arraybackslash}p{\dimexpr.080\linewidth-6pt\relax}>{\raggedright\arraybackslash}p{\dimexpr.080\linewidth-6pt\relax}>{\raggedright\arraybackslash}p{\dimexpr.092\linewidth-6pt\relax}>{\raggedright\arraybackslash}p{\dimexpr.036\linewidth-6pt\relax}>{\raggedright\arraybackslash}p{\dimexpr.100\linewidth-6pt\relax}>{\raggedright\arraybackslash}p{\dimexpr.179\linewidth-6pt\relax}>{\raggedright\arraybackslash}p{\dimexpr.218\linewidth-6pt\relax}@{}}
\caption{Landmark table: every included report, identified by ID, citation, year, and charted product or system name. Descriptive names identify systems without a named product; full paper titles are in the references. Practice label, interaction configuration, and maximum evidence tier (EV) are the frozen report-level codes; core technology and most-distal intended change are derived by fixed rules from the charted fields (Section~\ref{sec:method}). The Supplementary Materials retain runtime human involvement, AI processing, all intended-change types, and the full matrix with charted wording and page locators. The outcome column summarises a result from each report. Where a study stopped at prototype testing, the entry states what was tested. The \textit{N} column gives the sample for this report. Where sample sizes differ across stages or analyses, the relevant groups are identified. RCT denotes a randomised controlled trial, ITT an intention-to-treat analysis, and TAU treatment as usual.}\label{tab:landmark}\Description{This landscape table spans several pages, with one row for each of the 234 reports and the same nine headings on every page. Locate a report by ID, citation, year or system name in the first column. The remaining columns give its core technology, practice label, furthest intended change, interaction configuration, highest evidence tier, sample size, study design and sample, and a reported outcome or prototype test result. Where sample sizes vary, the sample-size cell identifies the relevant groups.}\\
\toprule \textbf{Report / system} & \textbf{Core technology} & \textbf{Practice label} & \textbf{Most-distal intended change} & \textbf{Interaction configuration} & \textbf{EV} & \textbf{\textit{N}} & \textbf{Design and sample} & \textbf{Outcome of intervention} \\\midrule\endfirsthead
\multicolumn{9}{@{}l}{\textit{Table \thetable\ continued}}\\\toprule \textbf{Report / system} & \textbf{Core technology} & \textbf{Practice label} & \textbf{Most-distal intended change} & \textbf{Interaction configuration} & \textbf{EV} & \textbf{\textit{N}} & \textbf{Design and sample} & \textbf{Outcome of intervention} \\\midrule\endhead
\midrule\multicolumn{9}{r}{\textit{Continued on next page}}\\\endfoot
\bottomrule\endlastfoot
\texttt{001} \cite{inc001} (2025)\newline OlfaCare & Wearable/\allowbreak{}sensor & Restructuring & Daily-life behaviour & Situated practice & EV1 & 8 students & Single-session researcher-operated prototype test with university students. & Eight users rated usability 79.75/100 and comfort 3.88/5. \\
\texttt{002} \cite{inc002} (2023)\newline Time Guide VR drama-CBT prototype & VR/AR & Restructuring & Daily-life behaviour & Embodied rehearsal & EV1 & 13 of 40 respondents eligible & Single VR session with adults who identified an unhealthy habit. & All 13 finished. More than half rated their immediate intention to make positive health changes at least 4/5. \\
\texttt{003} \cite{inc003} (2024)\newline PsyChatbot & Conversational & Restructuring & Cognitive/\allowbreak{}emotional & Dialogic reflection & EV1 & 20 raters & Volunteers rated answers from five retrieval models to the same 30 questions. & Across 600 ratings per model, topic-aware responses averaged 3.68/5 and BM25, the strongest baseline, averaged 2.77/5. \\
\texttt{005} \cite{inc005} (2019)\newline Therapist-operated virtual household stress-rehearsal system & VR/AR & Exposure & Daily-life behaviour & Embodied rehearsal & EV2 & 6 mothers & Uncontrolled pilot of therapist-led CBT with VR for postnatal symptoms. Five to eight sessions. & Five of six participants reported less depression and anxiety by the final session. Three experienced motion sickness. \\
\texttt{006} \cite{inc006} (2016)\newline Helpagons & Game & Restructuring & Daily-life behaviour & Human-mediated bridge & EV1 & 19 design contributors, playtest N unreported & Researchers, an instructor, child psychotherapists and design students developed prototypes and ran informal playtests. & The paper presents one playable prototype and three sketches from the wider project. Helpagons play averaged under five minutes. No child outcomes were reported. \\
\texttt{007} \cite{inc007} (2021)\newline Merlynne & Game & Restructuring & Daily-life behaviour & Guided progression & EV1 & 36 men, 18 per condition & Single-session comparison of two avatars requesting help with negative thoughts. & Raters classified 509/713 replies as reframing. Reframing became less frequent over successive requests, with no significant difference in reply quality between avatars. \\
\texttt{008} \cite{inc008} (2026)\newline Therapy Island & VR/AR & Restructuring & Cognitive/\allowbreak{}emotional & Embodied rehearsal & EV1 & 11 university students & Researcher-guided VR session and interviews with students who had experience of therapy. & Some participants said placing objects in a basket helped them step back from their feelings. \\
\texttt{011} \cite{inc011} (2011)\newline gNats Island & Game & Restructuring & Symptoms/\allowbreak{}functioning & Human-mediated bridge & EV2 & 6 adolescents in the first study, 15 in the second & Two clinical studies of gNats Island with structured or flexible use alongside a clinician. & Five of six adolescents would recommend the game after structured treatment. Some younger clients struggled with the core-belief modules in flexible use. \\
\texttt{014} \cite{inc014} (2026)\newline ImaginalExpoBot & Conversational & Exposure & Daily-life behaviour & Situated practice & EV2 & 19 users, 5 mental health professionals in a separate evaluation & Two-week chatbot field study with young adults experiencing social anxiety, alongside professional review. & Nineteen users completed 88 exercises. Two described feeling better prepared for an upcoming meeting or interview. \\
\texttt{017} \cite{inc017} (2026)\newline CaiTI & Conversational & Restructuring & Cognitive/\allowbreak{}emotional & Dialogic reflection & EV1 & 20 adults, 4 continued for 24 weeks & Fourteen-day uncontrolled study followed by an optional extension. Exercise logs pooled across both phases. & CaiTI ended 12 of 454 exercises early across both phases. At day 14, participants reported concerns in fewer areas of daily functioning than at baseline (p \ensuremath{<} .01). \\
\texttt{018} \cite{inc018} (2025)\newline AirHeart & Conversational & Restructuring & Cognitive/\allowbreak{}emotional & Dialogic reflection & EV1 & 76 recruited, 68 analysed & University students compared an animated agent with a narrated static persona in a counterbalanced within-person study. & The animated conversational agent earned higher satisfaction ratings than a static narrated persona (3.75 vs 3.20/5), alongside higher trust and rapport. \\
\texttt{019} \cite{inc019} (2024)\newline Time Well Spent Logging App and TEA-Viz & Mobile/\allowbreak{}web & Restructuring & Daily-life behaviour & Situated practice & EV1 & 24 analysed, 12 per framing & Four-week field study comparing a time-well-spent framing with a productivity framing. & Six of 12 broadened their definition of time well spent. One of 12 in the comparison group broadened their definition of productivity. \\
\texttt{021} \cite{inc021} (2014)\newline Triangle of Life & Game & Restructuring & Skill/task & Guided progression & EV1 & 56 formative attendances, 20 in final test & Five formative playtests with children, followed by a school playtest with 20 children aged 11--14. Nineteen completed the final survey. & All 11 children in the third playtest sorted the three categories in-game. In the final test, 15 of 19 respondents rated the game fun or very fun and four rated it okay. \\
\texttt{022} \cite{inc022} (2026)\newline VirtualCravingProbe & VR/AR & Exposure & Symptoms/\allowbreak{}functioning & Situated practice & EV1 & 12 patients, 5 therapists separately tested usability & Single-session VR cue exploration and therapist-led review with men with methamphetamine use disorder. & Mean craving changed little in 12 patients. Some said guided review helped them notice cues or bodily changes they had missed. \\
\texttt{023} \cite{inc023} (2026)\newline Wysa and Youper & Conversational & Restructuring & Daily-life behaviour & Dialogic reflection & EV1 & 73 enrolled, 56 analysed & Within-person crossover in volunteers aged 19--37 in the analytic sample. Participants used Wysa and Youper for two weeks each. & Stronger perceived support relationships were associated with greater well-being gains in weeks 2–4, but not weeks 0–2. \\
\texttt{025} \cite{inc025} (2020)\newline SpiderHand & Wearable/\allowbreak{}sensor & Exposure & Daily-life behaviour & Guided progression & EV1 & 15 prototype users, 1 psychotherapist interviewed & Usability study with adults reporting spider aversion, followed by bench tests of the redesigned robotic arm. & Users rated the earlier prototype 71.83/100 for usability. Mean touch-feedback delays across fingers ranged from 21 to 40 milliseconds in bench tests of the revised arm. \\
\texttt{028} \cite{inc028} (2022)\newline Couple Therapy Chatbot (CTC) & Conversational & Restructuring & Cognitive/\allowbreak{}emotional & Dialogic reflection & EV1 & 12 people & Single researcher-operated chatbot session about relationship difficulties, followed by open-ended questions. & Participants valued having an outlet and receiving new perspectives. Some described generic replies, limited empathy and conversations ending too soon. \\
\texttt{030} \cite{inc030} (2011)\newline Join-In Suite & Game & Social/\allowbreak{}problem solving & Daily-life behaviour & Guided progression & EV1 & 8 children and 2 therapists & Four pairs of autistic children played therapist-led collaborative games. Sessions were observed. & Children negotiated how to use pieces in Bridge. In Save the Alien, they mainly coordinated movements in real time. \\
\texttt{032} \cite{inc032} (2012)\newline SilverCloud MindBalance & Mobile/\allowbreak{}web & Monitoring & Daily-life behaviour & Human-mediated bridge & EV2 & 45 clients, 18 in the reported depression analysis & Pre--post community service evaluation of online therapy used alone or alongside face-to-face treatment. & Thirteen of 18 online-only clients who began above the minimal depression range and provided paired ratings finished in the minimal range. \\
\texttt{033} \cite{inc033} (2022)\newline Chronicles & Game & Other & Skill/task & Guided progression & EV1 & 60 trial participants, 20 per arm & Three-arm randomised trial with students comparing a game, a CBT thought diary and a waiting list. & Depression scores improved more with the game than with either comparator. Gains in recognising distorted thoughts and reductions in anxiety also favoured the game over the thought diary. \\
\texttt{034} \cite{inc034} (2020)\newline SilverCloud Space from Depression \slash{} Anxiety program family & Mobile/\allowbreak{}web & Regulation/\allowbreak{}coping & Daily-life behaviour & Human-mediated bridge & EV3 & 100 qualitative cases from a trial of 361 & Longitudinal analysis of client feedback during guided online CBT for anxiety or depression in an English NHS psychological therapy service. & Of 100 clients, 75 expected to gain self-management skills and 36 later reported doing so. Forty-three used the platform when distressed. \\
\texttt{035} \cite{inc035} (2019)\newline VRbal & VR/AR & Exposure & Skill/task & Embodied rehearsal & EV1 & 23 people who stutter and 4 speech pathologists across activities, 4 target users in the public workshop & Prototype refinement, user tests and a public workshop on VR speech practice. & One workshop participant described interview-like nervousness before the filmed audience and feeling calmer during guided breathing. \\
\texttt{037} \cite{stawarz2020integrating} (2020)\newline Integrated high-intensity CBT platform for depression & Mobile/\allowbreak{}web & Activation/\allowbreak{}goals & Daily-life behaviour & Guided progression & EV2 & 18 eligible, 17 started, 10 completed, 3 therapists & Uncontrolled pilot of therapist-delivered CBT for depression. Thirteen patients were interviewed. The three therapists contributed interviews and a focus group. & Ten of 17 starters completed therapy. Their mean depression score fell from 17.7 to 8.6 by the final session. \\
\texttt{039} \cite{inc039} (2020)\newline Unnamed Unity serious game featuring Thomas and the NPC Sam & Game & Exposure & Daily-life behaviour & Dialogic reflection & EV1 & 28 in pilot, 15 in evaluation, recall-response count unspecified & University students played a desktop game about social anxiety and were invited to take a recall test one week later. & Participants answered 47.5\% of questions correctly one week later, below the 60\% target. Scores were highest for cognitive restructuring (54.5\%). \\
\texttt{042} \cite{inc042} (2018)\newline Pocket Skills & Conversational & Activation/\allowbreak{}goals & Daily-life behaviour & Dialogic reflection & EV2 & 84 enrolled, 73 analysed & Four-week app deployment among people in psychotherapy, with random assignment to semi-personalised or generic reminders. & Participants used the app on about 14/28 days. Fifty-four of 73 described using the skills in daily life with its help. \\
\texttt{043} \cite{inc043} (2020)\newline Pocket Skills & Conversational & Regulation/\allowbreak{}coping & Daily-life behaviour & Dialogic reflection & EV2 & 69 in analysis & Secondary analysis of a four-week field deployment that recruited 100 people and retained 73. In the analysis, 69 users logged skills, and 258 uses had before-and-after ratings. & Across 258 paired uses, user ratings of emotion or distress fell 0.98 points after emotion regulation and 0.45 after distress tolerance on five-point scales. \\
\texttt{048} \cite{inc048} (2025)\newline Balance Masters & Game & Restructuring & Cognitive/\allowbreak{}emotional & Guided progression & EV1 & 32 recruited, 31 questionnaire pairs, 28 heart-rate records & Adolescents completed questionnaires before and immediately after one 15-minute game session. & Immediately after play, students reported more cognitive reappraisal and less expressive suppression. \\
\texttt{050} \cite{inc050} (2026)\newline CORA plus six named comparison configurations & Conversational & Restructuring & Daily-life behaviour & Dialogic reflection & EV1 & 14 initial volunteers (2 per model), 4 additional CORA users, 30 comparative raters & Exploratory pre--post observations and a separate within-person ranking of seven dialogue models. & Two initial users reported better mood and greater hope after dialogue. In a separate comparison, 30 participants ranked CORA highest among seven models. \\
\texttt{052} \cite{inc052} (2019)\newline Angela \slash{} You'll be Great & Conversational & Exposure & Daily-life behaviour & Dialogic reflection & EV1 & 28 randomised (14 per arm), 24 returned for session two (13 CBT, 11 social chat) & Randomised study of CBT coaching versus social chat before a public-speaking task. & After rehearsal, speech-anxiety thought scores fell more with CBT coaching than social chat (20.15 vs 4.57 points). \\
\texttt{054} \cite{inc054} (2013)\newline Win-Win ASleep (WWaS) & Mobile/\allowbreak{}web & Activation/\allowbreak{}goals & Symptoms/\allowbreak{}functioning & Human-mediated bridge & EV2 & 5 adults with sleep disorders & Sequential comparison of a paper diary with a therapist, an app with support and the app without active support. & Diary completion was 67\% with paper and therapist support, 76\% with the app and support, and 55\% with the app alone. Adherence to prescribed behaviours was 38\%, 48\% and 38\%, respectively. \\
\texttt{058} \cite{inc058} (2026)\newline CRBot & Conversational & Restructuring & Cognitive/\allowbreak{}emotional & Dialogic reflection & EV1 & 19 users, 4 professional reviewers, 95 dialogues & Two-week user study of a cognitive restructuring chatbot, followed by expert review of dialogue logs. & Four reviewers judged that the bot followed restructuring steps and identified leading questions, excessive praise and missed cues across the dialogue material. \\
\texttt{059} \cite{inc059} (2024)\newline Mental Health America self-guided cognitive-restructuring tool & Conversational & Monitoring & Daily-life behaviour & Dialogic reflection & EV3 & 15,531 outcome respondents, 2,165 in edit comparison & Field deployment on a mental-health website with randomised feature comparisons. The edit-option comparison tested immediate change in negative emotion. & Offering model-assisted reframe edits produced a larger immediate fall in negative emotion than omitting the option (2.19 vs 1.77 points). \\
\texttt{060} \cite{inc060} (2021)\newline Flip*Doubt & Mobile/\allowbreak{}web & Restructuring & Cognitive/\allowbreak{}emotional & Human-mediated bridge & EV1 & 13 graduate students enrolled, 11 paired symptom ratings & Four-week uncontrolled field deployment of crowdsourced reframing. & Participants rated 1,068/1,119 reframes. Anxiety fell between baseline and week four in 11 paired observations. Depression showed no significant change. \\
\texttt{065} \cite{inc065} (2024)\newline Manor Mystery & Game & Exposure & Daily-life behaviour & Dialogic reflection & EV1 & 30 (15 per control method) & Participants aged 19 to 30 were randomly assigned to use speech or mouse controls in a game. & Both groups rated usability above 4.20/5. On the six-point realness scale, means were 2.95 with speech and 3.15 with the mouse (p = .217). \\
\texttt{068} \cite{inc068} (2014)\newline CBT Assistant & Mobile/\allowbreak{}web & Exposure & Symptoms/\allowbreak{}functioning & Human-mediated bridge & EV0 & No app users evaluated, 37 commercial apps reviewed & App design and implementation informed by therapists and a review of available apps. & CBT Assistant implemented exposure planning and therapist review. The authors reported no participant outcomes for the app. \\
\texttt{070} \cite{inc070} (2023)\newline Gisselle's Adventure & Game & Psycho\-education & Daily-life behaviour & Guided progression & EV1 & 110 randomised, 100 completed (50 per group) & Randomised comparison in university students of one game session versus online information adapted from PEERS. & Immediate social anxiety scores fell in both the game and informational-session groups, with no significant difference in change. \\
\texttt{073} \cite{inc073} (2019)\newline Appsiety & Mobile/\allowbreak{}web & Restructuring & Daily-life behaviour & Human-mediated bridge & EV1 & 10 usability participants, 5 student volunteers in a separate pilot & Usability testing and a simulated clinical workflow with a psychology doctoral student acting as therapist. & Mean usability was 92.5/100. The pilot reported no major problems in the planned exchanges between the student acting as therapist and those acting as patients. \\
\texttt{076} \cite{inc076} (2021)\newline Militant of the Maze (MoM) & Game & Social/\allowbreak{}problem solving & Daily-life behaviour & Guided progression & EV1 & 150 players & Within-person comparison. All played without fallback choices first and with fallback choices second. & Players reported more positive and less negative affect after playing the version with fallback options, which they played second. \\
\texttt{077} \cite{inc077} (2011)\newline Join-In Suite and TalkAbout & Desktop/other & Social/\allowbreak{}problem solving & Daily-life behaviour & Guided progression & EV1 & 8 children in study one, 12 in study two, 6 in both & Two usability studies with autistic children comparing tabletop games and a virtual environment. & Children rated the learning sections similarly. They enjoyed Apple Orchard less than the other tabletop games and TalkAbout. \\
\texttt{083} \cite{inc083} (2024)\newline Mirror and face-linked speech-bubble self-instruction interface & Conversational & Regulation/\allowbreak{}coping & Daily-life behaviour & Situated practice & EV1 & 120 online participants, 40 per wording intensity & Within-person comparison of a speech bubble linked to the participant's face versus an unlinked frame, at three wording intensities. & Participants reported greater immediate ownership of self-esteem statements shown in a face-linked speech bubble than in a plain frame at all three wording intensities. \\
\texttt{085} \cite{inc085} (2015)\newline Amigo affective visual-novel game & Game & Restructuring & Symptoms/\allowbreak{}functioning & Guided progression & EV3 & 10 students, 5 per group & Random allocation to standard or simplified versions of a game addressing eating-disorder risk factors. & At one week, dietary-rule scores fell in both groups. Five of five standard-game players and three of five simplified-game players passed the game's Love Coin threshold. \\
\texttt{088} \cite{inc088} (2019)\newline Ryan CompanionBot with Program-R & Robot & Restructuring & Daily-life behaviour & Dialogic reflection & EV2 & 4 & Seven-session uncontrolled pilot of robot-led CBT with older adults. & PHQ-9 scores fell in three participants and rose in one. Geriatric Depression Scale scores fell in two, rose in one and stayed the same in one. \\
\texttt{092} \cite{inc092} (2012)\newline Augmented Reality Exposure Therapy (ARET) & VR/AR & Exposure & Daily-life behaviour & Human-mediated bridge & EV2 & 20 women with cockroach phobia & One-session comparison of therapist-led augmented-reality exposure and in-person exposure to a real animal. & Immediate approach to a real animal improved after both augmented-reality and in-person exposure, without a significant difference in improvement. \\
\texttt{093} \cite{inc093} (2024)\newline mSITE & Mobile/\allowbreak{}web & Exposure & Daily-life behaviour & Human-mediated bridge & EV2 & 5 participants in the preliminary deployment & Eight-week pilot in adults with schizophrenia, with repeated prompts and participant checks of inferred contexts. & Participants answered 77\% of surveys over eight weeks and initially confirmed 75\% of the contexts inferred by the system. \\
\texttt{099} \cite{inc099} (2013)\newline iACT & Mobile/\allowbreak{}web & Regulation/\allowbreak{}coping & Symptoms/\allowbreak{}functioning & Guided progression & EV0 & 60 planned, actual enrolment unreported & Protocol for a randomised trial comparing standard acceptance and commitment therapy with or without mobile monitoring for adolescents with sickle cell disease. & The team implemented text check-ins, feedback and provider alerts. No participant outcomes were reported. \\
\texttt{100} \cite{inc100} (2011)\newline XinDao \slash{} Mental Coach & Mobile/\allowbreak{}web & Restructuring & Symptoms/\allowbreak{}functioning & Guided progression & EV3 & 74 volunteers (38 full access, 36 comparison) & One-month randomised comparison, mainly among graduate students, of a system with or without its depression module. & Depression scores fell 2.50 points with full access and 1.31 without the depression module. The study did not test the difference in change. \\
\texttt{101} \cite{inc101} (2023)\newline Sota QOL-based CBT counseling robot & Robot & Restructuring & Daily-life behaviour & Guided progression & EV1 & 20 enrolled, 19 paired responses & One-week uncontrolled study in older adults, with quality of life assessed on days one and seven. & Among 19 participants, mental quality-of-life scores rose 4.42 points. Changes in physical and role-social scores were nonsignificant. \\
\texttt{102} \cite{inc102} (2023)\newline ABC comic journaling platform & Mobile/\allowbreak{}web & Monitoring & Daily-life behaviour & Human-mediated bridge & EV2 & 36 fifth-grade students & Four-week school pilot with pre- and post-assessments of emotional awareness. & Emotional-awareness scores rose in 15/36 students, stayed unchanged in 20 and fell in one. \\
\texttt{106} \cite{inc106} (2026)\newline PanicDoc & Mobile/\allowbreak{}web & Exposure & Symptoms/\allowbreak{}functioning & Human-mediated bridge & EV3 & 52 randomised, 51 in the analysis, 41 with endpoint observations & Open-label randomised trial in adults with panic disorder comparing PanicDoc with structured psychoeducation. & Clinicians rated panic severity 3.71 points lower with PanicDoc than control at the endpoint. Self-reports showed no significant between-group differences. \\
\texttt{111} \cite{inc111} (2026)\newline Goodflip GLIDE-C digital therapeutics program & Mobile/\allowbreak{}web & Exposure & Symptoms/\allowbreak{}functioning & Human-mediated bridge & EV2 & 20 enrolled, 18 completed & Ninety-day uncontrolled prospective cohort of adults with type 2 diabetes. & In 18 completers, mean HbA1c fell from 8.10\% to 7.51\% at 90 days. Time in target range did not change significantly. \\
\texttt{112} \cite{inc112} (2026)\newline gameChange & VR/AR & Exposure & Symptoms/\allowbreak{}functioning & Embodied rehearsal & EV2 & 27 enrolled, 21 assessed after treatment & Feasibility study in people with psychosis receiving gameChange alongside usual care, with or without additional CBT for psychosis. & Thirteen attended at least six VR sessions. Depression and functional impairment scores fell. Among 20 paired observations per avoidance measure, mean O-AS avoidance rose from 0.56 to 0.63 and OCDQ anxious avoidance fell from 9.55 to 7.20. \\
\texttt{113} \cite{inc113} (2026)\newline Nurse Healing Space & Mobile/\allowbreak{}web & Restructuring & Daily-life behaviour & Situated practice & EV3 & 162 randomised, 137 completed follow-ups, 125 analysed & Four-week randomised trial with nurses comparing an app with a blog containing information. & Adjusted burnout scores differed by group, but changes over time did not differ significantly between the app and blog groups across four weeks. \\
\texttt{114} \cite{inc114} (2026)\newline REVIVE & VR/AR & Exposure & Symptoms/\allowbreak{}functioning & Embodied rehearsal & EV2 & 8 enrolled, 3 completed therapy, 5 assessed at the endpoint & Uncontrolled feasibility study of VR-CBT in young people at clinical high risk for psychosis. & Three of eight completed therapy. Among five assessed at both time points, functioning improved in three and remained stable in two. \\
\texttt{120} \cite{inc120} (2026)\newline My Cosmos & Mobile/\allowbreak{}web & Restructuring & Daily-life behaviour & Guided progression & EV1 & 124 potential users and 19 mental health professionals & Post-workshop usability assessment of a prototype in two stakeholder groups. & Potential users rated post-workshop usability 78.69/100 (124 respondents), compared with 54.61/100 among 19 professionals. \\
\texttt{124} \cite{inc124} (2026)\newline VRT-OCD using HekaVR avatar software & VR/AR & Restructuring & Symptoms/\allowbreak{}functioning & Dialogic reflection & EV2 & 8 inpatients & Uncontrolled case series adding three weekly VR sessions to ongoing inpatient treatment for OCD. & All eight patients finished VR treatment. OCD severity fell from baseline to the one-week follow-up. \\
\texttt{126} \cite{inc126} (2026)\newline Google Forms-based IBS JITAI surrogate & Mobile/\allowbreak{}web & Exposure & Symptoms/\allowbreak{}functioning & Guided progression & EV1 & 10 patients, 8 questionnaire respondents and 3 interviewed & Three-month observational study at three clinics with adults with irritable bowel syndrome. & Ten participants completed 94.9\% of daily diary entries and logged a mean of 17.2 exposures each. \\
\texttt{131} \cite{inc131} (2026)\newline Secure REDCap-integrated VR counseling platform & VR/AR & Restructuring & Symptoms/\allowbreak{}functioning & Embodied rehearsal & EV2 & 10 began, 6 completed an exit interview & Qualitative pilot of eight weekly VR-delivered counselling sessions for adults with opioid use disorder. & All six exit interviewees described improved mental health, citing stress management or relationships. \\
\texttt{134} \cite{inc134} (2026)\newline AnxEpiVR remote VR exposure program & VR/AR & Exposure & Daily-life behaviour & Embodied rehearsal & EV2 & 5 adults & Single-group pilot of 12--14 days of home VR exposure for epilepsy-related anxiety. & Five participants attended 69/70 sessions. Two of four initially above the probable-anxiety threshold fell below it, while median perceived stress change was zero. \\
\texttt{137} \cite{inc137} (2026)\newline NST-SPARK v1.5 & VR/AR & Restructuring & Daily-life behaviour & Dialogic reflection & EV2 & 20 adults & Remote feasibility study with adults with schizophrenia-spectrum disorders, followed for one week after a supported AR session. & At one week, 18/20 reported progress on at least one personal goal and 19/20 reported independent app use. \\
\texttt{141} \cite{inc141} (2025)\newline Delodializ & Mobile/\allowbreak{}web & Restructuring & Symptoms/\allowbreak{}functioning & Guided progression & EV1 & 30 haemodialysis patients & Usability study after seven days of app use among adults with mild-to-moderate depressive symptoms. & Thirty participants gave the system a mean usability rating of 7.87/9. \\
\texttt{143} \cite{inc143} (2025)\newline TrueBalance & Conversational & Restructuring & Cognitive/\allowbreak{}emotional & Dialogic reflection & EV1 & 15 & One-week home deployment with interviews. Young adults without a diagnosed eating disorder. & Twenty of 933 messages contained a coded CBT technique. Some users described kinder self-talk, while others struggled to apply suggestions. \\
\texttt{144} \cite{inc144} (2025)\newline NICO-THERA version 1.0 & VR/AR & Restructuring & Daily-life behaviour & Embodied rehearsal & EV3 & 30 randomised (15 per arm), 21 completed & Twelve-week pilot trial in adults with nicotine dependence comparing VR-based digital treatment with standard behavioural treatment. & At week 12, 6/15 in each arm reported seven-day abstinence. Neither seven-day nor 30-day abstinence differed significantly between arms. \\
\texttt{151} \cite{inc151} (2025)\newline Cerina & Conversational & Exposure & Symptoms/\allowbreak{}functioning & Dialogic reflection & EV3 & 158 randomised (79 per arm) & Six-week pilot randomised trial of Cerina versus a waiting list for university students with anxiety symptoms. & At six weeks, anxiety scores were lower with Cerina than waitlist (8.47 vs 9.63). Depression and functional impairment did not differ significantly. \\
\texttt{154} \cite{inc154} (2025)\newline Online CBTgsh provider-training and treatment platform & Mobile/\allowbreak{}web & Activation/\allowbreak{}goals & Daily-life behaviour & Human-mediated bridge & EV1 & 9 providers and 9 patients & Two cycles of usability testing of a guided CBT self-help platform for binge-type eating disorders. & Patients and clinicians rated usability lower in the second design cycle. Participants reported difficulty entering or retrieving logs. \\
\texttt{155} \cite{inc155} (2025)\newline Psy-Bot & Conversational & Exposure & Daily-life behaviour & Dialogic reflection & EV3 & 100 randomised (50 per arm) & Seven-day trial of Psy-Bot versus a waiting list with daily check-ins among university students in China. & Depression and loneliness improved more with Psy-Bot over seven days. Change in anxiety did not differ significantly between groups. \\
\texttt{157} \cite{inc157} (2025)\newline Practice Experiences for School Reintegration (PrESR) & VR/AR & Restructuring & Cognitive/\allowbreak{}emotional & Embodied rehearsal & EV2 & 42 enrolled, 39 analysed, 34 used VR & Factorial pilot of VR versus worksheet rehearsal of skills for returning to school after psychiatric hospitalisation. & Of 29 respondents, 27 found the app easy to use. Four of 34 participants stopped VR because of discomfort. \\
\texttt{160} \cite{inc160} (2025)\newline CleVR Social Worlds \slash{} FaceYourFears VR-CBTp & VR/AR & Exposure & Daily-life behaviour & Embodied rehearsal & EV3 & 254 randomised (126 VR-CBTp, 128 CBTp) & Assessor-masked superiority trial of ten sessions of VR-assisted or standard CBT for paranoia, both alongside usual care. & Persecution scores did not differ significantly between VR-CBT and standard CBT at treatment end or six-month follow-up. \\
\texttt{164} \cite{inc164} (2025)\newline MIND VR cognitive-defusion prototype & VR/AR & Restructuring & Cognitive/\allowbreak{}emotional & Embodied rehearsal & EV1 & 20, all completed both exercises & Random-order crossover comparing one VR and one audio cognitive-defusion exercise in help-seeking young people. & All 20 participants preferred VR after trying both VR and audio. One paused VR because of distress, then chose to continue. \\
\texttt{168} \cite{inc168} (2025)\newline MERP Magic Leap mixed-reality exposure system & VR/AR & Exposure & Symptoms/\allowbreak{}functioning & Embodied rehearsal & EV3 & 36 randomised (18 per arm), 29 completed follow-up & Six-week trial of therapist-guided mixed-reality ERP versus self-guided ERP for adults with contamination-related OCD. & Changes in OCD severity did not differ significantly between arms after treatment or at three months. One patient per arm responded after treatment. \\
\texttt{170} \cite{inc170} (2025)\newline Inner Balance HRV biofeedback plus virtual group CBT & Wearable/\allowbreak{}sensor & Exposure & Symptoms/\allowbreak{}functioning & Situated practice & EV3 & 53 randomised, 51 completed baseline, 50 took part & Pilot trial of six weekly online group CBT and biofeedback sessions versus a waiting list for adolescents with inflammatory bowel disease. & At six weeks, young people and parents both reported fewer gastrointestinal symptoms with treatment. Resting heart-rate variability did not differ significantly between groups. \\
\texttt{171} \cite{inc171} (2025)\newline Ease Anxiety in Social Event Online (EASE Online) & VR/AR & Exposure & Daily-life behaviour & Embodied rehearsal & EV3 & 329 (117 web, 111 app, 101 waitlist) & Fourteen-week randomised trial of web- or app-based CBT with VR exposure versus waitlist in Hong Kong adults with social anxiety disorder. & Social anxiety scores fell more with web or app delivery than with waitlist. The web and app groups did not differ significantly on Social Phobia Inventory scores (p = .290). Reliable improvement was reported in 34\%, 40\% and 11\%, respectively. \\
\texttt{175} \cite{inc175} (2025)\newline AirHeart Mental Health App & Conversational & Activation/\allowbreak{}goals & Symptoms/\allowbreak{}functioning & Dialogic reflection & EV3 & 209 college students & Two-week randomised factorial experiment varying conversation and animation in a virtual-agent app. & Depression, stress and rumination fell over two weeks without a significant difference by conversational or animation feature. Animation improved usability ratings. \\
\texttt{177} \cite{inc177} (2025)\newline Moa-integrated to-do app & Conversational & Activation/\allowbreak{}goals & Daily-life behaviour & Dialogic reflection & EV1 & 85 randomised (47 with Moa, 38 planner only), 75 completed & Pilot trial of chatbot-assisted versus ordinary to-do lists among South Korean university students. One month of required use. & The chatbot-assisted planner produced greater gains on a time-management procrastination subscale than the planner alone, but not on a separate procrastination scale. \\
\texttt{182} \cite{inc182} (2025)\newline Sober & Mobile/\allowbreak{}web & Monitoring & Symptoms/\allowbreak{}functioning & Guided progression & EV2 & 20 enrolled, 17 completed & Uncontrolled four-week app pilot in South Korean men with hazardous drinking. & Seventeen of 20 finished the study. Among completers, abstinent days increased from 67\% at baseline to 85\% at week four. \\
\texttt{186} \cite{inc186} (2025)\newline Scalable Technology for Adolescents and youth to Reduce Stress (STARS), chatbot Salam & Conversational & Restructuring & Symptoms/\allowbreak{}functioning & Dialogic reflection & EV3 & 60 randomised (30 per arm), 48 assessed after treatment & Eight-week feasibility trial comparing a guided chatbot with enhanced usual care for distressed young adults in Jordan. & Eleven of 30 STARS users completed at least eight lessons, and four completed all five calls. Secondary outcomes showed no significant between-group differences. \\
\texttt{188} \cite{inc188} (2025)\newline KANOPEE with the embodied virtual agent Louise & Conversational & Monitoring & Symptoms/\allowbreak{}functioning & Dialogic reflection & EV2 & 9,657 eligible users, 4,846 in the dropout analysis & Observational study of a virtual-agent insomnia app in France. & Of 9,657 eligible users, 4,295 left before the second diary day and 551 reached every milestone. \\
\texttt{192} \cite{inc192} (2024)\newline VR-STINAT & VR/AR & Restructuring & Daily-life behaviour & Embodied rehearsal & EV1 & 20 healthy adults & Single-group feasibility study of VR training in recognising negative automatic thoughts, followed by one week of homework. & All 20 finished training. Mean homework completion was 96\%, and mean accuracy on the cognitive therapy knowledge test was 77\%. \\
\texttt{193} \cite{inc193} (2024)\newline Dental FearLess 1.0 (with post-study refinements for 2.0) & Mobile/\allowbreak{}web & Exposure & Daily-life behaviour & Guided progression & EV1 & 80 completed testing, 9 others stopped in the first module & Single-arm usability study with independent and think-aloud testing among people with dental fear. & Eighty completers rated usability 78.6/100. Nine others left before finishing the first module and did not provide ratings. \\
\texttt{195} \cite{inc195} (2024)\newline Resilience:eDBT & Mobile/\allowbreak{}web & Monitoring & Symptoms/\allowbreak{}functioning & Guided progression & EV3 & 576 randomised (287 immediate access, 289 waiting list) & Remote randomised trial of a DBT skills app for adults with recurrent binge eating. & At six weeks, objective binge episodes were less frequent with app access than waitlist (incidence rate ratio 0.69). \\
\texttt{198} \cite{inc198} (2024)\newline Pain-CBT cognitive restructuring serious game within an mHealth intervention & Game & Restructuring & Symptoms/\allowbreak{}functioning & Guided progression & EV2 & 14 prototype testers, 4 patients in the initial design panel & User-centred game development and qualitative testing with adults with advanced cancer and pain. & Interviewees described the game as calming and said it helped them distinguish helpful from unhelpful thoughts about pain. \\
\texttt{203} \cite{inc203} (2024)\newline Branching 360° VR social-exposure environments & VR/AR & Exposure & Daily-life behaviour & Embodied rehearsal & EV1 & 20 (10 with social anxiety disorder, 10 controls) & Single-session feasibility comparison of four 360-degree VR social environments. & Peak distress above baseline was greater in the social-anxiety group than controls. Adjusted group differences emerged for shopping and presentation scenarios only. \\
\texttt{204} \cite{inc204} (2024)\newline Modified HEKA-VR AVATAR therapy & VR/AR & Exposure & Daily-life behaviour & Embodied rehearsal & EV2 & 5 enrolled, 4 began therapy, 3 completed & Uncontrolled case series of modified AVATAR therapy for distressing voices in schizophrenia-spectrum disorders. & Voice frequency stayed unchanged in all three completers, while reframing scores rose in all three. One of four starters left because of boredom. \\
\texttt{208} \cite{inc208} (2024)\newline RelieVRx Skills-Based VR for Chronic Pain & VR/AR & Regulation/\allowbreak{}coping & Skill/task & Embodied rehearsal & EV3 & 1,093 in the modified intention-to-treat analysis & Randomised, sham-controlled home trial for chronic low-back pain. Four arms compared skills-based and sham VR, each with or without 56 further days of on-demand access. The 12-month analysis pooled the two arms for each content type. & At 12 months, mean pain intensity fell 1.7 points with skills-based VR versus 1.2 with sham. Pain interference fell 1.9 versus 1.3 points. \\
\texttt{211} \cite{inc211} (2024)\newline Phoenix VR Self-Confidence Therapy & VR/AR & Activation/\allowbreak{}goals & Symptoms/\allowbreak{}functioning & Embodied rehearsal & EV1 & Usability sessions: 4, 1 and 7 attendees (some returned). Cohort: 12 completed, 11 provided outcomes. & Design tutorial reporting a small uncontrolled cohort of young people with psychosis and separate formative usability testing. & The authors reported improvements in positive self-beliefs and well-being in this uncontrolled cohort. Eight of 12 patients used Phoenix independently between sessions. \\
\texttt{219} \cite{inc219} (2024)\newline Physiotherapist-led VR-CBT using PierHead Arcade 2 and LIV mixed-reality replay & VR/AR & Exposure & Daily-life behaviour & Embodied rehearsal & EV2 & 37 recruited, 34 completed & Single cohort with persistent low back pain. Participants attended three visits one week apart for pain education and subsequent VR exposure. & Pain and fear of movement fell from baseline to the final visit. Changes between the post-education and post-VR assessments were small and nonsignificant for both measures. \\
\texttt{220} \cite{inc220} (2024)\newline Perspectives CBT-BDD app with coach support & Mobile/\allowbreak{}web & Exposure & Daily-life behaviour & Human-mediated bridge & EV3 & 77 recipients of guided app treatment & Secondary observational analysis of coach messaging during 12 weeks of smartphone CBT for body dysmorphic disorder. & Six of 13 users in the miscellaneous/no-message profile dropped out versus 5/40 in the engagement profile. Clinical trajectories did not differ significantly by profile. \\
\texttt{221} \cite{inc221} (2024)\newline Mindset for Depression app plus therapist dashboard and brief video visits & Mobile/\allowbreak{}web & Restructuring & Daily-life behaviour & Human-mediated bridge & EV2 & 28 enrolled & Eight-week uncontrolled trial of an app with therapist support for adults with major depression. & At week eight, 13/28 met depression response criteria and 10/28 met remission criteria, counting missing assessments as nonresponse. \\
\texttt{222} \cite{inc222} (2024)\newline ConVRself & VR/AR & Restructuring & Daily-life behaviour & Embodied rehearsal & EV3 & 68 randomised (24, 22 and 22) & Three-arm trial in adults with obesity awaiting bariatric surgery: self-counselling in VR, VR with a prerecorded counsellor, or usual care. & Both VR groups reported greater confidence in losing weight than controls through week four. The self-counselling group reported greater readiness to exercise at week one. \\
\texttt{223} \cite{inc223} (2024)\newline VirtualPain & VR/AR & Exposure & Cognitive/\allowbreak{}emotional & Guided progression & EV2 & 10 recruited, 9 completed & Single-group pilot in women with fibromyalgia: six weeks of VirtualPain followed by 16 weeks of group CBT. & Pain ratings fell immediately after each VR session. Pain-management self-efficacy improved during subsequent group CBT, while catastrophising showed no significant change. \\
\texttt{224} \cite{inc224} (2024)\newline Fido & Conversational & Restructuring & Daily-life behaviour & Dialogic reflection & EV3 & 81 randomised (40 chatbot, 41 book), 68 assessed after treatment & Two-week open-label comparison of Fido with a CBT self-help book in young adults with subclinical anxiety or depressive symptoms. One-month follow-up. & Depression, anxiety and worry fell in both the chatbot and workbook groups, without significant differences in change between them. \\
\texttt{226} \cite{inc226} (2024)\newline Greta embodied conversational agent with real-time distress detection & Conversational & Restructuring & Symptoms/\allowbreak{}functioning & Dialogic reflection & EV1 & 49 in the user experiment (25 adaptive, 24 comparator) & Single-session comparison of adaptive versus randomly determined numbers of questions from an embodied conversational agent. & Immediate distress scores were lower after adaptive than random questioning, but changes from baseline did not differ significantly. \\
\texttt{227} \cite{inc227} (2024)\newline Helping HAND app plus private Facebook group & Mobile/\allowbreak{}web & Restructuring & Symptoms/\allowbreak{}functioning & Guided progression & EV1 & 19 across three design cycles (5, 5 and 9) & Iterative usability testing of a CBT app and private social media group after intensive anorexia nervosa treatment. & Mean usability ratings rose across three design cycles (82.5, 87.5 and 88.3/100). Use in the last cycle ranged from two modules to the full programme. \\
\texttt{229} \cite{inc229} (2024)\newline Sleep Catcher & Wearable/\allowbreak{}sensor & Monitoring & Daily-life behaviour & Situated practice & EV0 & Beta tester count unreported & Technical development and beta testing of a sensor-assisted sleep diary. Testing with people with serious mental illness was planned. & The system saved every test diary and prefilled entries after syncing. No clinical user outcomes were reported. \\
\texttt{230} \cite{inc230} (2023)\newline TheraVR synchronous avatar telepsychotherapy & VR/AR & Regulation/\allowbreak{}coping & Cognitive/\allowbreak{}emotional & Embodied rehearsal & EV2 & 1 child & Seven-month case report of trauma-focused CBT moving from videoconferencing to tablet and headset VR. & The clinician described greater engagement during tablet VR. Parents reported that encopresis had stopped by the fourth headset session in this single case. \\
\texttt{233} \cite{inc233} (2023)\newline Street Temptations & VR/AR & Activation/\allowbreak{}goals & Skill/task & Embodied rehearsal & EV2 & 4 adolescents across two pilot runs & Co-design and formative testing of a VR-supported intervention for adolescents with disruptive behaviour problems. & Adolescents described considering other perspectives. Trainers reported sessions stalling when equipment failed and technical support was unavailable. \\
\texttt{238} \cite{inc238} (2024)\newline GAMBOT2 & Conversational & Activation/\allowbreak{}goals & Symptoms/\allowbreak{}functioning & Dialogic reflection & EV3 & 139 randomised (72 guided, 67 unguided), 138 in the primary model & Randomised trial of the same gambling chatbot with or without individual guidance; 12-week endpoint. & Gambling symptom scores fell with and without therapist guidance over 12 weeks. Change did not differ significantly between groups. \\
\texttt{239} \cite{inc239} (2023)\newline CBIA \slash{} CBIA + CC & Mobile/\allowbreak{}web & Activation/\allowbreak{}goals & Symptoms/\allowbreak{}functioning & Human-mediated bridge & EV3 & 175 randomised (58 app, 54 app plus calls, 63 control) & Five-week three-arm trial in informal caregivers with depressive symptoms. Both CBT arms compared with an information app. & Post-intervention depression symptom scores were lower with app plus calls than app alone (11.5 vs 18.3), and both groups scored below the information control (25.3). \\
\texttt{240} \cite{inc240} (2023)\newline Contamination-OCD ERP self-help app prototype & Mobile/\allowbreak{}web & Exposure & Daily-life behaviour & Guided progression & EV1 & 10 patient usability testers and 5 expert evaluators & Prototype development, expert usability inspection and patient testing of an app for contamination-related OCD. & Ten patients rated usability 76.75/100. Five reviewers identified 39 distinct usability issues. \\
\texttt{244} \cite{inc244} (2023)\newline Affect digital therapeutic program & Mobile/\allowbreak{}web & Activation/\allowbreak{}goals & Symptoms/\allowbreak{}functioning & Guided progression & EV1 & 49 started treatment, 27 completed & Eight-week uncontrolled virtual treatment programme for adults with methamphetamine use disorder, combining counselling, app tasks and contingency management. & Twenty-seven of 49 starters completed treatment. Methamphetamine-negative tests became more likely during weeks 1–8, while craving showed no significant change. \\
\texttt{248} \cite{inc248} (2023)\newline InsightApp & Game & Restructuring & Daily-life behaviour & Guided progression & EV1 & Study 1: 63 analysed, study 2: 200 allocated, 142 completed & Single-session pre--post study followed by a two-week randomised feasibility study, including seven days of exercises, in online adult volunteers. & Median immediate emotional intensity fell from 70 to 28 after one session. During repeated use, 41/100 intervention users and 17/100 controls dropped out. \\
\texttt{251} \cite{inc251} (2023)\newline Emohaa (CBT-Bot and ES-Bot) & Conversational & Restructuring & Daily-life behaviour & Dialogic reflection & EV1 & 247 allocated (72 CBT chatbot, 70 full chatbot, 105 waiting list), 134 per protocol & Three-group, 21-day controlled trial with Chinese adults reporting psychological distress. & Depression, negative affect and insomnia improved more with Emohaa than waitlist. Short-term differences between its two chatbot versions were nonsignificant. \\
\texttt{252} \cite{inc252} (2023)\newline Connections & Mobile/\allowbreak{}web & Activation/\allowbreak{}goals & Daily-life behaviour & Guided progression & EV2 & 1,973 offered access, 796 downloaded, 350 engaged & Observational study of justice-referred and self-referred people offered a recovery app for substance use problems. & Of 1,973 people offered the app, 796 downloaded it and 350 met the study's engagement threshold. \\
\texttt{256} \cite{inc256} (2022)\newline Bubble\slash{}Frosty with Luna & VR/AR & Regulation/\allowbreak{}coping & Cognitive/\allowbreak{}emotional & Embodied rehearsal & EV2 & 42 enrolled, 29 paired frequency reports, 37 paired interference reports & Uncontrolled 24-day home VR pilot in women with breast or ovarian cancer and daily hot flushes. & Mean reported daily hot flashes fell from 11.31 to 6.83 in 29 paired observations. Interference scores also fell among 37 respondents. \\
\texttt{257} \cite{inc257} (2022)\newline W-GenZ (Woebot for Adolescent Depression) & Conversational & Regulation/\allowbreak{}coping & Skill/task & Dialogic reflection & EV3 & 18 randomised (10 app, 8 waiting list), 17 analysed & Open-label adolescent primary-care pilot of a chatbot plus usual care versus waiting-list usual care. Primary endpoint at week four. & Depression scores fell 3.3 points with W-GenZ and 2.0 points on waitlist. The between-group confidence interval at week four included zero. \\
\texttt{259} \cite{inc259} (2022)\newline WonderLab Harbor & Game & Restructuring & Cognitive/\allowbreak{}emotional & Guided progression & EV3 & 100 randomised (52 digital treatment, 48 usual care) & Eight-week randomised study of smartphone rehabilitation versus usual care in adults with methamphetamine use disorder. & Cue-induced craving fell within the app arm at week eight. The study did not directly test whether change differed from usual care. \\
\texttt{260} \cite{inc260} (2022)\newline Aroha & Conversational & Activation/\allowbreak{}goals & Symptoms/\allowbreak{}functioning & Dialogic reflection & EV0 & 393 registrations, 127 target-age users logged in, 30 paired ratings & Open rollout of a CBT-based chatbot for young people aged 13--24 during New Zealand's COVID-19 lockdown. & Thirty-one of 127 target-age users returned. Among 30 who provided paired ratings for the initial session, mean anxiety fell from 5.1 to 4.3/10. \\
\texttt{261} \cite{inc261} (2022)\newline Otis & Conversational & Exposure & Symptoms/\allowbreak{}functioning & Dialogic reflection & EV1 & 69 at baseline, 35 at post-treatment, 29 at both post-treatment and follow-up & Single-group pilot of a 14-day health-anxiety chatbot in New Zealand adults, with 12-week follow-up. & Among 29 participants with follow-up data, general anxiety fell after treatment and at 12 weeks. Health anxiety did not change significantly. \\
\texttt{262} \cite{inc262} (2022)\newline Wearable-linked mHealth CBT app & Wearable/\allowbreak{}sensor & Regulation/\allowbreak{}coping & Daily-life behaviour & Situated practice & EV3 & 30 service members: 20 symptomatic participants randomised, 10 asymptomatic participants & Pilot comparison of CBT plus a watch and app versus CBT plus a watch alone, with an additional non-randomised asymptomatic group. & Five of ten participants dropped out early from watch-only CBT, versus none of ten with the app. Mean attendance was 5.6 versus 9.2 sessions. \\
\texttt{267} \cite{inc267} (2022)\newline VERP filthy public-restroom environment & VR/AR & Exposure & Daily-life behaviour & Situated practice & EV2 & 8 women & Case series from the VR treatment arm of an ERP trial for contamination-related OCD. & Initial VR exposure increased distress in six of eight patients. Two later met the OCD response threshold, though total OCD severity did not change significantly. \\
\texttt{270} \cite{inc270} (2022)\newline Bunji & Conversational & Activation/\allowbreak{}goals & Daily-life behaviour & Dialogic reflection & EV2 & 318 downloads, 34 repeat users analysed & Eight-week uncontrolled deployment of a behavioural activation chatbot with activity scheduling. & Thirty of 34 users scheduled and followed an activity. Mean chatbot-derived mood rose from 5.79 at first check-in to 7.38 at the last. \\
\texttt{271} \cite{inc271} (2022)\newline Wysa for Chronic Pain & Conversational & Restructuring & Daily-life behaviour & Dialogic reflection & EV2 & 51 redeemed access, 49 onboarded & Eight-week secondary engagement analysis in a single-arm pilot for adults with chronic musculoskeletal pain. & Estimated retention was 70\% at day 30. Morning check-ins were associated with longer retention, while the evening association was inconclusive. \\
\texttt{274} \cite{inc274} (2022)\newline reSET-O with provider dashboard and PearConnect support & Mobile/\allowbreak{}web & Activation/\allowbreak{}goals & Cognitive/\allowbreak{}emotional & Guided progression & EV2 & 15 patients, 7 completed 24 weeks, 4 providers & Uncontrolled pilot of a prescription app alongside buprenorphine treatment for opioid use disorder. & Seven of 15 patients completed the study and five engaged with the app across both 12-week prescription periods. \\
\texttt{277} \cite{inc277} (2022)\newline Tessa delivering Body Positive & Conversational & Restructuring & Symptoms/\allowbreak{}functioning & Human-mediated bridge & EV3 & 700 randomised (352 chatbot, 348 waiting list) & Randomised prevention trial in women aged 18--30 at high risk for eating disorders, with three- and six-month follow-up. & Immediate access produced greater reductions in weight and shape concerns at three and six months. The advantage for overall eating symptoms held at three months only. \\
\texttt{279} \cite{inc279} (2022)\newline Grow It! & Game & Activation/\allowbreak{}goals & Daily-life behaviour & Guided progression & EV0 & 685 in the six-week cohort, 1,035 in the three-week cohort & Two uncontrolled feasibility cohorts of adolescents and young adults using a Dutch CBT-based game. & At follow-up, 278/383 respondents from the six-week cohort and 487/644 from the three-week cohort said they would recommend the app. \\
\texttt{280} \cite{inc280} (2022)\newline Lumi Nova with VitaMind Hub & Game & Exposure & Symptoms/\allowbreak{}functioning & Guided progression & EV2 & 120 enrolled, 30 had paired assessment data & Uncontrolled eight-week study of a game-based exposure app for children with anxiety. & Brief guardian-rated anxiety fell among 30 children with paired ratings. Changes on the longer anxiety and functional impairment measures were nonsignificant. \\
\texttt{281} \cite{inc281} (2022)\newline XiaoNan & Conversational & Restructuring & Skill/task & Dialogic reflection & EV3 & 83 randomised (41 chatbot, 42 bibliotherapy) & Sixteen-week randomised comparison in Chinese university students with depressive symptoms. & At week 16, depression and anxiety outcomes favoured XiaoNan. Self-reported adherence and satisfaction did not differ significantly between groups. \\
\texttt{285} \cite{inc285} (2021)\newline Starship Rescue & Game & Exposure & Symptoms/\allowbreak{}functioning & Situated practice & EV2 & 24 enrolled in the open trial, 16 completed all five modules & Single-arm game and biofeedback trial in young people with anxiety and long-term physical conditions. & Sixteen of 24 participants completed all five modules. Mean anxiety scores were 9.9 at baseline, 5.3 after treatment and 6.2 at three months, with varying denominators. \\
\texttt{286} \cite{inc286} (2021)\newline Therapist-participant joint virtual-house system & VR/AR & Restructuring & Daily-life behaviour & Embodied rehearsal & EV3 & 15 enrolled, 11 completed treatment, 10 followed up & Multiple-baseline case series of brief CBT incorporating one VR session for postnatal depression. & Eleven completers' mean postnatal depression scores fell from 13.54 to 7.81. At three months, three of ten respondents reported worsening mood and anxiety. \\
\texttt{290} \cite{inc290} (2021)\newline mentalis Phoenix (MT-Phoenix) & Mobile/\allowbreak{}web & Restructuring & Daily-life behaviour & Guided progression & EV3 & 77 randomised (40 app, 37 waiting list) & Two-week pilot trial of a gamified app for adults with depressive symptoms, with a 12-week follow-up. & Depression scores were lower with the app than waitlist both after treatment and at follow-up. Twenty-five of 40 app-assigned participants improved at least five points after treatment. \\
\texttt{293} \cite{inc293} (2021)\newline Lunchroom Zondag & VR/AR & Restructuring & Cognitive/\allowbreak{}emotional & Embodied rehearsal & EV1 & 41 students, each completed both conditions & Random-order, within-person study of a VR versus face-to-face imagery exercise. & Skin conductance and heart rate were higher during VR than face-to-face imagery in 41 students. Self-rated arousal did not differ significantly. \\
\texttt{297} \cite{inc297} (2021)\newline Zemedy 1.0 & Conversational & Exposure & Symptoms/\allowbreak{}functioning & Dialogic reflection & EV3 & 121 randomised (62 immediate access, 59 waiting list) & Randomised delayed-access trial in adults with irritable bowel syndrome. Eight weeks before crossover. & At eight weeks, immediate access yielded better gastrointestinal symptom and IBS quality-of-life scores than waitlist, including after imputation. \\
\texttt{298} \cite{inc298} (2021)\newline Todaki & Conversational & Activation/\allowbreak{}goals & Symptoms/\allowbreak{}functioning & Situated practice & EV1 & 46 randomised (23 per arm) & Four-week, open-label pilot randomised trial in adults reporting attention problems. Chatbot versus self-help book. & Self-reported total ADHD and hyperactive-impulsive symptoms improved more with Todaki than the book over four weeks. Acceptability did not differ significantly. \\
\texttt{302} \cite{inc302} (2021)\newline Unity serious game featuring Thomas and Sam & Game & Exposure & Skill/task & Guided progression & EV1 & 71 students across three studies (28, 15 and 28) & Three formative studies of successive game versions in university students. Immediate post-play knowledge test. & Immediate recall averaged 47.5\% in the second study and exceeded the 60\% target in the third. \\
\texttt{303} \cite{inc303} (2021)\newline See & Game & Regulation/\allowbreak{}coping & Symptoms/\allowbreak{}functioning & Guided progression & EV3 & 64 randomised (30 game, 34 usual care) & Randomised trial in children aged 6--8 with visual impairment. Post-test and three-month follow-up. & Academic self-concept and social inclusion showed significant group-by-time interactions. Within the game group, the increases from baseline to post-test did not reach significance. \\
\texttt{305} \cite{inc305} (2020)\newline Quit Genius (QG) & Mobile/\allowbreak{}web & Restructuring & Symptoms/\allowbreak{}functioning & Guided progression & EV3 & 556 randomised, 530 in reported intention-to-treat analysis (265 per arm) & Single-blind randomised smoking-cessation trial. Digital treatment versus brief advice, with nicotine replacement offered to both groups. & At four weeks, 118/265 Quit Genius participants reported seven-day abstinence. Reported abstinence was higher than in the control group (risk ratio 1.55). \\
\texttt{306} \cite{inc306} (2020)\newline Virtual reality-assisted therapy (VRT) with a personalized voice avatar & VR/AR & Exposure & Symptoms/\allowbreak{}functioning & Embodied rehearsal & EV2 & 10 patients & Uncontrolled sequential CBT then avatar-based VR therapy in adults with treatment-resistant psychotic voices. & Mean hallucination severity fell from 31.9 before CBT to 19.8 at three-month VR follow-up. Four patients met the 20\% response criterion. \\
\texttt{310} \cite{inc310} (2020)\newline Monsenso mobile app adapted for dialectical behavior therapy & Mobile/\allowbreak{}web & Monitoring & Symptoms/\allowbreak{}functioning & Guided progression & EV2 & 24 app users, 20 questionnaire respondents, including 8 interviewees & Mixed-methods pilot of an app alongside group dialectical behaviour therapy for personality disorders. & Participants rated app usefulness 7.2/10. Six of eight interviewees said it gave them a shared starting point for discussing difficult situations with their therapist. \\
\texttt{311} \cite{inc311} (2020)\newline ZeroPhobia-Acrophobia & VR/AR & Exposure & Symptoms/\allowbreak{}functioning & Embodied rehearsal & EV3 & 96 assigned to the app in the 193-person trial, 66 played at least one VR level & Secondary analysis of app use in a randomised trial for adults with fear of heights. & Of 66 people who tried interactive VR, 47 reached level five. Practice duration showed a nonlinear association with subsequent fear-of-heights scores. \\
\texttt{312} \cite{inc312} (2020)\newline Todaki & VR/AR & Exposure & Daily-life behaviour & Dialogic reflection & EV3 & 45 randomised, 41 analysed (21 chatbot, 20 book) & Four-week randomised chatbot-versus-book trial in outpatients receiving medication for panic disorder. & Panic severity declined slightly more with the chatbot than the book at four weeks. Changes in social phobia did not differ significantly. \\
\texttt{315} \cite{inc315} (2020)\newline SELMA on the MobileCoach platform & Conversational & Restructuring & Daily-life behaviour & Guided progression & EV3 & 102 randomised (59 intervention, 43 control) & Eight-week pilot randomised trial in adults with chronic pain. Pain-management chatbot versus a chatbot offering unrelated content. & At eight weeks, changes in pain-related impairment, pain intensity and well-being did not differ significantly between the intervention and control groups. \\
\texttt{317} \cite{inc317} (2020)\newline VR-HC hand-controller system and VR-MC full-body motion-camera system & VR/AR & Exposure & Symptoms/\allowbreak{}functioning & Situated practice & EV1 & 20 young adults & Counterbalanced within-person comparison of motion-camera and handheld-controller VR in participants with symptoms of fear of heights. & Twenty participants rated all five aspects of presence higher with the motion camera than with handheld controllers. \\
\texttt{318} \cite{inc318} (2020)\newline TacCBT Moodle virtual clinic plus therapist support & Conversational & Restructuring & Symptoms/\allowbreak{}functioning & Human-mediated bridge & EV3 & 50 (25 group CBT, 13 TacCBT, 12 usual care) & Three-month non-randomised study of young adults with anxiety disorders. Treatment preferences informed allocation. & Trait anxiety fell more in the computer-assisted CBT group. Both CBT groups improved more than usual care in two domains of social and personal functioning. \\
\texttt{319} \cite{inc319} (2020)\newline MoodTrainer Android app & Mobile/\allowbreak{}web & Restructuring & Daily-life behaviour & Guided progression & EV1 & 30 students randomised (15 per arm) & Two-week randomised usability study comparing MoodTrainer and MoodGYM in health informatics students. & Users completed a mean of 2.5 MoodTrainer modules versus one MoodGYM module. Fifteen of 15 versus 10/15 endorsed ease of independent navigation. \\
\texttt{320} \cite{inc320} (2020)\newline SmartCAT 2.0 smartphone app plus clinician portal & Game & Exposure & Symptoms/\allowbreak{}functioning & Guided progression & EV1 & 34 enrolled, 30 completed treatment and 29 were assessed at follow-up & Open trial of eight sessions of brief CBT with SmartCAT in 9--14-year-olds with anxiety disorders. & Twenty of 30 assessed youths had no qualifying anxiety diagnosis after treatment, rising to 25/29 at two months. Assessed problem solving changed little. \\
\texttt{321} \cite{inc321} (2019)\newline Quest - Te Whitianga & Game & Restructuring & Daily-life behaviour & Dialogic reflection & EV1 & 30 think-aloud testers of the first prototype & Iterative co-design of an app with New Zealand adolescents. Formative feedback on the initial prototype. & Prototype testers liked the artwork, companion and rewards but disliked the story and wanted shorter games. \\
\texttt{325} \cite{inc325} (2019)\newline Third Eye Blue Room immersive virtual reality environment & VR/AR & Exposure & Symptoms/\allowbreak{}functioning & Dialogic reflection & EV2 & 8 autistic adults & Uncontrolled case series of four coached VR exposure sessions for specific fears. Six-month follow-up. & All eight participants completed four sessions. Five met the target-behaviour response threshold at six months, with no consistent change on standardised questionnaires. \\
\texttt{328} \cite{inc328} (2018)\newline Gamified SmartCAT 2.0 app and clinician portal & Game & Exposure & Daily-life behaviour & Guided progression & EV2 & 35 used SmartCAT 2.0, 15 in the earlier-version comparison cohort & Usage comparison in children aged 9--14 with anxiety. Beta testers and open-trial participants compared with a historical group. & SmartCAT 2.0 users logged more uses than the earlier version's historical cohort (medians 68 vs 37). \\
\texttt{334} \cite{inc334} (2017)\newline Go! To Sleep CCBT-I & Mobile/\allowbreak{}web & Restructuring & Symptoms/\allowbreak{}functioning & Guided progression & EV3 & 28 randomised (14 per arm), per-protocol insomnia scores available for 8 and 12 & Pilot randomised trial of online CBT for insomnia versus written sleep-hygiene instructions in Parkinson's disease. Assessments at weeks 8 and 12. & The insomnia score difference between groups was nonsignificant in the intention-to-treat analysis, but favoured online treatment among completers. \\
\texttt{335} \cite{inc335} (2017)\newline Mind the Moment (MtM) & Wearable/\allowbreak{}sensor & Restructuring & Symptoms/\allowbreak{}functioning & Situated practice & EV2 & 11 enrolled, 10 completed both assessments & Uncontrolled acceptability pilot of app and sensor-band support alongside brief counselling for women university students with risky drinking. & Nine of ten participants reported greater awareness of their drinking. Three said alerts sometimes increased stress or anxiety. \\
\texttt{337} \cite{inc337} (2016)\newline MoodGYM plus REEACT-2 telephone facilitation & Mobile/\allowbreak{}web & Restructuring & Daily-life behaviour & Guided progression & EV3 & 369 randomised (187 facilitated, 182 minimal support), 269 assessed at four months & Pragmatic randomised trial of telephone-facilitated versus minimally supported MoodGYM for depression in primary care. & More participants receiving facilitated support scored below the depression threshold at four months (90/141 vs 62/128). The 12-month comparison was inconclusive. \\
\texttt{340} \cite{inc340} (2016)\newline Beat Behavioral Neurocardiac Training system & Wearable/\allowbreak{}sensor & Regulation/\allowbreak{}coping & Cognitive/\allowbreak{}emotional & Situated practice & EV1 & 6 adults & Single-session laboratory usability test of a biofeedback stress-management system. Post-session interviews. & All six participants perceived a stress-management benefit. Three had difficulty interpreting the live biofeedback and performance review. \\
\texttt{342} \cite{inc342} (2015)\newline CBT-I Coach & Mobile/\allowbreak{}web & Restructuring & Symptoms/\allowbreak{}functioning & Guided progression & EV2 & 4 randomised (2 per arm), 3 provided follow-up data & Two-week pilot trial in male veterans with cannabis use disorder and poor sleep. CBT-I Coach versus a mood-tracking app. & Both CBT-I participants reported lower cannabis use and higher sleep efficiency after two weeks. Only one of two controls provided follow-up data. \\
\texttt{343} \cite{inc343} (2015)\newline Tenerife-localized projection VRET system & VR/AR & Exposure & Daily-life behaviour & Embodied rehearsal & EV3 & 99 reported, listed arms total 86 (27, 27, 32) & Eleven-week randomised trial in adults with agoraphobia comparing paroxetine plus CBT, paroxetine plus CBT with VR exposure, and paroxetine alone. The two CBT groups were followed for six months. & Both CBT groups improved more than paroxetine alone on several measures. Their self-reported symptom trajectories did not differ significantly through six months. \\
\texttt{344} \cite{inc344} (2015)\newline Web BT Steps & Mobile/\allowbreak{}web & Exposure & Symptoms/\allowbreak{}functioning & Guided progression & EV3 & 87 randomised (28, 28 and 31) & Twelve-week randomised comparison of self-guided, lay-coached and therapist-coached app-based exposure and response prevention for OCD. & OCD severity fell by 6.5–7.1 points across three support conditions, without significant differences between groups in symptoms or completed exposures. \\
\texttt{345} \cite{inc345} (2014)\newline Blue Room wrap-around virtual reality environment & VR/AR & Exposure & Daily-life behaviour & Embodied rehearsal & EV2 & 9 boys & Uncontrolled case series of coached VR exposure for specific fears in autistic boys. Follow-up through 12--16 months. & Eight of nine met the target-behaviour response criterion at six weeks. The same eight met it at six months and at 12–16 months. \\
\texttt{346} \cite{inc346} (2014)\newline SmartCAT (Smartphone-enhanced Child Anxiety Treatment) & Mobile/\allowbreak{}web & Exposure & Daily-life behaviour & Guided progression & EV2 & 9 young people & Feasibility pilot of SmartCAT alongside weekly clinic-based CBT for childhood anxiety. Three received standard and six brief CBT. & Young people completed 82.8\% of requested entries between sessions and rated ease of use 1.7/7, where 1 meant easy. \\
\texttt{347} \cite{inc347} (2013)\newline NeuroVR 2 within Experiential Cognitive Therapy & VR/AR & Exposure & Daily-life behaviour & Embodied rehearsal & EV3 & 90 randomised, 66 entered treatment (27 VR-enhanced CBT, 20 standard CBT, 19 inpatient programme alone) & Three-arm randomised trial in women with obesity and binge-eating disorder. Discharge and one-year follow-up. & With missing weights imputed, 12/27 VR-CBT and 8/20 standard-CBT completers maintained or extended their discharge weight loss at one year, versus 2/19 receiving inpatient care alone. \\
\texttt{348} \cite{inc348} (2013)\newline WorldUp body-image VR application & VR/AR & Exposure & Symptoms/\allowbreak{}functioning & Embodied rehearsal & EV3 & 34 randomised, 18 analysed at follow-up (9 per arm) & Randomised comparison of standard treatment with or without additional group body-image therapy including VR for women with eating disorders. & Among completers, adding group body-image work and VR improved body attitudes more through one year. Overall eating-disorder self-reports did not differ significantly. \\
\texttt{349} \cite{inc349} (2013)\newline EMMA's World group projection configuration & Desktop/other & Restructuring & Daily-life behaviour & Embodied rehearsal & EV2 & 6 women & Uncontrolled pilot of 10 group sessions for women with fibromyalgia. Six-month follow-up. & Mean fibromyalgia impact scores fell from 58.05 at baseline to 46.90 at six months. Negative affect and task persistence changed little. \\
\texttt{354} \cite{inc354} (2012)\newline Fear of Spiders Treatment software & Desktop/other & Exposure & Cognitive/\allowbreak{}emotional & Situated practice & EV2 & 7 volunteers responded, 6 completed & Uncontrolled study of four self-guided VR exposure sessions for university students with high spider fear. & Among six completers, mean spider-fear scores fell from 94.8 before the first exposure session to 57.0 before the fourth. \\
\texttt{355} \cite{inc355} (2012)\newline Individualized Second Life smoking-VR cue exposure & VR/AR & Exposure & Symptoms/\allowbreak{}functioning & Embodied rehearsal & EV3 & 15 took part in cue assessment, 11 completed treatment (5 smoking-cue VR, 6 neutral VR) & Randomised pilot of smoking cues versus neutral VR cues alongside group CBT for tobacco dependence. & At treatment end, smoking-cue VR completers had higher quit rates and smoked fewer cigarettes than neutral-cue VR completers. Craving decreased in both arms. \\
\texttt{356} \cite{inc356} (2010)\newline emWave HRV biofeedback & Wearable/\allowbreak{}sensor & Restructuring & Cognitive/\allowbreak{}emotional & Situated practice & EV2 & 1 adolescent & Case report of CBT with biofeedback over four months for a 13-year-old boy with cyclic vomiting syndrome. & One patient returned to school and after-school activities. No vomiting was reported four months after treatment. \\
\texttt{359} \cite{inc359} (2026)\newline SAVIRE (Social Anxiety - Virtual Reality - Serious Game) & VR/AR & Exposure & Symptoms/\allowbreak{}functioning & Embodied rehearsal & EV3 & 20 randomised (10 per arm) & Pilot trial of ten sessions of CBT with or without SAVIRE for Indonesian outpatients with social anxiety. & Post-treatment social anxiety was lower with SAVIRE than CBT alone on both measures after baseline adjustment. \\
\texttt{360} \cite{inc360} (2026)\newline attexis & Conversational & Restructuring & Daily-life behaviour & Dialogic reflection & EV3 & 337 randomised (164 app plus usual care, 173 usual care alone) & Pragmatic randomised trial in adults with ADHD. Assessments at three and six months. & ADHD scores were lower with attexis at three and six months. At three months, 19/164 met the symptom-response threshold versus 2/173 controls. \\
\texttt{362} \cite{inc362} (2025)\newline Care4 clinical dashboard plus Lyssn AI-assisted fidelity feedback & Desktop/other & Social/\allowbreak{}problem solving & Skill/task & Human-mediated bridge & EV3 & 51 adolescents and 23 therapists, 9 supervisors also participated & Randomised implementation trial of AI-assisted versus standard fidelity support for therapists delivering STAND for adolescent ADHD. & AI-assisted cases required fewer visits per module, but module completion and content fidelity did not differ significantly. Motivational interviewing quality declined faster. \\
\texttt{363} \cite{inc363} (2026)\newline Custom breast-surgery VR exposure suite & VR/AR & Exposure & Symptoms/\allowbreak{}functioning & Human-mediated bridge & EV2 & 1 adult & Case report of CBT with VR exposure before surgery for a woman with breast cancer and a procedure-related phobia. & One patient's phobia score fell from 25/40 at intake to 7/40 before surgery. She reported using the practised strategies on surgery day. \\
\texttt{364} \cite{inc364} (2025)\newline Socrates 2.0 & Conversational & Restructuring & Cognitive/\allowbreak{}emotional & Dialogic reflection & EV2 & 9 clinicians & Two-week feasibility study in which licensed clinicians tested Socrates 2.0 by role-playing users. Questionnaires and interviews. & Eight of nine clinicians would recommend the tool. Some described repetitive questioning, including prompts continuing after one clinician wanted to stop. \\
\texttt{365} \cite{inc365} (2026)\newline VR Photoscan & VR/AR & Other & Daily-life behaviour & Embodied rehearsal & EV2 & 5 enrolled, 4 completed treatment, 9 interviews with clients and staff & Open case series of trauma-focused CBT using personalised VR environments in a community PTSD service. & Three of four completers improved reliably on PTSD symptoms and distress. The fourth showed increased distress and no reliable change in PTSD symptoms. \\
\texttt{367} \cite{inc367} (2025)\newline Therapist-controlled Oculus Go 360-degree exposure program & VR/AR & Exposure & Symptoms/\allowbreak{}functioning & Embodied rehearsal & EV3 & 51 (17 VR exposure, 16 in-vivo exposure, 18 VR relaxation) & Three-arm randomised trial in adults with social anxiety. Treatment lasted ten weeks, with six-month follow-up. & Social anxiety was lower after CBT with VR exposure than after VR relaxation. The difference between CBT with VR exposure and CBT with in-vivo exposure was not significant. \\
\texttt{368} \cite{inc368} (2025)\newline Limbic Care & Conversational & Restructuring & Daily-life behaviour & Dialogic reflection & EV1 & 244 clinical patients (150 app, 94 worksheets), 113 in a separate user-experience study & Non-randomised NHS comparison of an optional AI app versus worksheets alongside group CBT. & In this observational comparison, app users had 23 percentage points less dropout and 21 percentage points more reliable recovery than worksheet users. \\
\texttt{376} \cite{inc376} (2024)\newline NUKKUAA & Conversational & Restructuring & Daily-life behaviour & Situated practice & EV1 & 66 enrolled, 57 included in the reported sample (28 full app, 29 monitoring) & Randomised trial in adults with poor sleep: six weeks of CBT-I app training versus monitoring alone, followed by four weeks without training. & Insomnia scores fell 5.0 points with full training and 1.3 with monitoring alone. Objective sleep recordings showed no significant difference in change. \\
\texttt{378} \cite{inc378} (2024)\newline CAT-DB & Desktop/other & Restructuring & Cognitive/\allowbreak{}emotional & Guided progression & EV3 & 48 (24 per arm), 5 controls missed follow-up & Online pilot randomised trial with adults with subclinical eating-disorder symptoms. Participants answered an avatar voicing dysfunctional beliefs or neutral false statements. & Eating-disorder composite and body/self-esteem scores improved more with CAT-DB by the 14-day follow-up. The groups did not differ significantly immediately after treatment. \\
\texttt{380} \cite{inc380} (2024)\newline PE Coach & Mobile/\allowbreak{}web & Exposure & Daily-life behaviour & Human-mediated bridge & EV3 & 20 consented, 18 began treatment, 14 experienced both conditions & Randomised crossover pilot in veterans with PTSD: PE Coach used during sessions 1--3 or 4--6 of prolonged exposure therapy. & Fourteen veterans met the real-world exposure homework frequency target 88\% of the time with the app versus 65\% without it. \\
\texttt{381} \cite{inc381} (2024)\newline GG OCD \slash{} OCD.app–Anxiety, Mood and Sleep, perfectionism section & Game & Restructuring & Symptoms/\allowbreak{}functioning & Guided progression & EV3 & 70 randomised (35 per arm) & Fourteen-day randomised trial of a perfectionism app versus waiting list in US undergraduates. One-month follow-up. & Concern over mistakes fell from 36.48 to 29.34 with the app and remained nearly unchanged on waitlist after treatment. \\
\texttt{382} \cite{inc382} (2024)\newline VR-CBT restaurant environments & VR/AR & Exposure & Daily-life behaviour & Embodied rehearsal & EV3 & 10 randomised, 9 completed (5 VR, 4 conventional CBT) & Randomised feasibility study in adults with alcohol use disorder. Three weekly CBT sessions and one-month follow-up. & Four of five VR participants reported craving during exposure and three reported temporary simulator sickness. Drinking declined descriptively in both groups. \\
\texttt{385} \cite{inc385} (2023)\newline PSD-optimized StudiCare procrastination & Mobile/\allowbreak{}web & Activation/\allowbreak{}goals & Daily-life behaviour & Situated practice & EV3 & 233 randomised (116 digital coach, 117 human coach) & Non-inferiority trial comparing digital and human guidance for internet CBT in university students with procrastination. Assessments through week 12. & Digital coaching met the noninferiority criterion against psychologist guidance for procrastination. Module adherence was 34\% versus 36\%. \\
\texttt{386} \cite{inc386} (2023)\newline HoloLens augmented-reality cat exposure application & VR/AR & Exposure & Symptoms/\allowbreak{}functioning & Embodied rehearsal & EV2 & 4 women & Multiple-baseline single-case study of augmented-reality exposure and a cognitive intervention for cat phobia. Three-month follow-up. & All four interviewees reported performing their own target behaviour. Phobia severity improved through follow-up in three, although contact with cats remained distressing. \\
\texttt{387} \cite{inc387} (2023)\newline ICan & Conversational & Activation/\allowbreak{}goals & Symptoms/\allowbreak{}functioning & Guided progression & EV3 & 378 randomised (188 ICan, 190 online education) & Randomised trial in adults seeking to cut down or stop cannabis use, assessed at three and six months. & Cannabis use days fell in both arms, without a significant between-group change at six months. An earlier advantage in grams consumed was no longer significant. \\
\texttt{388} \cite{inc388} (2023)\newline Sleep Ninja & Conversational & Restructuring & Symptoms/\allowbreak{}functioning & Dialogic reflection & EV3 & 264 randomised (131 app, 133 active control) & Six-week randomised trial in adolescents with insomnia symptoms. Sleep Ninja versus sleep-tip text messages. & Insomnia improved more with Sleep Ninja at six and 14 weeks. Its advantage on continuous depression scores was significant at week six only. \\
\texttt{392} \cite{inc392} (2023)\newline BlueLine & Game & Restructuring & Daily-life behaviour & Guided progression & EV0 & 4 CBT experts, student N unreported & Iterative smartphone game development with CBT experts and repeated university-student playtests. & BlueLine used narrative scenarios and dialogue to let players practise the ABCDE exercise. The report gives no patient learning or symptom scores. \\
\texttt{402} \cite{inc402} (2022)\newline Ravana contamination VR environment & VR/AR & Exposure & Daily-life behaviour & Embodied rehearsal & EV3 & 36 randomised, 29 completed (15 VR exposure, 14 in-vivo exposure) & Twelve-week randomised trial comparing VR versus in-vivo exposure and response prevention for contamination-related OCD. Three-month follow-up. & Three-month mean OCD severity fell from 31.6 to 19.3 with VR exposure and from 28.9 to 23.9 with in-person exposure. Depression and general anxiety showed no significant group differences. \\
\texttt{403} \cite{inc403} (2022)\newline Renew & Mobile/\allowbreak{}web & Exposure & Daily-life behaviour & Guided progression & EV3 & 93 randomised (31 per group) & Pilot trial in veterans with PTSD symptoms: immediate app access with or without staff support versus delayed access. & Assigned staff support did not significantly change engagement. Users inviting more supporters spent longer in the app. PTSD symptom change did not differ significantly by access timing. \\
\texttt{406} \cite{inc406} (2022)\newline SHUTi & Mobile/\allowbreak{}web & Restructuring & Symptoms/\allowbreak{}functioning & Guided progression & EV2 & 7,216 initial users, 3,258 reached module six & Retrospective analysis of routine use of an online CBT-I programme by adults with insomnia symptoms. & Of 7,216 users, 45\% reached module six. Among those reaching it, 61.4\% met the insomnia response criterion and 40.3\% met remission criteria. \\
\texttt{410} \cite{inc410} (2022)\newline Renew & Mobile/\allowbreak{}web & Exposure & Daily-life behaviour & Situated practice & EV2 & 18 enrolled, 11 took part in think-aloud testing and 14 in exit interviews & Single-arm feasibility study of a trauma-focused app. Three weeks of naturalistic use. & Written exposures averaged eight minutes against a suggested minimum of 20. Nine of 11 think-aloud participants were unsure how to carry out real-world exposure. \\
\texttt{411} \cite{inc411} (2022)\newline LifeData RealLife Exp EMA+EMI implementation & Mobile/\allowbreak{}web & Regulation/\allowbreak{}coping & Daily-life behaviour & Human-mediated bridge & EV2 & 25 enrolled, 19 analysed & Within-person mobile-prompt study following hospitalisation for suicidal thoughts or behaviour; 28 days of skills or assessment-only prompts. & Negative affect was lower at the next same-day assessment after practice than after assessment alone. \\
\texttt{413} \cite{inc413} (2021)\newline MODIA (Broca platform) & Conversational & Activation/\allowbreak{}goals & Symptoms/\allowbreak{}functioning & Dialogic reflection & EV0 & Prototype pilot N unreported & Development of a digital adjunct to medication treatment for opioid use disorder. The authors describe internal feasibility pilots but exclude their results from this report. & The team implemented 24 branching conversations with homework and reminders. No participant outcomes were reported. \\
\texttt{418} \cite{inc418} (2021)\newline Vil Du?! & Game & Psycho\-education & Symptoms/\allowbreak{}functioning & Human-mediated bridge & EV2 & 23 client cases, 10 therapists interviewed & Exploratory study using therapists' questionnaires about individual cases and interviews on practice with sexually abused children. & In 61\% of 23 cases, therapists used the game to help a child describe what happened. Six of ten interviewed therapists described disclosures with little or no speech. \\
\texttt{421} \cite{inc421} (2021)\newline BEAM using nOCD & Mobile/\allowbreak{}web & Exposure & Symptoms/\allowbreak{}functioning & Situated practice & EV1 & 33 enrolled, 27 completed treatment and 20 were assessed at follow-up & Single-arm eight-week pilot of app-supported exposure and response prevention in adults with OCD. & Twenty-seven of 33 finished treatment. At two-month follow-up, seven of 20 assessed participants met response criteria and three met remission criteria. \\
\texttt{422} \cite{inc422} (2021)\newline OCfree & Game & Exposure & Symptoms/\allowbreak{}functioning & Guided progression & EV3 & 31 randomised, 27 analysed (12 app, 15 face-to-face CBT) & Six-week randomised comparison of OCfree and face-to-face CBT in medication-naive adults with OCD. & OCD improvement rates did not differ significantly at six weeks (8/12 app, 8/15 offline CBT). Anxiety fell more with the app. \\
\texttt{426} \cite{inc426} (2020)\newline Actissist & Mobile/\allowbreak{}web & Restructuring & Symptoms/\allowbreak{}functioning & Situated practice & EV1 & 54 people with lived experience and 65 clinicians consulted, plus 3 engineers and 2 academics & Six-year co-design account of Actissist for early psychosis, drawing on interviews, focus groups and testing. & Stakeholder feedback led to added goals and favourite items. Many exit interviewees found the reminders too frequent. \\
\texttt{431} \cite{inc431} (2020)\newline MIND MORE & Mobile/\allowbreak{}web & Restructuring & Daily-life behaviour & Human-mediated bridge & EV1 & 40 surveyed, 35 with usage records, 9 with paired scores & Retrospective single-arm study, 1-day training then 1 week of home self-help, community dementia-centre programme attendees. & Nine volunteers' mean sleep-quality score improved from 8.00 to 5.11 after one week. \\
\texttt{432} \cite{inc432} (2020)\newline Spring & Mobile/\allowbreak{}web & Restructuring & Daily-life behaviour & Guided progression & EV1 & 68 randomised, 47 analysed (25 app, 22 waitlist) & RCT versus waitlist, 2 weeks, non-clinical college students. & Users selected a reply and rated mood again on 126/247 posts. On those posts, their mood positivity rating rose by an average of 20.35 points. \\
\texttt{434} \cite{inc434} (2020)\newline NAO-assisted HomeLab RA-CBT system & Robot & Restructuring & Symptoms/\allowbreak{}functioning & Situated practice & EV3 & 14 (7 / 7) & RCT versus the same group CBT without robot, 10 sessions, children with ASD aged 4-8. & All 14 children completed treatment. The robot-assisted group gained more in emotional comprehension and vocabulary than the comparison group. \\
\texttt{436} \cite{inc436} (2019)\newline ScouT computer-assisted social competence training & Desktop/other & Restructuring & Daily-life behaviour & Dialogic reflection & EV2 & 50 & Within-subject waiting-control design, 8-week wait then 16 weekly sessions, children aged 6-12 with ODD/CD and peer aggression. & Parents rated factors maintaining peer aggression lower after treatment than during waiting. This measure also showed a significant phase difference in children's ratings. \\
\texttt{438} \cite{inc438} (2019)\newline Individualized flat-screen computer-delivered VR exposure & Desktop/other & Exposure & Daily-life behaviour & Embodied rehearsal & EV2 & 8 (7 with follow-up) & Uncontrolled case series, 1 psychoeducation plus 4 VR exposure sessions, 12-month follow-up, boys with ASD aged 8-12. & Four of seven participants assessed at follow-up sustained gains on their individual target behaviour at 12 months. \\
\texttt{439} \cite{inc439} (2019)\newline SilverCloud supported eCBT in an inner-London IAPT service & Mobile/\allowbreak{}web & Exposure & Symptoms/\allowbreak{}functioning & Guided progression & EV2 & 10 & Qualitative interview study, NHS IAPT patients offered eCBT. & Seven of ten interviewees preferred talking to a clinician. Eight described personalised messages as supportive or motivating, while some felt pressure or guilt. \\
\texttt{440} \cite{inc440} (2018)\newline LifeData cognitive defusion and cognitive restructuring apps & Mobile/\allowbreak{}web & Restructuring & Symptoms/\allowbreak{}functioning & Situated practice & EV3 & 87 ITT (30 / 29 / 28) & Three-arm RCT (defusion app, restructuring app, waitlist), 2 weeks, adults with high self-criticism. & Both apps improved self-reassurance and distress relative to waitlist after two weeks. Direct comparisons between apps were nonsignificant. \\
\texttt{445} \cite{inc445} (2018)\newline Challenger iPhone app plus Iterapi-delivered unguided SAD self-help & Game & Exposure & Symptoms/\allowbreak{}functioning & Dialogic reflection & EV3 & 209 ITT (70 / 70 / 69) & Three-arm RCT (self-help plus app in parallel, sequential, waitlist), 6-12 weeks plus 12-month follow-up, Swedish adults with SAD. & Adding the app to web self-help showed no significant social-anxiety advantage in the week-seven intention-to-treat analysis or between active groups at week 14. \\
\texttt{447} \cite{inc447} (2018)\newline DriveSafety CDS-250 VRET+CBT driving simulator & VR/AR & Exposure & Daily-life behaviour & Embodied rehearsal & EV2 & 6 completers (8 started) & Single-arm pilot, 8 sessions plus 1-month and 6-9-month follow-up, male veterans with driving anxiety and aggression. & Six completers reported less driving fear and risky driving through one month. Driving frequency and violations did not change significantly. \\
\texttt{448} \cite{inc448} (2018)\newline Good Days Ahead (GDA) & Mobile/\allowbreak{}web & Restructuring & Symptoms/\allowbreak{}functioning & Human-mediated bridge & EV3 & 154 ITT (77 / 77) & Two-site noninferiority RCT versus standard CBT, 16 weeks plus 6-month follow-up, drug-free adults with MDD. & Computer-assisted CBT met the week-16 noninferiority criterion for depression with less therapist contact (5.0 vs 13.3 hours). \\
\texttt{449} \cite{inc449} (2018)\newline VRET.P therapist-controlled social VR-CBT & VR/AR & Exposure & Symptoms/\allowbreak{}functioning & Embodied rehearsal & EV3 & 116 ITT (58 / 58) & Single-blind RCT versus waiting list with TAU, 16 sessions plus 6-month follow-up, Dutch outpatients with psychotic disorder. & Momentary paranoia and anxiety improved more with VR-CBT than waiting-list usual care. Time spent with others showed no significant post-treatment effect but favoured VR-CBT at follow-up. \\
\texttt{453} \cite{inc453} (2017)\newline Agoraphobia Free v0.8 and Stress Free v1.3 & Game & Exposure & Symptoms/\allowbreak{}functioning & Guided progression & EV3 & 142 ITT (73 / 69) & Assessor-blinded web RCT versus Stress Free relaxation app, 12 weeks, adults with self-identified agoraphobia. & Panic and agoraphobia scores fell in both app groups at 12 weeks, with no significant adjusted between-group difference. \\
\texttt{455} \cite{inc455} (2017)\newline Enhanced My Keepon & Robot & Restructuring & Symptoms/\allowbreak{}functioning & Guided progression & EV3 & 29 randomised (14 robot, 15 usual care), 27 analysed (12, 15) & Randomised controlled study versus TAU, 6 weekly group sessions, children aged 6-12 with ASD. & Children receiving robot-enhanced CBT expressed more rational beliefs and lower emotional intensity than usual care. Social knowledge and adaptive responses did not differ significantly. \\
\texttt{458} \cite{inc458} (2017)\newline At Fortunes virtual bar and The 3Dice virtual casino & VR/AR & Exposure & Symptoms/\allowbreak{}functioning & Embodied rehearsal & EV1 & Study 2: 34 (20 / 14), Study 1: 64, Study 3: 25 (14 / 11) & Three studies: cue-reactivity experiment, then two randomised inpatient CBT pilots of VR versus imaginal exposure, gamblers. & Participants identified more new gambling risk situations with VR than imagery (means 2.05 vs 0.05). Craving improvement did not differ significantly. \\
\texttt{460} \cite{inc460} (2016)\newline DBT Coach & Mobile/\allowbreak{}web & Regulation/\allowbreak{}coping & Symptoms/\allowbreak{}functioning & Human-mediated bridge & EV2 & 16 enrolled (14 with app data) & Uncontrolled single-arm pilot, app alongside 6 months of DBT plus 3-month follow-up, adults with BPD and recent self-harm. & Across 368 sessions, mean distress fell from 4.62 to 3.14 and mean self-harm urges from 1.75 to 1.13. \\
\texttt{462} \cite{inc462} (2013)\newline Six-week computerized insomnia treatment & Mobile/\allowbreak{}web & Restructuring & Daily-life behaviour & Guided progression & EV3 & 228 (114 / 114) & Secondary moderator analysis of two pooled RCTs versus wait-list, 6 weeks plus 4-week follow-up, adults with insomnia. & Fatigue improved after computerised CBT for insomnia among participants without psychiatric comorbidity. Some dysfunctional sleep beliefs rebounded in those reporting another sleep disorder. \\
\texttt{463} \cite{inc463} (2013)\newline Therapist-operated Virtual Reality Exposure (VRE) & VR/AR & Exposure & Symptoms/\allowbreak{}functioning & Embodied rehearsal & EV3 & 97 ITT (30 / 39 / 28) & RCT of VRE versus exposure group therapy versus wait list, 8 sessions plus 12-month follow-up, adults with SAD. & Both exposure groups improved speaking confidence and reduced peak anxiety during a live speech compared with waitlist. The two active groups did not differ significantly. \\
\texttt{465} \cite{inc465} (2013)\newline Psychological Self-Help Leukemia & Mobile/\allowbreak{}web & Monitoring & Cognitive/\allowbreak{}emotional & Human-mediated bridge & EV3 & 186 ITT (105 / 81), 111 complete cases & RCT versus waiting list, 4 weeks, German haematological cancer patients. & At four weeks, fighting-spirit scores rose in the intervention group and fell on waitlist. Changes in global distress did not differ significantly. \\
\texttt{466} \cite{inc466} (2012)\newline SPARX & Game & Restructuring & Symptoms/\allowbreak{}functioning & Guided progression & EV3 & 187 ITT (94 / 93) & Multicentre non-inferiority RCT versus usual care, 4-7 weeks plus 3-month follow-up, NZ adolescents seeking help for depressive symptoms. & SPARX met the prespecified noninferiority criterion versus usual care for depression after treatment. Both groups maintained gains at three months. \\
\texttt{467} \cite{inc467} (2012)\newline From Survivor to Thriver (S to T) & Mobile/\allowbreak{}web & Exposure & Cognitive/\allowbreak{}emotional & Guided progression & EV2 & 5 & Uncontrolled case series, 9 therapist-facilitated online modules over 6-7 weeks, college women with rape-related PTSD. & Four of five participants showed reliable PTSD symptom reductions and no longer met diagnostic criteria after treatment. \\
\texttt{468} \cite{inc468} (2011)\newline EMMA's World & VR/AR & Exposure & Daily-life behaviour & Embodied rehearsal & EV3 & 39 completers (19 / 20), 50 randomised & Randomised comparison versus standard CBT, 4-9 sessions, adults with PTSD, pathological grief or adjustment disorder. & Fear and avoidance fell in both EMMA and standard CBT without significant differences in change. Treatment completion was 19/25 and 20/25, respectively. \\
\texttt{470} \cite{inc470} (2011)\newline Think, Feel, Do (TFD) & Desktop/other & Restructuring & Skill/task & Situated practice & EV3 & 20 randomised, 15 in the symptom analysis (6, 9), 17 in the acceptability analysis & Pilot RCT, immediate versus delayed facilitated cCBT, 6 sessions, CAMHS-referred young people aged 11-16. & Total anxiety did not change significantly in either group. Among 17 completers, median helpfulness of having someone present was 9/9. \\
\texttt{472} \cite{inc472} (2010)\newline Beating the Blues and MoodGym & Desktop/other & Restructuring & Daily-life behaviour & Guided progression & EV3 & 17 (8 / 9) & Qualitative interviews with adults with multiple sclerosis and depression who used one of two computerised CBT programmes. & Six of 17 did not finish and nobody reported completing more than half the homework. Participants described fatigue and difficulty defining workable problems. \\
\texttt{475} \cite{inc475} (2023)\newline Alexa-based VA-CBT prototype & Conversational & Restructuring & Cognitive/\allowbreak{}emotional & Guided progression & EV1 & 20 & Single-session lab usability study, students with test anxiety. & Satisfaction averaged 27.15/32. Six of 20 participants singled out the breathing exercise positively. \\
\texttt{476} \cite{inc476} (2020)\newline VR dental anxiety mitigation tool \slash{} VR-CBT condition & VR/AR & Exposure & Daily-life behaviour & Embodied rehearsal & EV3 & 24 (12 / 12) & Single-blind two-group single-session experiment versus the same VR scenes without explanation, adults with dental anxiety. & Mean immediate dental anxiety fell from 17.75 to 14.33 with VR-CBT and from 17.42 to 15.83 with VR alone (12 per group). \\
\texttt{478} \cite{inc478} (2022)\newline VA-based CBT prototype & Conversational & Monitoring & Skill/task & Dialogic reflection & EV1 & 14 & Randomised A/B usability test, single session, adults (9 aged over 60) without current depression. & Older participants completed 90\% of the session using voice versus 58\% using text. Mean usability ratings in this subgroup were 75 vs 51/100. \\
\texttt{479} \cite{inc479} (2026)\newline SAVIRE & VR/AR & Exposure & Daily-life behaviour & Embodied rehearsal & EV1 & 20 (plus 3 experts) & Exploratory cross-sectional usability study, single session, young people aged 17-24 with SAD. & All 20 completed the VR stages without technical assistance. Mean usability was 80.38/100. Social approach outside VR was not assessed. \\
\texttt{480} \cite{inc480} (2025)\newline Bartender’s Advice & Game & Restructuring & Cognitive/\allowbreak{}emotional & Dialogic reflection & EV1 & 25 (32 recruited) & Single-group pre-post, one 20-30 min session, anxious university students. & Among 25 participants, mean state-anxiety scores fell immediately from 53.44 to 38.88. Twenty-four said play helped them reflect on their anxiety. \\
\texttt{481} \cite{inc481} (2023)\newline YourSkills Virtual Reality & VR/AR & Monitoring & Daily-life behaviour & Embodied rehearsal & EV3 & 115 (40 / 41 / 34), 127 randomised & Multicentre three-arm RCT (VR CBT, roleplay CBT, care as usual), 10 sessions, Dutch boys aged 8-13 referred for aggression. & Bayesian comparisons favoured VR over roleplay on four of seven aggression measures and over usual care on six of seven. \\
\texttt{484} \cite{inc484} (2022)\newline Shibata virtual CBT agent & Conversational & Restructuring & Daily-life behaviour & Dialogic reflection & EV1 & Experiment: 32 (19 / 13), data collection: 23 & Two laboratory studies with nonclinical students. A comparison tested scripts with and without additional evaluation questions. & Seven additional prompts produced a larger proportional reduction in immediate negative mood than the shorter script (0.38 vs 0.13). \\
\texttt{485} \cite{inc485} (2022)\newline i-VR Argaman & Mobile/\allowbreak{}web & Exposure & Daily-life behaviour & Embodied rehearsal & EV3 & Text: 14 (7 per arm). Fig. 4: 15 (8 VR, 7 control). & Randomised trial of five internet-delivered trauma-focused sessions versus waitlist in motor-vehicle crash survivors with early PTSD. Follow-up at 6 and 12 months. & Clinician-rated PTSD symptoms fell over time in both groups. No significant group effect was found. The authors report that all but one VR participant completed all five sessions. \\
\texttt{486} \cite{inc486} (2024)\newline NeuroVR within Experiential Cognitive Therapy & VR/AR & Exposure & Daily-life behaviour & Embodied rehearsal & EV3 & 24 (12 / 12) & Randomised inpatient pilot versus inpatient programme, 5 weeks plus 1-month (EDI) and 12-month (BMI) follow-up, women with BN. & Bulimia scores fell within the VR arm after treatment and at one month. Mean BMI in both groups was about 1.6 units below baseline at one year. \\
\texttt{487} \cite{inc487} (2023)\newline JITAI-MRFCBT & Mobile/\allowbreak{}web & Restructuring & Daily-life behaviour & Guided progression & EV3 & 20 began, 18 completed (9 per arm) & Thirty-five-day pilot randomised trial of adaptive SMS-based CBT versus smartphone monitoring alone in adults receiving treatment for self-reported depression. & Among completers, rumination episodes fell by 25.28 on average with adaptive CBT and rose by 1.44 with monitoring alone, relative to baseline (p \ensuremath{<} .001). \\
\texttt{488} \cite{inc488} (2026)\newline Gamified CBT body-image serious game & Game & Exposure & Daily-life behaviour & Guided progression & EV2 & 50 surveyed, 53 in a separate gameplay sample & A survey and a separate uncontrolled game evaluation with participants screened for body image distress. Each gameplay session lasted about 10--15 minutes. & Of 53 surveyed players, 77\% rated support for reflection at least 4/5 and 60\% reported a more positive perspective on body image immediately after play. \\
\texttt{490} \cite{inc490} (2025)\newline EMMA-Child \slash{} Virtual Reality TF-CBT & VR/AR & Exposure & Cognitive/\allowbreak{}emotional & Embodied rehearsal & EV2 & 177 initially selected, 46 completed & Uncontrolled pre--post evaluation of 16--22 sessions of VR-assisted trauma-focused CBT in children aged 6--16 in care after abuse. No follow-up was possible. & Mean PTSD symptom scores fell from 18.13 to 6.50 in 32 participants. Mean caregiver-rated behaviour-problem scores also fell in 41 participants. \\
\texttt{492} \cite{inc492} (2020)\newline Smartphone CBT homework application for gambling disorder & Mobile/\allowbreak{}web & Social/\allowbreak{}problem solving & Symptoms/\allowbreak{}functioning & Human-mediated bridge & EV2 & 15 app users vs 15 archival & Non-randomised pilot versus matched archival hardcopy homework, individual CBT, adults with gambling disorder. & Compared with matched historical paper users, app users completed more homework on average (2.33 vs 1.13 assignments) and attended similar numbers of sessions. \\
\texttt{494} \cite{inc494} (2017)\newline MoodTrainer & Mobile/\allowbreak{}web & Restructuring & Daily-life behaviour & Situated practice & EV0 & No participant evaluation & Design and device testing of a mobile CBT app. & Technical tests found no apparent differences between native and hybrid app functions. No participant outcomes were reported. \\
\texttt{496} \cite{inc496} (2023)\newline AnxEpiVR Phase 2 minimum viable 360-video exposure program & VR/AR & Exposure & Daily-life behaviour & Embodied rehearsal & EV1 & 5 collaborators & Phase 2 participatory design. One person with epilepsy, two relatives and two clinicians reviewed exposure scenarios in online and in-person sessions. & Collaborators judged the dinner-party, subway and shopping-mall scenes generally believable and suitable for depicting epilepsy-related fears. \\
\texttt{497} \cite{inc497} (2026)\newline Narrative checkpoint-based VR game for fear-of-flying exposure & VR/AR & Exposure & Symptoms/\allowbreak{}functioning & Embodied rehearsal & EV1 & 15 & Single-session usability pilot with a convenience sample of adults who reported no fear of flying. Researchers observed play and collected post-session ratings. & Fifteen participants who reported no fear of flying rated the flight simulator's usability 83.33/100 after one session. \\
\texttt{498} \cite{inc498} (2024)\newline IAVA \slash{} HAI-CBT adaptive embodied agent & Conversational & Restructuring & Cognitive/\allowbreak{}emotional & Dialogic reflection & EV1 & 60 (20 per condition) & French-speaking adults completed a CBT exercise with a virtual agent. Three separate groups saw adaptive, mismatched or stationary agent behaviour. & The adaptive agent received higher engagement ratings than a mismatched agent and produced greater distress reduction than a still agent. State anxiety changes did not differ significantly. \\
\texttt{499} \cite{inc499} (2025)\newline rCBT tabletop robot & Robot & Activation/\allowbreak{}goals & Daily-life behaviour & Situated practice & EV0 & No participant study & Engineering report describing the design and construction of a tabletop CBT robot. The authors proposed user testing as future work. & The team built a tabletop robot with a touchscreen, heart-rate monitoring and a mood diary. No participant outcomes were reported. \\
\texttt{501} \cite{inc501} (2026)\newline VR CHANGE & VR/AR & Restructuring & Daily-life behaviour & Dialogic reflection & EV2 & 31 enrolled, 24 completed & Uncontrolled pre/post feasibility study with patients diagnosed with social anxiety disorder. Participants attended two lab sessions one week apart. Task-error analyses included 22 patients and distress analyses included 23. & Among 22 participants, errors identifying thinking distortions were less common on advanced than beginner levels. Errors identifying automatic thoughts did not differ significantly. \\
\texttt{503} \cite{inc503} (2023)\newline ReWIND & Game & Exposure & Cognitive/\allowbreak{}emotional & Dialogic reflection & EV3 & 40 (20 per arm) & Stratified randomised trial with Malaysian university students who screened positive for elevated anxiety. Over two weeks, one group played ReWIND in three sessions and the other received reading materials with two study contacts. & ReWIND outperformed reading on immediate symptom severity, trait anxiety and perceived anxiety control. Changes in state anxiety and rumination did not differ significantly. \\
\texttt{504} \cite{inc504} (2025)\newline LINE CBT-I chatbot & Conversational & Restructuring & Daily-life behaviour & Situated practice & EV3 & 80 randomised, 66 completed (35 chatbot, 31 control) & Four-week randomised trial in Taiwanese psychiatric outpatients with persistent sleep problems. The LINE CBT-I chatbot was compared with web-based sleep education. & Mean sleep-quality scores improved from 11.57 to 10.34 among 35 chatbot completers. The study did not test whether improvement differed from the website group. \\
\texttt{505} \cite{inc505} (2026)\newline (Don't) Go Up in Smoke IVR & VR/AR & Activation/\allowbreak{}goals & Skill/task & Embodied rehearsal & EV2 & 10 interviewed in study 1, 10 entered VR in study 2 & Two exploratory studies with inpatients with mild to borderline intellectual disability. Patients with alcohol use disorder were interviewed about triggers. Patients with nicotine dependence practised coping in VR. & Mean craving rose during VR cue exposure and fell during coping practice. One of ten participants withdrew because of anxiety. \\
\texttt{508} \cite{inc508} (2021)\newline Self-guided mobile VR-CBT for panic disorder & VR/AR & Exposure & Symptoms/\allowbreak{}functioning & Embodied rehearsal & EV3 & 54 randomised (33 VR, 21 waitlist), 40 completed & Four-week assessor-blinded randomised trial in Korean outpatients with panic disorder. Twelve self-guided mobile VR sessions were compared with a waitlist. & Panic severity favoured VR over waitlist at four weeks. Thirteen VR participants discontinued, including three reporting motion sickness, versus one waitlist participant. \\
\texttt{510} \cite{inc510} (2026)\newline SleepPathfinder & Conversational & Restructuring & Cognitive/\allowbreak{}emotional & Dialogic reflection & EV1 & 45 in pilot, 30 in comparison (15 per condition) & University students took part in a single-session usability pilot or a five-day comparison of exploratory and directive chatbot dialogues. The comparison used no insomnia-related eligibility threshold. & Over five days, perceived severity of sleep problems fell with exploratory dialogue and trended upward with directive dialogue. Change in behavioural intention did not differ significantly. \\
\texttt{513} \cite{inc513} (2023)\newline Avatar intervention for cannabis use disorder & VR/AR & Exposure & Symptoms/\allowbreak{}functioning & Embodied rehearsal & EV2 & 1 & Case report of a patient with cannabis use disorder and schizoaffective disorder. A psychiatrist delivered ten weekly avatar therapy sessions, with assessments at 3, 6 and 12 months. & One patient stayed abstinent through treatment but resumed cannabis use by follow-up at three and six months. He reported no use in the week assessed at 12 months. \\
\texttt{514} \cite{inc514} (2011)\newline Colour Your Life (Kleur je Leven \slash{} CYL) & Mobile/\allowbreak{}web & Monitoring & Symptoms/\allowbreak{}functioning & Situated practice & EV2 & 18 interviewed from 200 offered the course & Qualitative study nested in a depression trial. Patients from the online CBT arms, with or without usual GP care, were purposively sampled for interviews. Eight had completed the course and ten had not. & Forty of 200 people offered the course finished every session. Two of three interviewed nonstarters had mistaken research questionnaires for treatment. \\
\texttt{519} \cite{inc519} (2021)\newline CBT+ & Mobile/\allowbreak{}web & Restructuring & Symptoms/\allowbreak{}functioning & Human-mediated bridge & EV2 & 5 patients, 3 clinicians & Single-arm pilot of app-supported outpatient CBT for adults with bulimia nervosa. Three of five patients completed all 16 sessions. & Patients averaged 3.13 entries per day while enrolled. Three of five completed treatment, with no significant paired change in binge episodes. \\
\texttt{522} \cite{inc522} (2012)\newline Sleepio automated CBT-I with The Prof & Mobile/\allowbreak{}web & Restructuring & Daily-life behaviour & Guided progression & EV3 & 164 randomised, 156 started, 125 at follow-up & UK adults with insomnia were randomised to six sessions of online CBT (55), imagery relief (55) or usual care (54). Follow-up was eight weeks after treatment. & Sleep efficiency rose 19.5 percentage points after CBT, 5.7 with imagery relief and 6.4 with usual care, based on sleep diaries. \\
\texttt{523} \cite{inc523} (2023)\newline Social Emotion Labeling; Magic Wand; Emotion Brush; Perspective Park & VR/AR & Exposure & Daily-life behaviour & Embodied rehearsal & EV1 & 9 & Ten co-design sessions over two weeks with adolescents aged 15--17 at a summer camp. They tried VR prototypes and developed their own designs. & Teenagers produced alternative appraisals for a hypothetical scenario. Four described difficulty calming down enough to choose a cognitive strategy when emotions ran high. \\
\texttt{524} \cite{inc524} (2011)\newline Wearable sensor and dedicated Android mobile CBT platform & Wearable/\allowbreak{}sensor & Monitoring & Skill/task & Situated practice & EV2 & 25 recruited & Patients in a residential Veterans Administration drug rehabilitation programme entered a pilot with four planned laboratory sessions and two weeks of mobile CBT. The number completing each phase was not reported. & Lab testing found some physiological responses to trauma and drug cues. Preliminary patient feedback on mobile CBT was positive, without a reported denominator. \\*
\texttt{527} \cite{inc527} (2022)\newline Empathy-driven voice assistant for CBT psychoeducation & Conversational & Psycho\-education & Skill/task & Guided progression & EV1 & 16 participated, 10 analysed & Single-blind randomised comparison of empathic and neutral voice assistants in current or recent students. Five per arm provided complete data. & In ten completers, usability and satisfaction did not differ significantly by dialogue style. Users rated the neutral assistant higher for understanding them. \\
\end{longtable}
\endgroup
\end{landscape}

\end{document}